\let\DraftKernelLabel\label
\documentclass[aps,prd,onecolumn,11pt,a4paper,tightenlines,superscriptaddress,nofootinbib,showkeys]{revtex4-2}
\usepackage[a4paper,margin=2.0cm]{geometry}
\usepackage{amsmath,amssymb,bm,mathtools,slashed}
\usepackage{array}[=2016-10-06]
\usepackage{booktabs,tabularx,multirow}
\usepackage{xcolor,graphicx}
\let\label\DraftKernelLabel
\usepackage[colorlinks=true,allcolors=blue]{hyperref}
\makeatletter
\renewcommand{\section}{%
  \@startsection{section}{1}{\z@}%
    {14pt \@plus2pt \@minus2pt}{7pt}%
    {\normalfont\small\bfseries\raggedright}}
\renewcommand{\subsection}{%
  \@startsection{subsection}{2}{\z@}%
    {12pt \@plus2pt \@minus2pt}{6pt}%
    {\normalfont\small\bfseries\raggedright}}
\makeatother
\providecommand{\doi}[1]{\href{https://doi.org/#1}{doi:\nolinkurl{#1}}}
\allowdisplaybreaks[4]

\renewcommand{\arraystretch}{1.16}

\newcommand{\Acal}{\mathcal A}
\newcommand{\Mcal}{\mathcal M}
\newcommand{\ii}{\mathrm i}
\newcommand{\eps}{\varepsilon}
\newcommand{\GeV}{\,\mathrm{GeV}}
\newcommand{\hc}{\mathrm{h.c.}}
\newcommand{\MSBRTarget}{10.47\times10^{-3}}
\newcommand{\MSBRNeutral}{3.60\times10^{-3}}
\newcommand{\MSBRChargedXi}{0.05}
\newcommand{\MSFLChargedXi}{0.61}
\newcommand{\MSBRChargedPrime}{0.08}
\newcommand{\MSFLChargedPrime}{0.40}
\newcommand{\MSBRNeutralXi}{0.04}
\newcommand{\MSFLNeutralXi}{0.79}
\newcommand{\MSBRNeutralPrime}{0.10}
\newcommand{\MSFLNeutralPrime}{0.41}
\newcommand{\MSBROmegaLeading}{0.11}
\newcommand{\MSBROmegaC}{4.44\times10^{-3}}
\newcommand{\MSBRNullLeading}{2.32\times10^{-3}}
\newcommand{\MSBRCPMax}{2.67\times10^{-4}}
\newcommand{\MSBRCPSecond}{2.17\times10^{-4}}
\newcommand{\MSSDTarget}{5.37\times10^{-5}}
\newcommand{\MSLDTarget}{9.93\times10^{-3}}
\newcommand{\MSInterferenceTarget}{4.90\times10^{-4}}
\newcommand{\MSInterferencePercentTarget}{4.68}
\newcommand{\MSEnhancementTarget}{194.96}

\newcommand{\MSBRTargetWithError}{(10.47^{+7.42}_{-5.17})\times10^{-3}}
\newcommand{\MSBRNeutralWithError}{(3.60^{+2.46}_{-1.74})\times10^{-3}}

\newcommand{\MSPLTargetWithError}{-0.53^{+0.01}_{-0.01}}
\newcommand{\MSPLNeutralWithError}{-0.53^{+0.04}_{-0.04}}

\begin{document}
\raggedbottom

\title{Final-state rescattering mechanism of bottom-charmed baryon decays: \texorpdfstring{$\mathcal{B}_{bc}\to\mathcal{B}_{b}V$}{Bbc to Bb V}}

\author{Cai-Ping Jia}
\email[Contact author: ]{jiacp@nwnu.edu.cn}
\affiliation{College of Physics and Electronic Engineering, Northwest Normal University, Lanzhou 730070, China}

\author{Hui-Chao Liu}
\email[Contact author: ]{2365846030@qq.com}
\affiliation{Inner Mongolia Key Laboratory of Microscale Physics and Atomic Manufacturing, School of Physical Science and Technology, Inner Mongolia University, Hohhot 010021, China}

\author{Xiao-Hui Hu}
\email[Contact author: ]{huxiaohui@cumt.edu.cn}
\affiliation{The College of Materials and Physics, China University of Mining and Technology, Xuzhou 221116, China}
\affiliation{Lanzhou Center for Theoretical Physics, Key Laboratory of Theoretical Physics of Gansu Province, Key Laboratory of Quantum Theory and Applications of MoE, Gansu Provincial Research Center for Basic Disciplines of Quantum Physics, Lanzhou University, Lanzhou 730000, China}

\author{Run-Hui Li}
\email[Contact author: ]{lirh@imu.edu.cn}
\affiliation{Inner Mongolia Key Laboratory of Microscale Physics and Atomic Manufacturing, School of Physical Science and Technology, Inner Mongolia University, Hohhot 010021, China}

\author{Cai-Dian L\"u}
\email[Contact author: ]{lucd@ihep.ac.cn}
\affiliation{Institute of High Energy Physics, YuquanLu 19B, Beijing 100049, China}
\affiliation{School of Physics, University of Chinese Academy of Sciences, YuquanLu 19A, Beijing 100049, China}

\author{Urukhai}
\affiliation{Inner Mongolia Key Laboratory of Microscale Physics and Atomic Manufacturing, School of Physical Science and Technology, Inner Mongolia University, Hohhot 010021, China}

\author{Fu-Sheng Yu}
\email[Contact author: ]{yufsh@lzu.edu.cn}
\affiliation{Frontiers Science Center for Rare Isotopes, and School of Nuclear Science and Technology, Lanzhou University, Lanzhou 730000, China}
\affiliation{Lanzhou Center for Theoretical Physics, Key Laboratory of Theoretical Physics of Gansu Province, Key Laboratory of Quantum Theory and Applications of MoE, Gansu Provincial Research Center for Basic Disciplines of Quantum Physics, Lanzhou University, Lanzhou 730000, China}

\begin{abstract}

We present a systematic study of final-state rescattering in nonleptonic decays of bottom-charmed baryons into a singly bottomed baryon and a light vector meson, $\mathcal B_{bc}\to\mathcal B_b V$, aiming to identify promising channels for the discovery of bottom-charmed baryons.
We predict branching fractions, polarization observables, and $CP$ asymmetries for these decays.
In particular, final-state rescattering enhances the branching fraction of the color-suppressed two-body decay $\Xi_{bc}^+\to\Sigma_b^+\bar K^{*0}$ at the percent level.
The subsequent decays $\Sigma_b^+\to \Lambda_b^0\pi^+$ and $\bar K^{*0}\to K^-\pi^+$ lead to the four-body final state $\Lambda_b^0K^-\pi^+\pi^+$ with $\Lambda_b^0\to \Lambda_c^+\pi^-$, which permits reconstruction using only charged tracks at LHCb.
A rough estimate based on the analogous doubly charmed baryon decay $\Xi_{cc}^{++}\to \Lambda_c^+K^-\pi^+\pi^+$ suggests that several tens of signal events could be reconstructed in the combined LHCb Run~1--3 data.
These results highlight $\Xi_{bc}^{+}\to \Lambda_b^0K^-\pi^+\pi^+$ as a particularly promising channel for the discovery of bottom-charmed baryon at LHCb.

\end{abstract}

\maketitle
\enlargethispage{-\baselineskip}

\section{Introduction}\label{sec:introduction}

{Doubly heavy baryons provide a natural laboratory for testing heavy-quark spin symmetry and studying how a heavy diquark couples to the light degrees of freedom~\cite{Savage:1990di,Fleming:2005pd,Kiselev:2001fw,Karliner:2014gca}.
The LHCb Collaboration has observed all three members of the ground-state doubly charmed baryon triplet, $\Xi_{cc}^{++}$, $\Xi_{cc}^{+}$, and $\Omega_{cc}^{+}$~\cite{LHCb:2017iph,LHCb:2026pxn,LHCb:2026lnj}.
A natural next step is to search for bottom-charmed baryons $\mathcal B_{bc}$.
Their production cross sections at the Large Hadron Collider (LHC) have been estimated~\cite{Zhang:2011hi,Berezhnoy:2018bde}.
Experimental searches in the $D^0pK^-$, $\Lambda_c^+\pi^-$, $\Xi_c^+\pi^-$, and $J/\psi\,\Xi_c^+$ final states have so far yielded no significant signal~\cite{LHCb:2020iko,LHCb:2021xba,LHCb:2022fbu}.
Identifying promising channels for $\mathcal B_{bc}$ searches in LHCb Run~3 data therefore requires consideration of both the predicted branching fractions and the ease of experimental reconstruction, as in earlier studies of doubly charmed baryons~\cite{Li:2018epz,Yu:2019lxw}.}

{To find $\mathcal B_{bc}$ decay channels with sizable branching fractions, we focus on weak transitions of the $c$ quark.
The Cabibbo--Kobayashi--Maskawa (CKM) hierarchy $|V_{cs}|\gg |V_{cb}|$ favors $c\to s$ over $b\to c$~\cite{Han:2021gkl}.
The discovery of the $\Xi_{cc}^{++}$ illustrates how studies of final-state interactions (FSIs) can guide the choice of search channels.
A calculation based on the final-state rescattering mechanism predicted a substantial enhancement of the branching fraction for $\Xi_{cc}^{++}\to\Sigma_c^{++}(2455)\bar K^{*0}$~\cite{Yu:2017zst}.
This prediction motivated the choice of $\Xi_{cc}^{++}\to\Lambda_c^+K^-\pi^+\pi^+$ as one of the preferred search channels.
LHCb subsequently discovered the $\Xi_{cc}^{++}$ in this four-body final state~\cite{LHCb:2017iph}.
In $\Xi_{cc}^{++}\to\Sigma_c^{++}(2455)\bar K^{*0}$, one $c$ quark undergoes the Cabibbo-favored (CF) transition $c\to su\bar d$ and the other acts as a spectator.
Replacing this spectator with a $b$ quark leaves the weak transition unchanged and gives the analogous decay
\begin{equation}
    \Xi_{bc}^{+}\to\Sigma_b^{+}\bar K^{*0}.
    \label{eq:signal-process}
\end{equation}
Both decays share the same color-suppressed internal $W$-emission topology.
In naive factorization, the small coefficient $a_2$ strongly suppresses the corresponding direct amplitude.
Motivated by the doubly charmed decay, we consider the $\Xi_b^{(\prime)0}\rho^+$ and $\Xi_b^{(\prime)0}\pi^+$ intermediate states produced in color-allowed decays.
We investigate whether the same mechanism can substantially enhance the branching fraction for $\Xi_{bc}^+\to\Sigma_b^+\bar K^{*0}$ and thereby improve the prospects for observing the $\Xi_{bc}^+$ in the $\Lambda_b^0K^-\pi^+\pi^+$ final state.}

{Previous studies of bottom-charmed baryons have treated selected $\mathcal B_{bc}\to\mathcal B_bV$ decays in the factorization approximation~\cite{Wang:2017mqp} and examined FSIs in $\Xi_{bc}^+\to\Xi_c^+J/\psi$~\cite{Hu:2025pjg}.
For the charm-induced decays $\mathcal B_{bc}\to\mathcal B_bP$, where $P$ is a light pseudoscalar meson, the analysis in Ref.~\cite{Han:2021gkl} was limited to the absorptive parts of the triangle amplitudes.
In the hadronic picture of FSIs, a pair of hadrons produced in a weak decay can rescatter into the observed final state through strong interactions.
This process can modify both the magnitude and the strong phase of the decay amplitude~\cite{Cheng:2004ru,Wang:2022wrb}.
This mechanism is particularly relevant to nonleptonic decays of hadrons containing a charm quark.
At the charm scale, long-distance (LD) nonfactorizable contributions can be comparable to the direct emission amplitude but are difficult to estimate reliably in perturbative quantum chromodynamics (QCD)~\cite{Ivanov:1997ra,Cheng:2020wmk}.
FSIs have been extensively studied in $D$ meson decays~\cite{Buccella:1994nf,Zenczykowski:1996bk} and in the doubly charmed baryon decays $\mathcal B_{cc}\to\mathcal B_cP$~\cite{Han:2021azw,Hu:2024uia} and $\mathcal B_{cc}\to\mathcal B_cV$~\cite{Jiang:2018oak,Hu:2026drh}.
For $\Lambda_c^+\to\mathcal B_8V$ decays, where $\mathcal B_8$ denotes a light octet baryon, the rescattering approach provided a good description of the available branching fraction data with a single cutoff parameter~\cite{Jia:2024pyb}.
Subsequent BESIII measurements~\cite{BESIII:2026dkj,BESIII:2026vjj,BESIII:2024xny} are generally consistent with the theoretical predictions within uncertainties.
We therefore adopt the same theoretical framework to systematically study $\mathcal B_{bc}\to\mathcal B_bV$ decays and identify promising search channels for bottom-charmed baryons.
Here $\mathcal B_b$ is a ground-state spin-$1/2$ bottom baryon and $V$ is a light vector meson.
For each channel, we evaluate the full triangle loop integrals to obtain both the dispersive and absorptive parts of the rescattering amplitudes.
We examine how interference between the rescattering and factorized direct amplitudes affects the branching fractions and the relative weights of the helicity states.
}

{From an experimental point of view, decay channels with all-charged final states and intermediate resonances are particularly favorable for searches for bottom-charmed baryons.
Charged tracks facilitate reconstruction, while invariant-mass constraints from intermediate resonances help suppress combinatorial background.
The decay $\Xi_{bc}^+\to\Sigma_b^+\bar K^{*0}\to(\Lambda_b^0\pi^+)(K^-\pi^+)$ satisfies both criteria when the $\Lambda_b^0$ is reconstructed in an all-charged decay mode.
The upgraded LHCb detector~\cite{LHCb:2023hlw} has also substantially improved the reconstruction efficiency for doubly charmed baryons.
In the data collected in 2024, the signal yield of $\Xi_{cc}^{++}\to\Lambda_c^+K^-\pi^+\pi^+$ per unit of integrated luminosity was about four times that in Run~2~\cite{LHCb:2026pxn}.
With the large data sample collected by LHCb during Run~3, it may therefore be possible to observe the $\Xi_{bc}^+$ in the $\Lambda_b^0K^-\pi^+\pi^+$ final state.}

{Section~\ref{sec:framework} introduces the theoretical framework.
Section~\ref{sec:numerical} presents predictions for branching fractions, polarization observables, and $CP$ asymmetries.
We also compare the magnitudes of the topological amplitudes and discuss SU(3) flavor symmetry breaking.
The section concludes with a discussion of the prospects for observing the $\Xi_{bc}^+$ at LHCb.
Section~\ref{sec:conclusion} summarizes our findings.
Appendices~\ref{app:lagrangians} and~\ref{app:channels} give the strong interaction vertices and the amplitudes for individual decay channels, respectively.}

\section{Theoretical framework}
\label{sec:framework}
\begin{figure}[!t]
\centering
\includegraphics[width=0.32\textwidth]{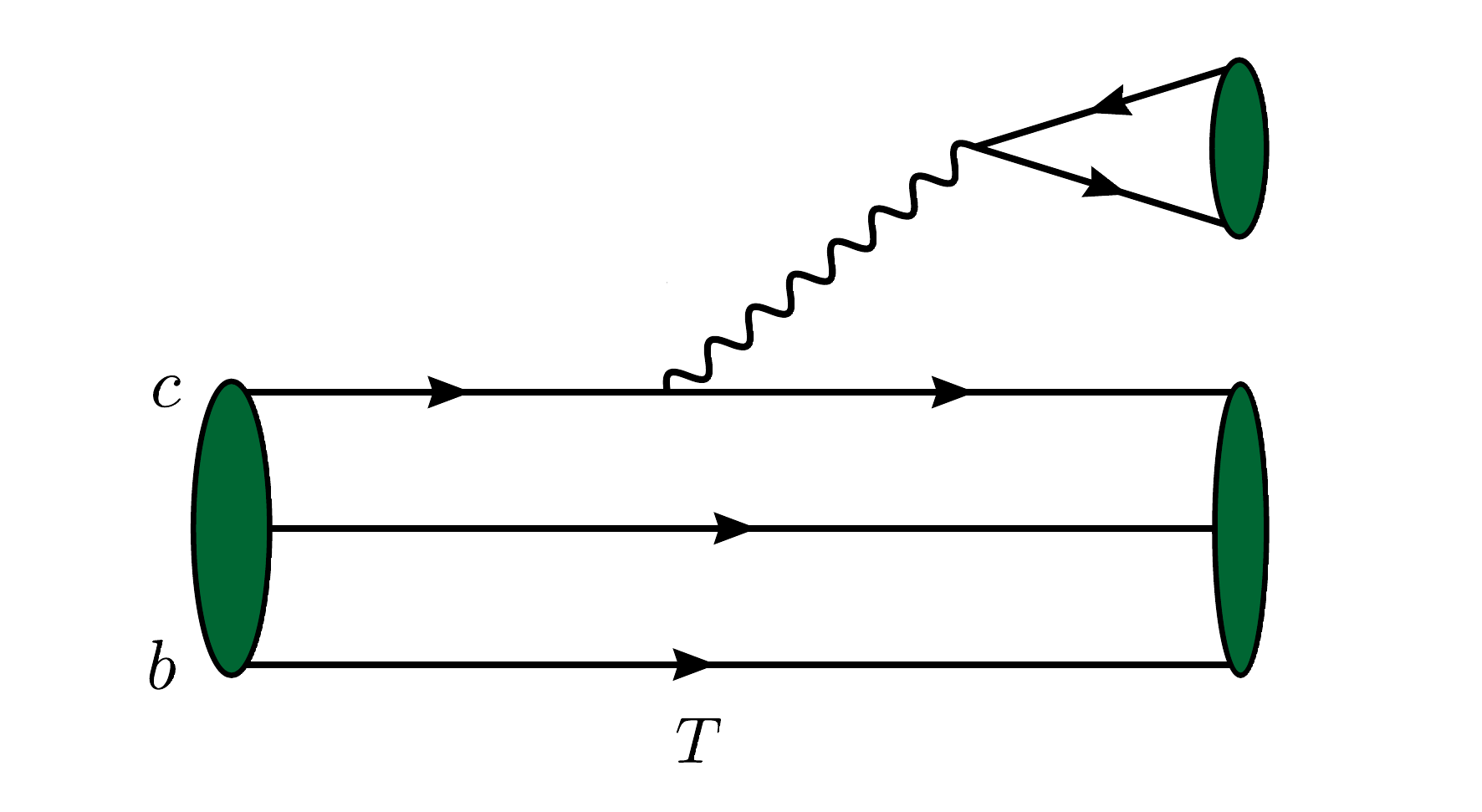}\hfill
\includegraphics[width=0.32\textwidth]{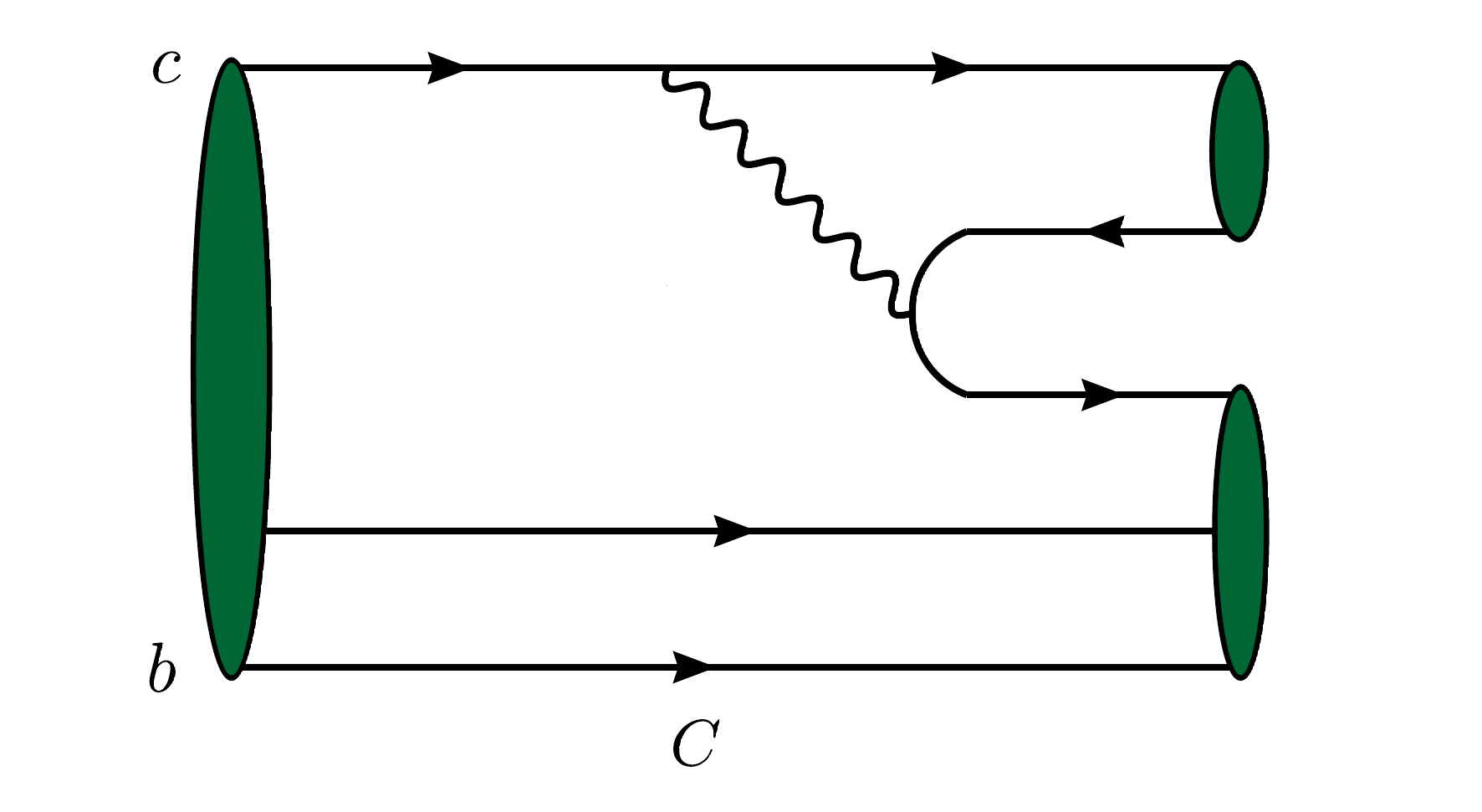}\hfill
\includegraphics[width=0.32\textwidth]{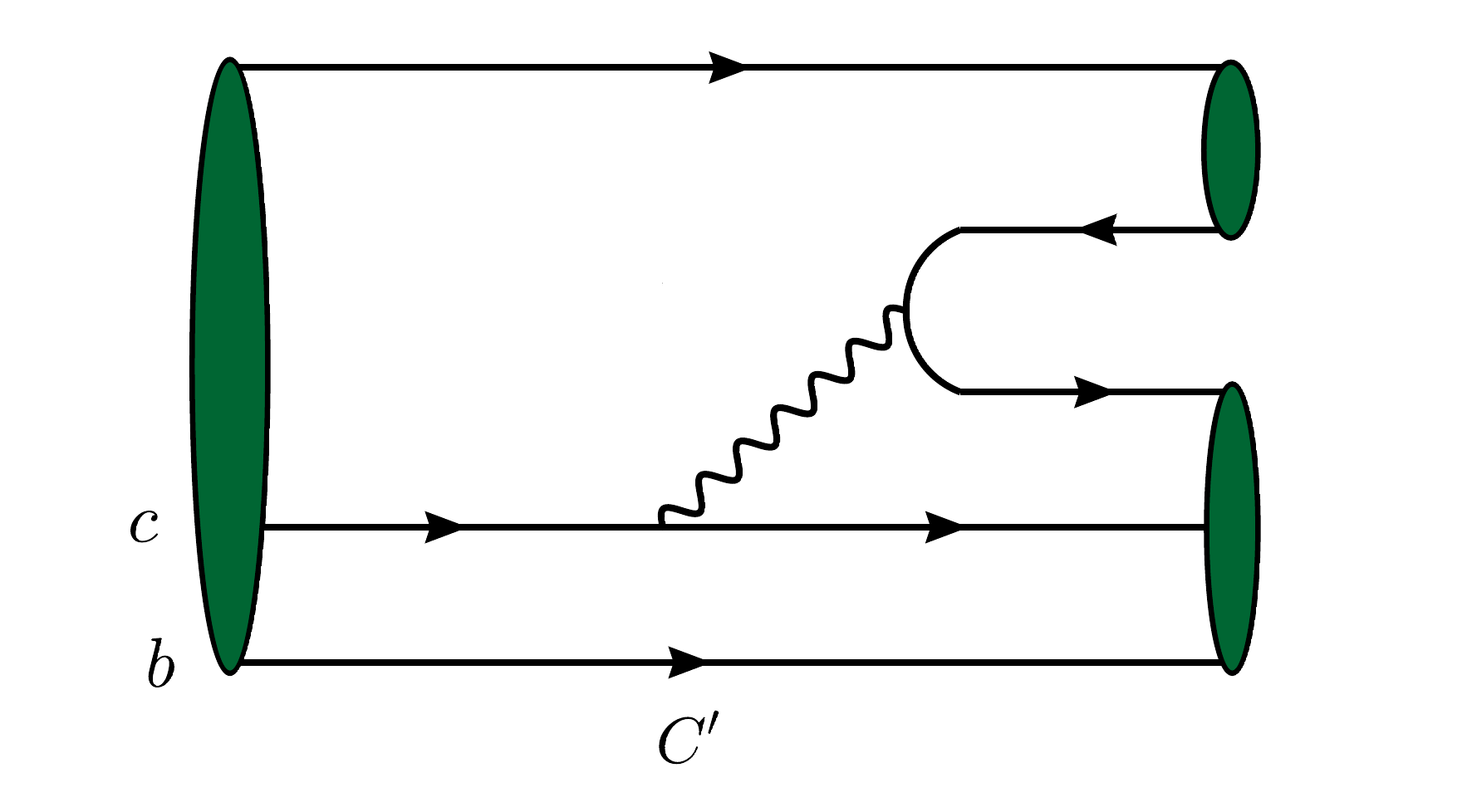}\par\medskip
\makebox[\textwidth][c]{%
\includegraphics[width=0.32\textwidth]{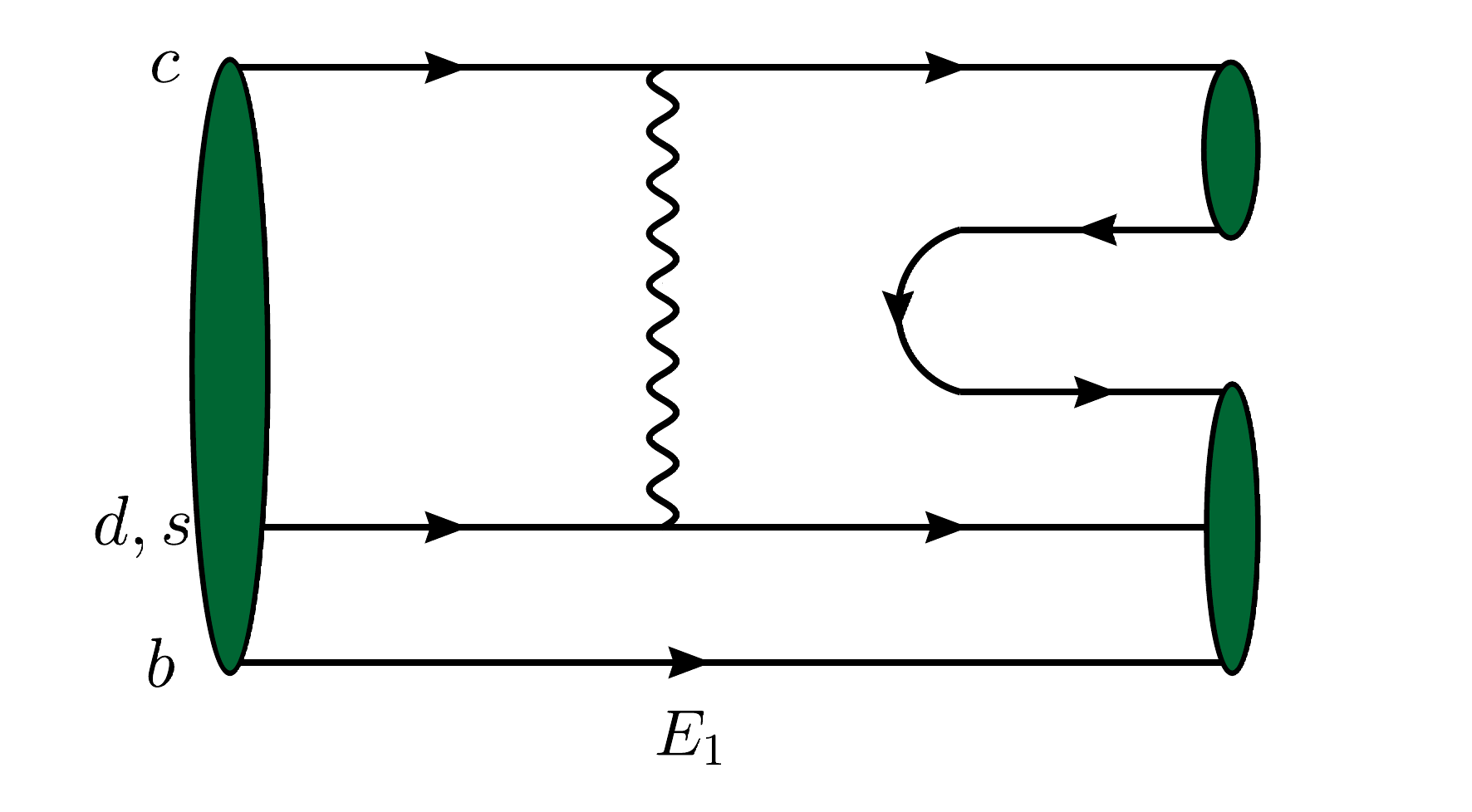}%
\hspace{0.02\textwidth}%
\includegraphics[width=0.32\textwidth]{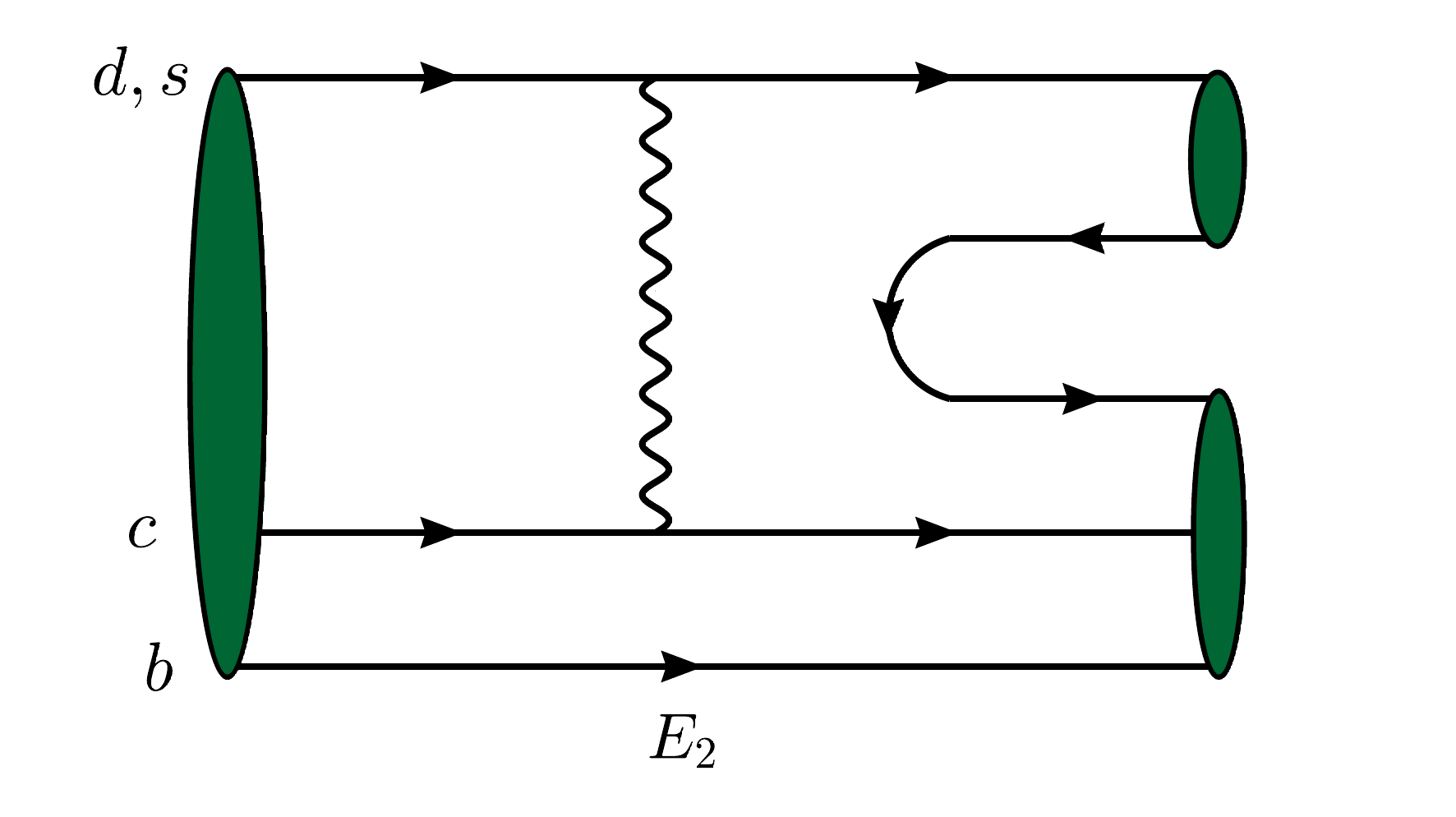}}
\caption{{The quark-level topologies for $\mathcal B_{bc}\to\mathcal B_bV$ decays.
In the order shown, the topological amplitudes are
$T$, $C$, $C'$, $E_1$, and $E_2$ for a final antitriplet bottom baryon
$\mathcal B_{\bar 3}$ and
$\widetilde T$, $\widetilde C$, $\widetilde C'$, $\widetilde E_1$, and
$\widetilde E_2$ for a final sextet bottom baryon $\mathcal B_6$.
Solid lines indicate quark flow, wavy lines represent the $W$ boson,
and shaded ovals denote hadrons. The bottom quark is a spectator at the weak vertex and remains in the final baryon.}}
\label{fig:quark-topologies}
\end{figure}

Figure~\ref{fig:quark-topologies} shows the quark-flow contractions for a bottom baryon and a light vector meson, following the notation of Refs.~\cite{Han:2021gkl,Hu:2026drh}. The bottom-quark line must end
in the final baryon. The color-favored external $W$-emission contraction
is denoted by $T$, the two internal-emission contractions by $C$ and
$C^{\prime}$, and the exchange contractions by $E_1$ and $E_2$. For $c\to q u\bar q'$, let $q_s$ denote the initial light spectator.
The ordered light-quark contents of the final baryon and vector are
$(q_s q;u\bar q')$ for $T$, $(q_s u;q\bar q')$ for $C$, and
$(u q;q_s\bar q')$ for $C^{\prime}$.
The exchange contractions require $q_s=q'$ and a created $r\bar r$
pair: their final contents are $(u r;q\bar r)$ for $E_1$ and
$(q r;u\bar r)$ for $E_2$, summed over $r=u,d,s$.
Contracting these routings with the ordered baryon flavor matrices and
the vector matrix gives the signs and normalization factors. The topology columns in Tables~\ref{tab:ms-t-rates}--\ref{tab:ms-ldonly-rates} list the resulting flavor-wavefunction contractions for each $\mathcal B_{bc}\to\mathcal B_bV$ mode.
The CKM factors in this classification belong to the specified
quark-flow contractions. The rescattering sum retains
the weak factor of each intermediate source. For example,
$\Xi_{bc}^0\to\Sigma_b^+\rho^-$ is classified by
$\lambda_d\widetilde E_1$, while its pion- and kaon-type weak sources
feed $\lambda_d$ and $\lambda_s$ contributions, respectively. 

We label the final vector and baryon momenta by $p_3$ and $p_4$,
respectively,
\begin{equation}
 \mathcal B_{bc}(p_i)\to \mathcal B_b(p_4)+V(p_3,\eps_3),\qquad p_i=p_3+p_4.
\end{equation}
The total amplitude combines the short-distance (SD) contribution from factorized direct $T/C$ terms with the LD contribution from hadronic rescattering,
\begin{equation}
 \Acal=\Acal_{\rm SD}+\Acal_{\rm LD},\qquad
 \Acal_{\rm LD}=\sum\Mcal(M_1,\mathcal B_2;X;\mathcal B_4).
 \label{eq:total-amplitude}
\end{equation}
Here $\Acal_{\rm SD}$ is the direct term and
$\Mcal(M_1,\mathcal B_2;X;\mathcal B_4)$ describes the rescattering
of the weakly produced $M_1\mathcal B_2$ pair into $V_3\mathcal B_4$
via exchange of $X$. The sum uses factorized $T$ amplitudes at the
weak vertex and effective strong vertices with an off-shell form
factor \cite{Han:2021gkl,Hu:2024uia,Hu:2026drh}.
Channels without direct $T/C$ terms have $\Acal_{\rm SD}=0$
and are populated entirely by rescattering within this model.
The relation between quark-level topological amplitudes and hadronic
rescattering diagrams has been studied in
Refs.~\cite{Wang:2021rhd,Wang:2022wrb,Lai:2025ryi}.

\subsection{Short-distance factorizable amplitudes}
\label{sec:factorization}

We use naive factorization for the direct amplitudes and weak
rescattering sources \cite{Bauer:1986bm,Han:2021azw,Hu:2024uia,Hu:2026drh}.
Factorization is a phenomenological input at the charm scale; its
heavy-quark-limit formulation for $B\to\pi\pi$ is discussed in
Ref.~\cite{Beneke:1999br}. Hadronic rescattering supplies the additional
nonfactorizable terms. The tree Hamiltonian is \cite{Jia:2024pyb}
\begin{equation}
 \mathcal H_{\rm eff}=\frac{G_F}{\sqrt2}
 \sum_{q,q'=d,s}V_{cq}^*V_{uq'}
 \left[C_1(\mu)O_1^{qq'}(\mu)+C_2(\mu)O_2^{qq'}(\mu)\right]+\hc,
 \label{eq:Heff}
\end{equation}
Here $q$ is the light quark produced by the charm current and $\bar q'$
is the antiquark produced with $u$, as in $c\to q u\bar q'$ above.
The constant $G_F$ is the Fermi constant and $C_{1,2}(\mu)$ are Wilson
coefficients. With $(\bar q_1q_2)_{V-A}=\bar q_1\gamma_\mu
(1-\gamma_5)q_2$, we define
\begin{equation}
 O_1^{qq'}=(\bar u_\alpha q'_\alpha)_{V-A}(\bar q_\beta c_\beta)_{V-A},
 \qquad O_2^{qq'}=(\bar u_\alpha q'_\beta)_{V-A}(\bar q_\beta c_\alpha)_{V-A}.
\end{equation}
The indices $\alpha,\beta$ denote color. In this operator ordering,
external and internal emission carry $a_1=C_1+C_2/N_c$ and
$a_2=C_2+C_1/N_c$, respectively, with $N_c=3$~\cite{Buchalla:1995vs}.
At $\mu\simeq m_c$, we adopt $a_1=1.07$ and $a_2=-0.017$
following Ref.~\cite{Han:2021gkl}.
We denote the CKM factors by
\begin{equation}
 \lambda_{sd}=V_{cs}^*V_{ud},\qquad
 \lambda_d=V_{cd}^*V_{ud},\qquad
 \lambda_s=V_{cs}^*V_{us},\qquad
 \lambda_{ds}=V_{cd}^*V_{us}.
\end{equation}
They correspond to CF, the two singly Cabibbo-suppressed (SCS), and
doubly Cabibbo-suppressed (DCS) weak transitions, respectively.

External $W$ emission factorizes into a meson decay current and a baryon transition current,
\begin{equation}
 \langle \mathcal B_b M|\mathcal H_{\rm eff}|\mathcal B_{bc}\rangle_{\rm SD}^{T}
 =\frac{G_F}{\sqrt2}V_{cq}^*V_{uq'}a_1
 \langle M|(\bar u q')_{V-A}|0\rangle
 \langle \mathcal B_b|(\bar qc)_{V-A}|\mathcal B_{bc}\rangle .
 \label{eq:sd-factorized}
\end{equation}
Here $M=P,V$, and the Lorentz indices of the currents are contracted. Internal emission follows after a Fierz transformation, with $a_1\to a_2$ and the appropriate reassignment of the currents. We use the meson-current conventions
\begin{equation}
 \langle P(q)|\bar u\gamma^\mu(1-\gamma_5)q'|0\rangle=\ii f_Pq^\mu,
 \qquad \langle V(q,\eps)|\bar u\gamma^\mu(1-\gamma_5)q'|0\rangle=f_Vm_V\eps^{*\mu}.
\end{equation}
The spin-$1/2$ baryon current is parameterized as
\begin{align}
 \langle \mathcal B_b(p_f)|\bar q\gamma_\mu(1-\gamma_5)c|\mathcal B_{bc}(p_i)\rangle
 & =\bar u_f\left[\gamma_\mu f_1(q^2)
 +\ii\sigma_{\mu\nu}\frac{q^\nu}{m_i}f_2(q^2)
 +\frac{q_\mu}{m_i}f_3(q^2)\right]u_i\notag\\
 &\quad-\bar u_f\left[\gamma_\mu g_1(q^2)
 +\ii\sigma_{\mu\nu}\frac{q^\nu}{m_i}g_2(q^2)
 +\frac{q_\mu}{m_i}g_3(q^2)\right]\gamma_5u_i,
 \label{eq:ff-definition}
\end{align}
where $q=p_i-p_f$ and $m_i,m_f$ are the parent and daughter baryon masses. The form-factor definitions follow Refs.~\cite{Wang:2017mqp,Hu:2020mxk}. Contracting this current with the meson current gives the invariant amplitudes used for both direct decays and weak rescattering sources,
\begin{align}
 \Acal(\mathcal B_{bc}\to \mathcal B_bP)&=\ii\bar u_f(A+B\gamma_5)u_i,
 \label{eq:weak-P}\\
 \Acal(\mathcal B_{bc}\to \mathcal B_bV)&=\bar u_f\left[A_1\gamma_\mu\gamma_5
 +A_2\frac{p_{f\mu}}{m_i}\gamma_5
 +B_1\gamma_\mu+B_2\frac{p_{f\mu}}{m_i}\right]u_i\eps^{*\mu}.
 \label{eq:sd-ab}
\end{align}
For a given weak transition, the coefficients for pseudoscalar emission are
\begin{equation}
 A=\kappa f_P(m_i-m_f)f_1(m_P^2),\qquad B=\kappa f_P(m_i+m_f)g_1(m_P^2),
\end{equation}
and those for vector emission are
\begin{align}
 A_1&=-\kappa f_Vm_V\left[g_1(m_V^2)
 +\frac{m_i-m_f}{m_i}g_2(m_V^2)\right],&
 A_2&=-2\kappa f_Vm_Vg_2(m_V^2),\notag\\
 B_1&=\kappa f_Vm_V\left[f_1(m_V^2)
 -\frac{m_i+m_f}{m_i}f_2(m_V^2)\right],&
 B_2&=2\kappa f_Vm_Vf_2(m_V^2),
 \label{eq:weak-coeff-vector}
\end{align}
where $\kappa=G_FV_{cq}^*V_{uq'}a_{1,2}/\sqrt2$ with $a_1$ for
external and $a_2$ for internal emission~\cite{Hu:2024uia,Hu:2026drh}.
For vector emission, $f_3$ and $g_3$ drop out because $\eps^*\cdot q=0$.
For pseudoscalar emission, their contributions are proportional to
$m_P^2$, with relative sizes that also depend on the transition form
factors. We omit these terms using the approximation and weak inputs
of Ref.~\cite{Hu:2024uia}. The triangle weak vertices use the same factorized $T$ amplitudes for $\mathcal B_{bc}\to M_1\mathcal B_2$, with $p_f,m_f$ replaced by $p_2,m_2$. For the representative channel, the $\Xi_b^{(\prime)0}\pi^+$ and $\Xi_b^{(\prime)0}\rho^+$ sources carry $a_1V_{cs}^*V_{ud}$. We evaluate their form factors at $m_\pi^2$ and $m_\rho^2$, respectively,
and include the sources in Eq.~\eqref{eq:total-amplitude}.

\subsection{Long-distance hadronic rescattering}
\label{sec:rescattering}

\begin{figure}[!t]
\centering
\begin{minipage}[t]{0.24\textwidth}\centering
\includegraphics[width=\linewidth]{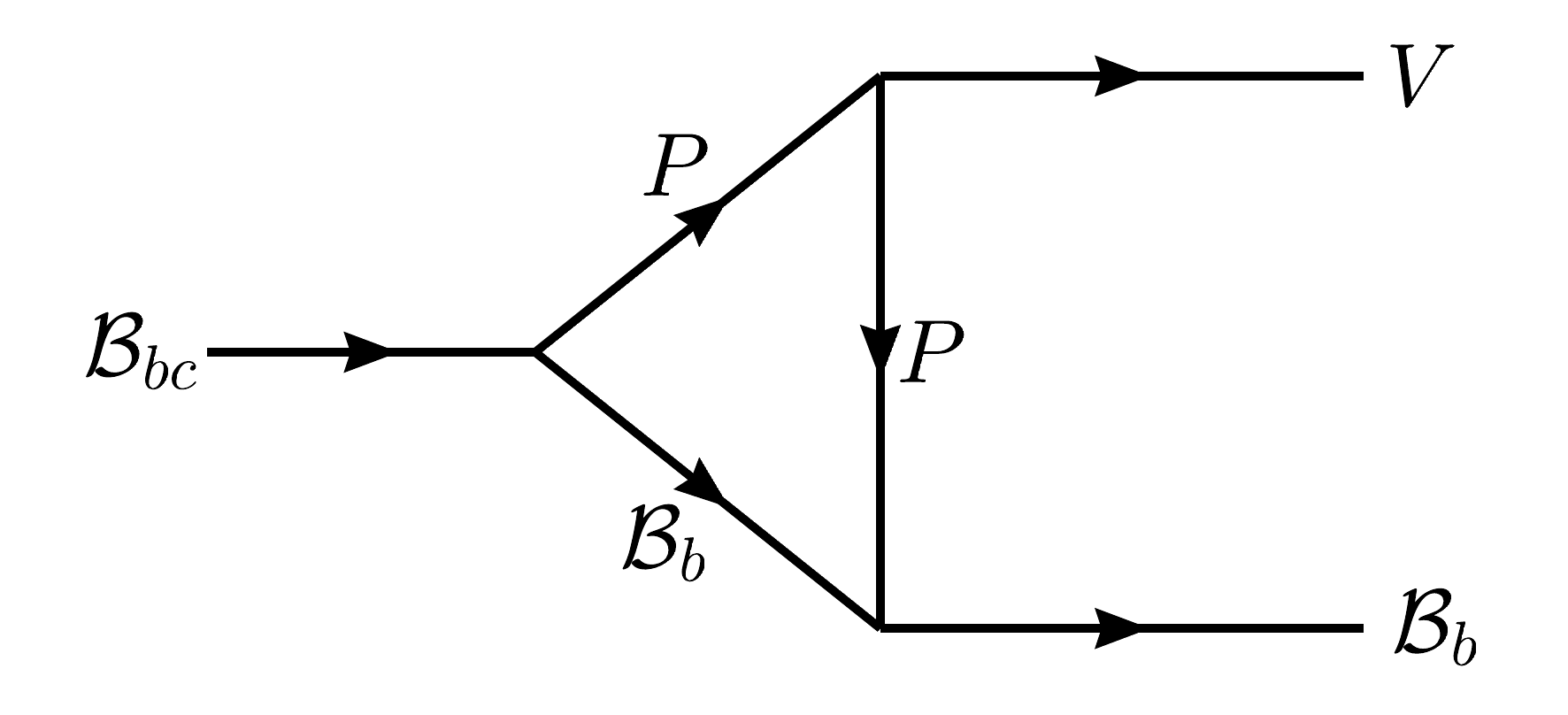}\par
{\scriptsize (a)}
\end{minipage}\hfill
\begin{minipage}[t]{0.24\textwidth}\centering
\includegraphics[width=\linewidth]{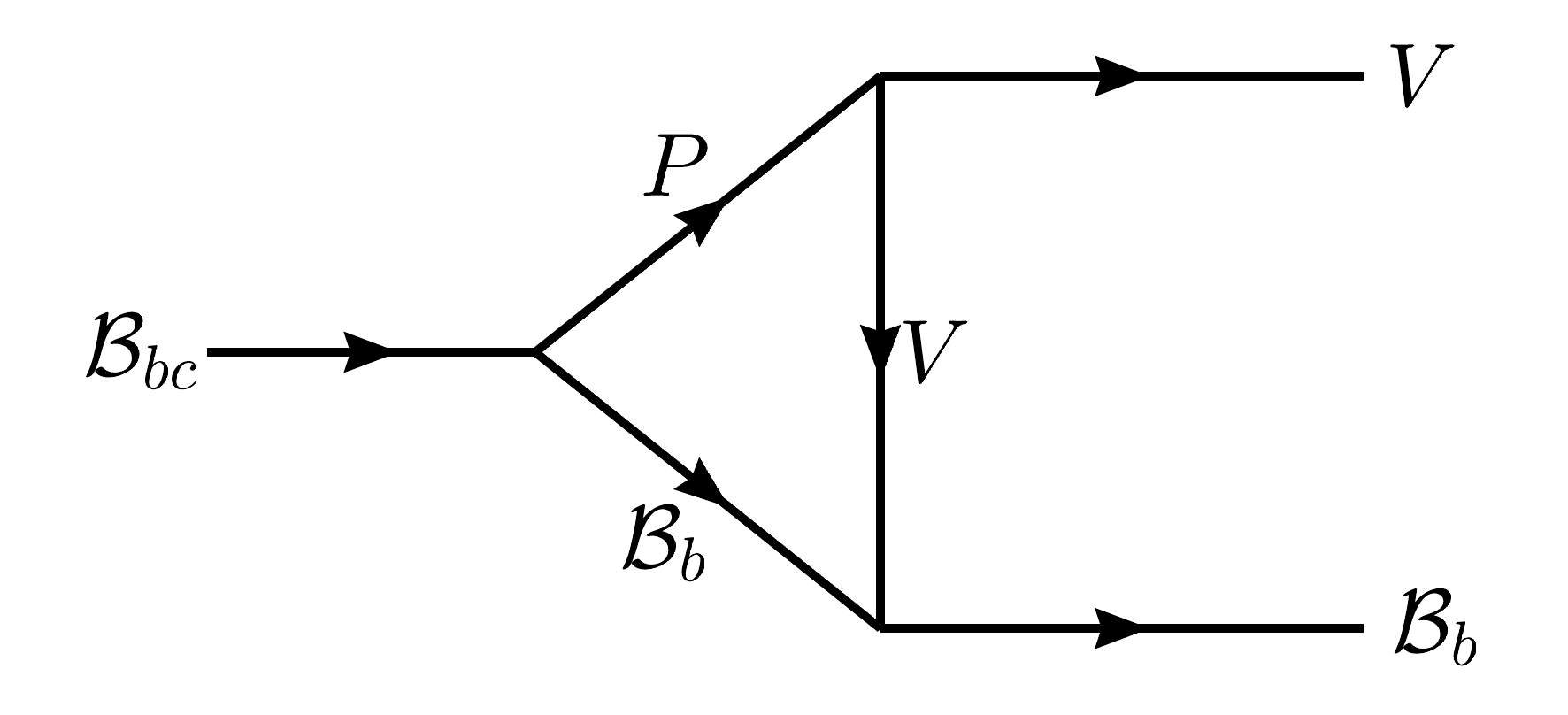}\par
{\scriptsize (b)}
\end{minipage}\hfill
\begin{minipage}[t]{0.24\textwidth}\centering
\includegraphics[width=\linewidth]{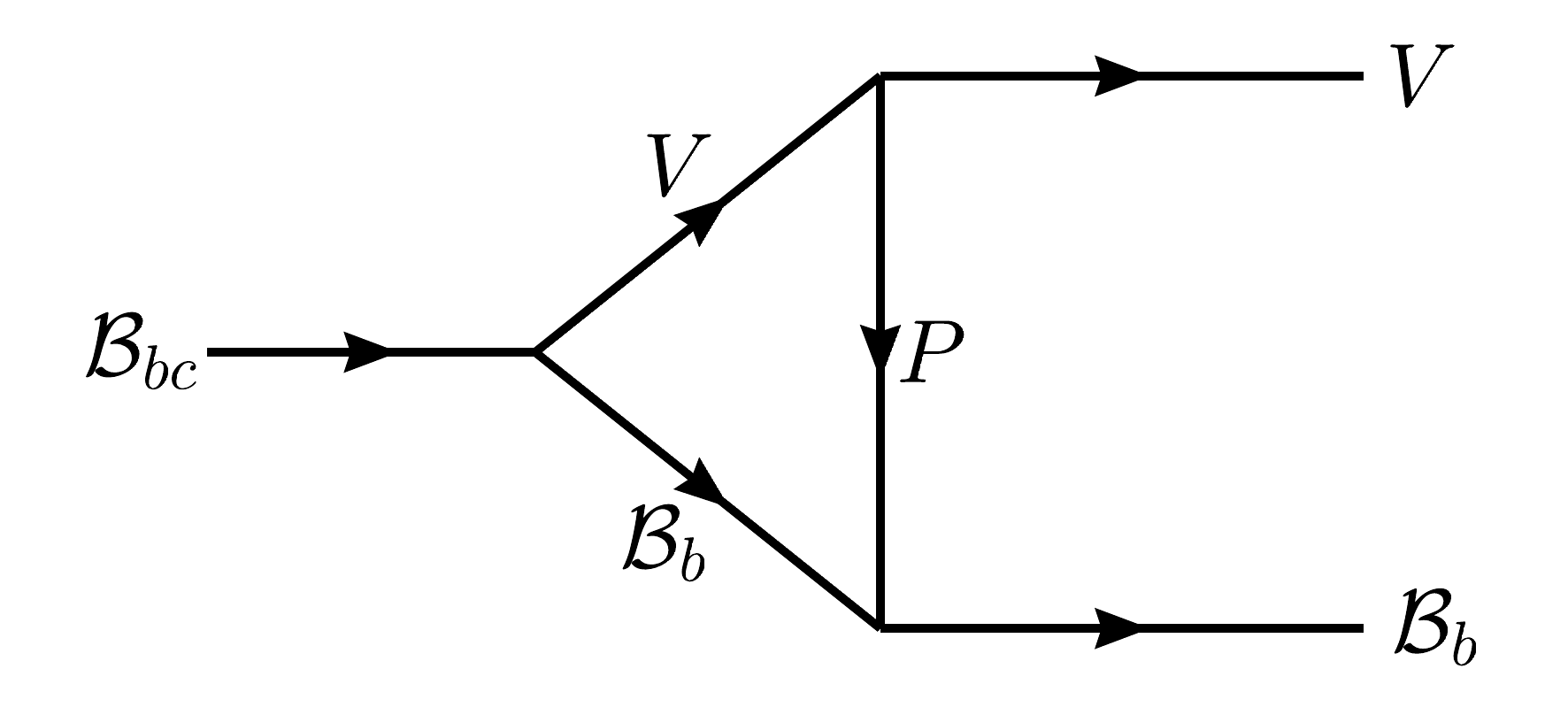}\par
{\scriptsize (c)}
\end{minipage}\hfill
\begin{minipage}[t]{0.24\textwidth}\centering
\includegraphics[width=\linewidth]{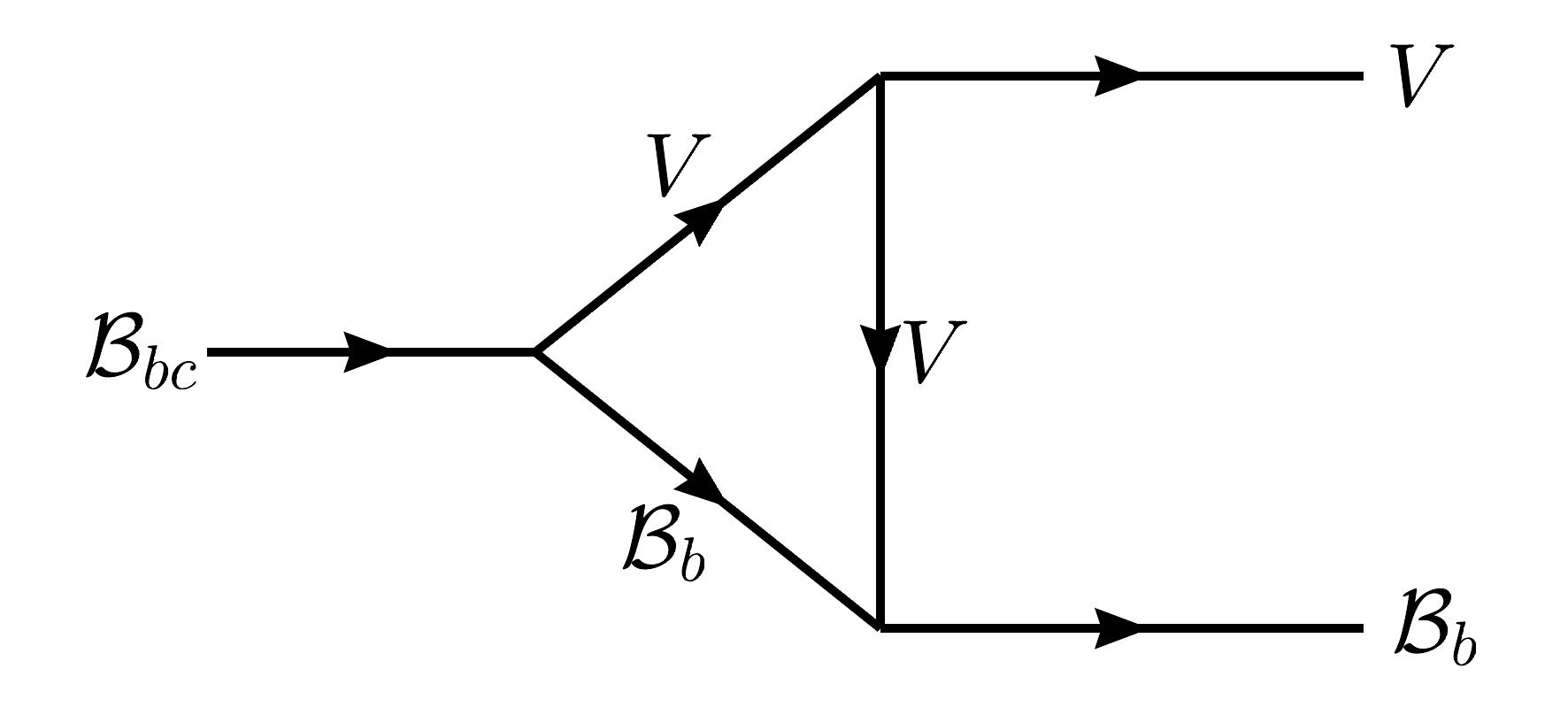}\par
{\scriptsize (d)}
\end{minipage}\hfill\medskip
\begin{minipage}[t]{0.24\textwidth}\centering
\includegraphics[width=\linewidth]{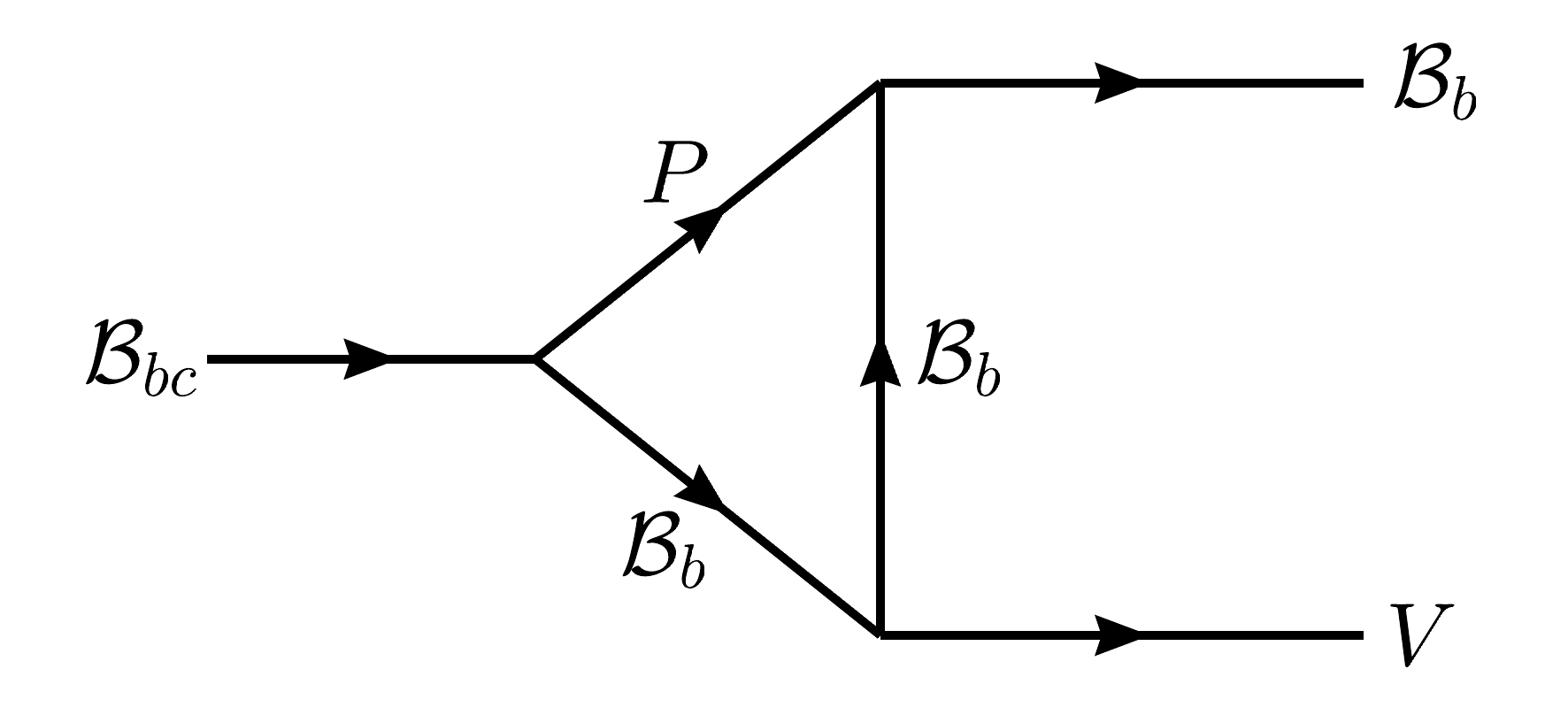}\par
{\scriptsize (e)}
\end{minipage}\hfill
\begin{minipage}[t]{0.24\textwidth}\centering
\includegraphics[width=\linewidth]{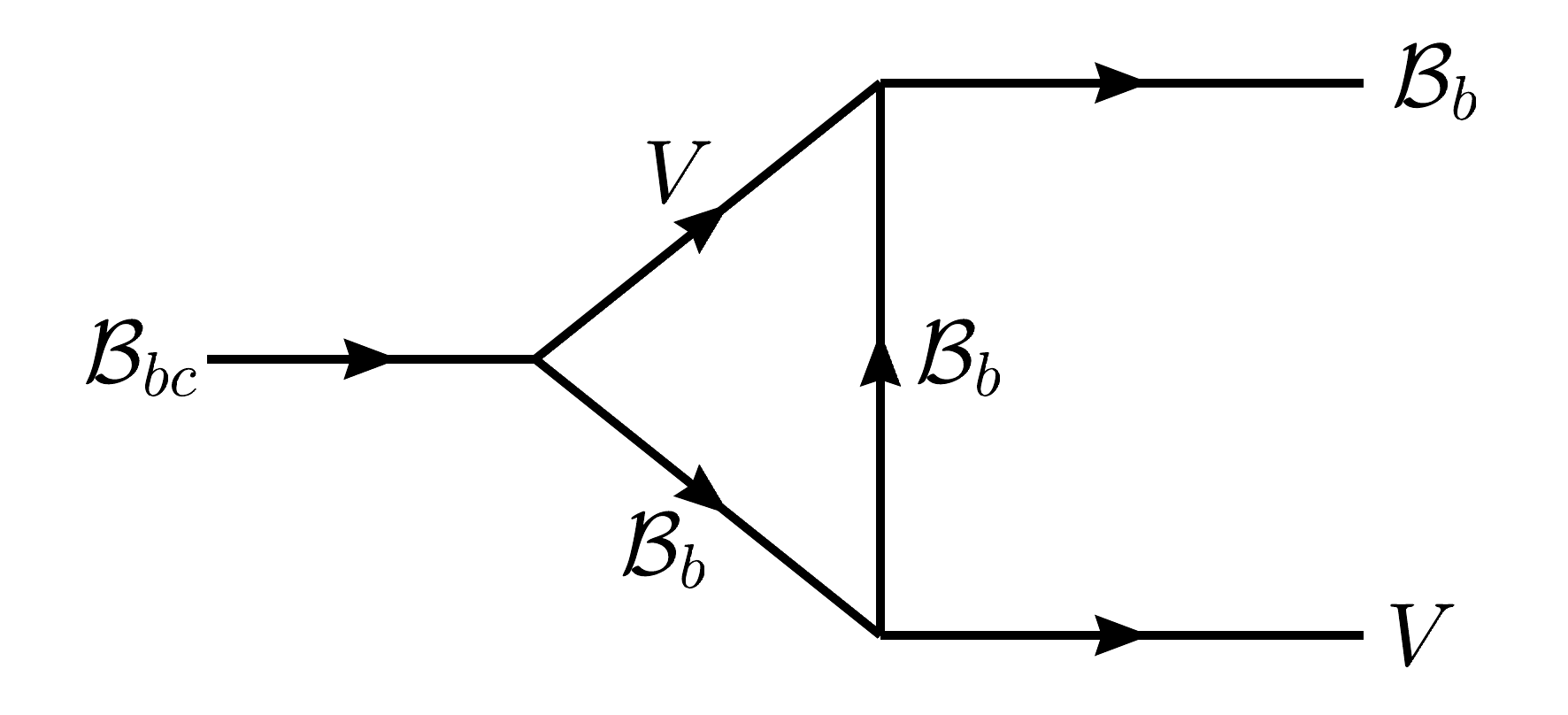}\par
{\scriptsize (f)}
\end{minipage}\hfill
\begin{minipage}[t]{0.24\textwidth}\centering
\includegraphics[width=\linewidth]{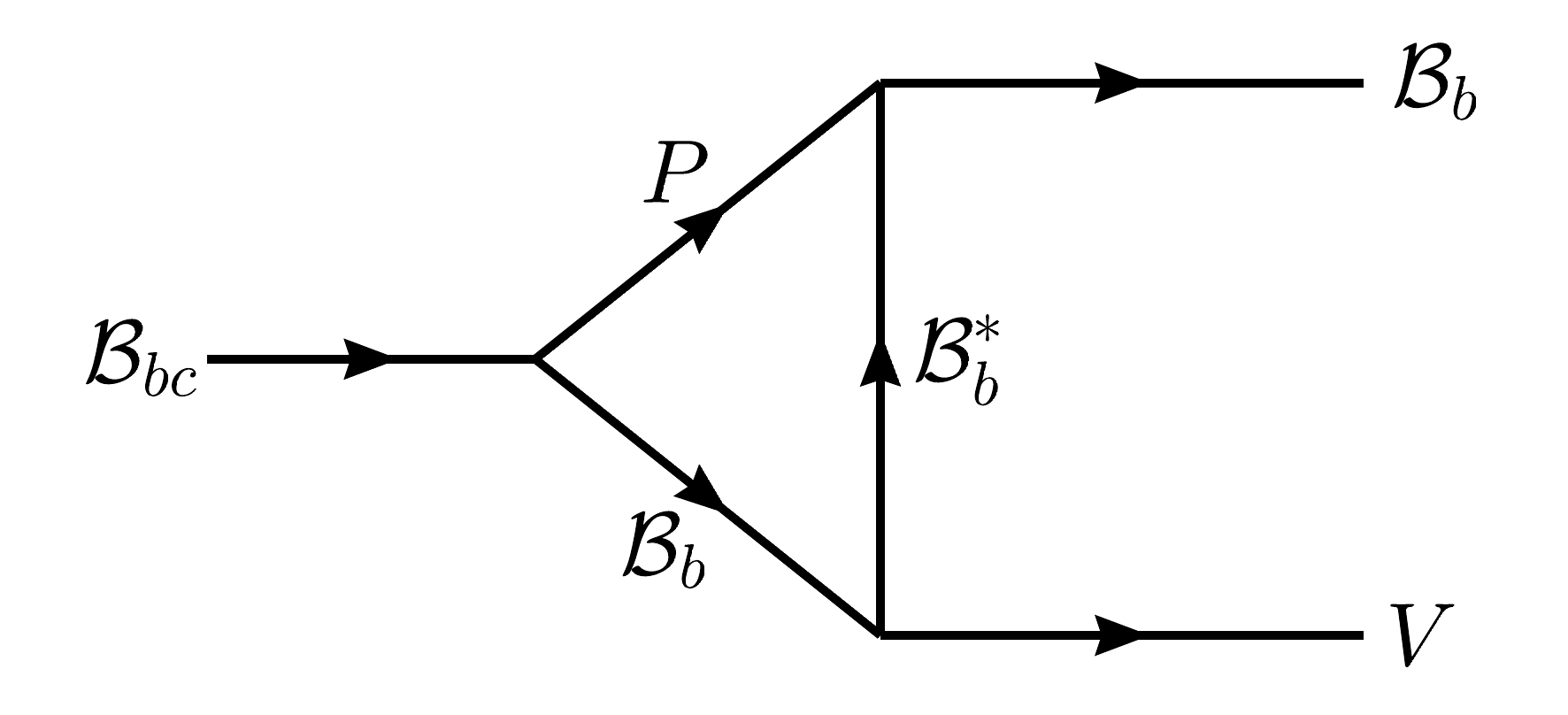}\par
{\scriptsize (g)}
\end{minipage}\hfill
\begin{minipage}[t]{0.24\textwidth}\centering
\includegraphics[width=\linewidth]{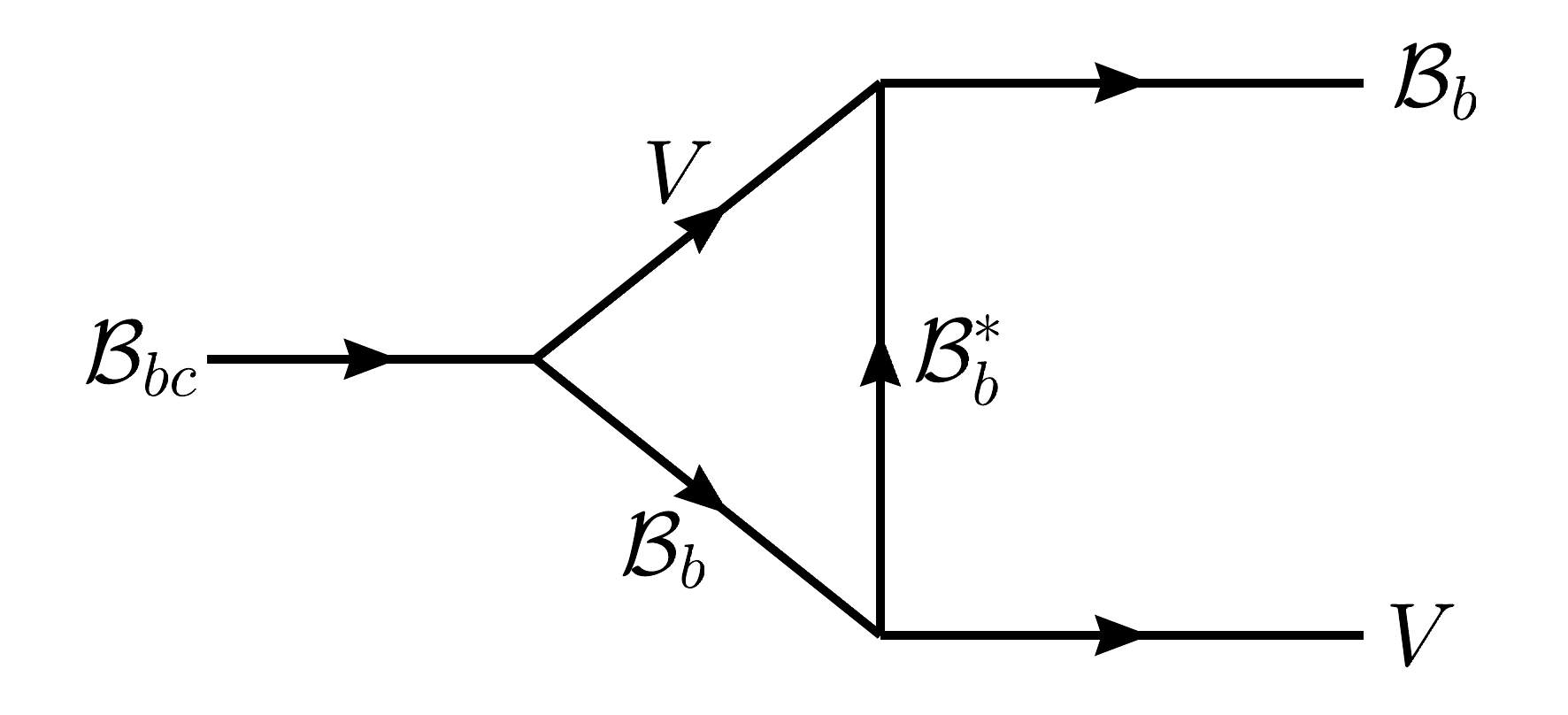}\par
{\scriptsize (h)}
\end{minipage}
\caption{The eight triangle topologies for
$\mathcal B_{bc}\to V_3\mathcal B_4$ rescattering.
Panels (a)--(d) show light-meson exchange, panels (e) and (f) show
spin-$1/2$ bottom-baryon exchange, and panels (g) and (h) show
spin-$3/2$ bottom-baryon exchange.}
\label{fig:triangle-classes}
\end{figure}

The LD amplitudes arise from weak production of a
meson--baryon pair followed by hadronic rescattering,
\begin{equation}
 \mathcal B_{bc}(p_i)\to M_1(p_1)\mathcal B_2(p_2)
 \to V_3(p_3)\mathcal B_4(p_4).
\end{equation}
We write the triangle amplitude as
$\Mcal(M_1,\mathcal B_2;X;\mathcal B_4)$, where the arguments
specify the meson and baryon produced at the weak vertex, the exchanged
hadron, and the final baryon, respectively. For each decay channel, the parent baryon and the final vector meson $V_3$ have uniquely specified spin and flavor quantum numbers and are fixed in
the classification. Figure~\ref{fig:triangle-classes} shows eight
topologies, classified
by the weakly produced meson ($P_1$ or $V_1$) and the exchanged
hadron ($P_k$, $V_k$, a spin-$1/2$ bottom baryon, or a spin-$3/2$
bottom baryon). We retain only ground-state hadrons.
\begin{itemize}
    \item Each spin-$1/2$ bottom-baryon line can belong to the antitriplet
$\mathcal B_{\bar3}$ or the sextet $\mathcal B_6$, while the spin-$3/2$
exchange belongs to $\mathcal B_6^*$.
    \item Resolving these assignments gives $4\times4$ meson-exchange diagrams,
$2\times8$ spin-$1/2$ exchange diagrams, and $2\times4$ spin-$3/2$
exchange diagrams, for a total of 40 directed triangle diagrams at
the multiplet level. For a given decay channel, we retain the charge
assignments with nonzero flavor coefficients at both strong vertices.
    \item The 40 diagrams are described by twelve Lorentz structures. Each of
panels (a)--(f) has one structure common to its multiplet assignments.
For spin-$3/2$ exchange, the vector couplings to $\mathcal B_{\bar3}$
and $\mathcal B_6$ have different tensors [Eq.~\eqref{eq:lag-star}].
This gives two structures in panel (g), where only the vertex attached
to the intermediate baryon is a vector vertex, and four in panel (h),
where both strong vertices involve vector mesons. Thus the number
of Lorentz structures is $4+2+2+4=12$.
\end{itemize}

Earlier studies of doubly heavy baryon decays~\cite{Han:2021azw,Han:2021gkl}
used the Cutkosky rules~\cite{Cutkosky:1960sp} to evaluate the absorptive
contribution by putting the two hadrons produced at the weak vertex on shell.
Following Refs.~\cite{Hu:2024uia,Jia:2024pyb,Hu:2026drh}, we evaluate
the full four-dimensional loop integrals. The dispersive and absorptive
parts of each triangle amplitude are thus obtained from the same integral.
We use $k=p_1-p_3=p_4-p_2$ for meson exchange
and $k=p_2-p_3=p_4-p_1$ for baryon exchange.
To account for the off-shell dependence of the strong vertices, we
attach a form factor to the exchanged propagator \cite{Cheng:2004ru},
\begin{equation}
 F_k(k^2,n)=
 \left(\frac{\Lambda_k^2-m_k^2}{\Lambda_k^2-k^2}\right)^n,
 \label{eq:off-shell-ff}
\end{equation}
where $m_k$ is the exchanged-hadron mass. We use one squared-monopole
factor $\mathcal R_k=F_k(k^2,2)$ per exchanged propagator, with
\begin{equation}
 \Lambda_k=m_k+\eta\Lambda_{\rm QCD},
 \label{eq:cutoff-definition}
\end{equation}
where $\eta$ is a dimensionless phenomenological parameter common to
all exchanges and $\Lambda_{\rm QCD}=330~{\rm MeV}$ \cite{Hu:2026drh}.
The common scalar factor is
\begin{equation}
 \mathcal D_k=
 \frac{(\Lambda_k^2-m_k^2)^2}{
 (p_1^2-m_1^2+\ii 0)(p_2^2-m_2^2+\ii 0)
 (k^2-m_k^2+\ii 0)(k^2-\Lambda_k^2+\ii 0)^2}.
 \label{eq:Dtriangle}
\end{equation}
The vector propagator numerator and the tensor part of the
spin-$3/2$ numerator are
\begin{align}
 P^{\mu\nu}(q;m)
 &=-g^{\mu\nu}+\frac{q^\mu q^\nu}{q^2},
 \notag\\
 R^{\mu\nu}(k;m_k)
 &=-g^{\mu\nu}+\frac{\gamma^\mu\gamma^\nu}{3}
 +\frac{\gamma^\mu k^\nu-\gamma^\nu k^\mu}{3m_k}
 +\frac{2k^\mu k^\nu}{3m_k^2}.
 \label{eq:propagators}
\end{align}
In the triangle amplitudes below, $a,b,c\in\{\bar3,6\}$ label the spin-$1/2$
multiplets of the intermediate, final, and exchanged baryons,
respectively. Masses and weak coefficients are evaluated for the
selected physical channel. The strong couplings include the oriented
flavor coefficients of the corresponding vertices.

\begingroup
\interdisplaylinepenalty=10000

\begin{itemize}
\item \textit{Meson exchange.} Panels (a)--(d) of Fig.~\ref{fig:triangle-classes} give the following
four expressions, each with four assignments of $(a,b)$:
\end{itemize}
\begin{align}
 \Mcal(P_1,\mathcal B_a;P_k;\mathcal B_b)
 &=-\ii\int\frac{d^4k}{(2\pi)^4}
 G_{V_3P_1P_k}G_{P_k\mathcal B_a\mathcal B_b}
 \,\bar u_4\gamma_5(\slashed p_2+m_2)
 \notag\\
 &\qquad\times (A+B\gamma_5)u_i
 (p_1+k)_\lambda\eps_3^{*\lambda}\mathcal D_k,
 \label{eq:triangle-PBP}\\
 \Mcal(P_1,\mathcal B_a;V_k;\mathcal B_b)
 &=-\int\frac{d^4k}{(2\pi)^4}
 \frac{G_{V_3V_kP_1}}{\sqrt{m_km_3}}\,
 \bar u_4
 \left[G^{(1)}_{V_k\mathcal B_a\mathcal B_b}\gamma^\nu
 -\ii\frac{G^{(2)}_{V_k\mathcal B_a\mathcal B_b}}{m_2+m_4}
 \sigma^{\mu\nu}k_\mu\right]
 \notag\\
 &\qquad\times(\slashed p_2+m_2)(A+B\gamma_5)u_i\,
 P_{\nu\tau}(k;m_k)\epsilon_{\alpha\beta\delta}{}^\tau
 p_3^\alpha\eps_3^{*\beta}p_1^\delta\mathcal D_k,
 \label{eq:triangle-PBV}\\
 \Mcal(V_1,\mathcal B_a;P_k;\mathcal B_b)
 &=\int\frac{d^4k}{(2\pi)^4}
 \frac{G_{V_3V_1P_k}G_{P_k\mathcal B_a\mathcal B_b}}
      {\sqrt{m_1m_3}}\,
 \bar u_4\gamma_5(\slashed p_2+m_2)
 \notag\\
 &\qquad\times
 \left[A_1\gamma_\rho\gamma_5
 +A_2\frac{p_{2\rho}}{m_i}\gamma_5
 +B_1\gamma_\rho+B_2\frac{p_{2\rho}}{m_i}\right]u_i\,
 P^{\rho\tau}(p_1;m_1)\epsilon_{\alpha\beta\delta\tau}
 p_3^\alpha\eps_3^{*\beta}k^\delta\mathcal D_k,
 \label{eq:triangle-VBP}\\
 \Mcal(V_1,\mathcal B_a;V_k;\mathcal B_b)
 &=\ii\int\frac{d^4k}{(2\pi)^4}
 \frac{G_{V_3V_1V_k}}{\sqrt{2}}\,
 \bar u_4
 \left[G^{(1)}_{V_k\mathcal B_a\mathcal B_b}\gamma^\nu
 -\ii\frac{G^{(2)}_{V_k\mathcal B_a\mathcal B_b}}{m_2+m_4}
 \sigma^{\mu\nu}k_\mu\right]
 \notag\\
 &\qquad\times(\slashed p_2+m_2)
 \left[A_1\gamma_\rho\gamma_5
 +A_2\frac{p_{2\rho}}{m_i}\gamma_5
 +B_1\gamma_\rho+B_2\frac{p_{2\rho}}{m_i}\right]u_i
 \notag\\
 &\qquad\times\Big[
 (p_1+k)_\alpha\eps_3^{*\alpha}
 P^{\rho\beta}(p_1;m_1)P_{\nu\beta}(k;m_k)
 -(p_1+p_3)_\alpha P_\nu{}^\alpha(k;m_k)
 \eps_3^{*\beta}P^\rho{}_\beta(p_1;m_1)
 \notag\\
 &\qquad\qquad
 +(p_3-k)_\alpha P^{\rho\alpha}(p_1;m_1)
 \eps_3^{*\beta}P_{\nu\beta}(k;m_k)\Big]\mathcal D_k .
 \label{eq:triangle-VBV}
\end{align}

\begin{itemize}
\item \textit{Spin-$1/2$ baryon exchange.} Panels (e) and (f) give two expressions, each with eight assignments
of $(a,c,b)$:
\end{itemize}
\begin{align}
 \Mcal(P_1,\mathcal B_a;\mathcal B_c;\mathcal B_b)
 &=-\ii\int\frac{d^4k}{(2\pi)^4}G_{P_1\mathcal B_c\mathcal B_b}
 \,\bar u_4\gamma_5(\slashed k+m_k)
 \notag\\
 &\qquad\times
 \left[G^{(1)}_{V_3\mathcal B_a\mathcal B_c}\gamma^\lambda
 +\ii\frac{G^{(2)}_{V_3\mathcal B_a\mathcal B_c}}{m_2+m_k}
 \sigma^{\mu\lambda}p_{3\mu}\right]
 (\slashed p_2+m_2)(A+B\gamma_5)u_i\,
 \eps_{3\lambda}^*\mathcal D_k,
 \label{eq:triangle-PBB}\\
 \Mcal(V_1,\mathcal B_a;\mathcal B_c;\mathcal B_b)
 &=\ii\int\frac{d^4k}{(2\pi)^4}\,
 \bar u_4
 \left[G^{(1)}_{V_1\mathcal B_c\mathcal B_b}\gamma^\nu
 -\ii\frac{G^{(2)}_{V_1\mathcal B_c\mathcal B_b}}{m_k+m_4}
 \sigma^{\mu\nu}p_{1\mu}\right]
 (\slashed k+m_k)
 \notag\\
 &\qquad\times
 \left[G^{(1)}_{V_3\mathcal B_a\mathcal B_c}\gamma^\lambda
 +\ii\frac{G^{(2)}_{V_3\mathcal B_a\mathcal B_c}}{m_2+m_k}
 \sigma^{\alpha\lambda}p_{3\alpha}\right](\slashed p_2+m_2)
 \notag\\
 &\qquad\times
 \left[A_1\gamma_\rho\gamma_5
 +A_2\frac{p_{2\rho}}{m_i}\gamma_5
 +B_1\gamma_\rho+B_2\frac{p_{2\rho}}{m_i}\right]u_i\,
 P^\rho{}_\nu(p_1;m_1)\eps_{3\lambda}^*\mathcal D_k .
 \label{eq:triangle-VBB}
\end{align}

\begin{itemize}
\item \textit{Spin-$3/2$ baryon exchange.} For panel (g), the intermediate baryon fixes the tensor at the
$V_3$ vertex. In each expression below, the upper (lower) sign
corresponds to a final antitriplet (sextet) baryon and follows from
the pseudoscalar vertex in Eq.~\eqref{eq:lag-star}:
\end{itemize}
\begin{align}
 \Mcal(P_1,\mathcal B_{\bar3};\mathcal B_6^*;\mathcal B_b)
 &=\pm\int\frac{d^4k}{(2\pi)^4}
 G_{P_1\mathcal B_6^*\mathcal B_b}
 G_{V_3\mathcal B_6^*\mathcal B_{\bar3}}
 \,p_1^\mu\bar u_4(\slashed k+m_k)R_{\mu\sigma}(k;m_k)
 \notag\\
 &\qquad\times\epsilon^{\alpha\beta\sigma\lambda}p_{3\alpha}k_\beta
 (\slashed p_2+m_2)(A+B\gamma_5)u_i\,
 \eps_{3\lambda}^*\mathcal D_k,
 \label{eq:triangle-PBstarH}\\
 \Mcal(P_1,\mathcal B_6;\mathcal B_6^*;\mathcal B_b)
 &=\pm\ii\int\frac{d^4k}{(2\pi)^4}
 G_{P_1\mathcal B_6^*\mathcal B_b}
 G_{V_3\mathcal B_6^*\mathcal B_6}
 \,p_1^\mu\bar u_4(\slashed k+m_k)R_{\mu\sigma}(k;m_k)
 \notag\\
 &\qquad\times(\slashed p_3g^{\sigma\lambda}
 -p_3^\sigma\gamma^\lambda)\gamma_5
 (\slashed p_2+m_2)(A+B\gamma_5)u_i\,
 \eps_{3\lambda}^*\mathcal D_k .
 \label{eq:triangle-PBstarS}
\end{align}
For panel (h), the $V_1$ and $V_3$ vertices depend on the final and
intermediate baryons, respectively, giving four structures:
\begin{align}
 \Mcal(V_1,\mathcal B_{\bar3};\mathcal B_6^*;\mathcal B_{\bar3})
 &=\ii\int\frac{d^4k}{(2\pi)^4}
 G_{V_1\mathcal B_6^*\mathcal B_{\bar3}}
 G_{V_3\mathcal B_6^*\mathcal B_{\bar3}}
 \,\bar u_4\epsilon^{\alpha\beta\kappa\nu}p_{1\alpha}p_{4\beta}
 P_\nu{}^\rho(p_1;m_1)
 \notag\\
 &\qquad\times(\slashed k+m_k)R_{\kappa\sigma}(k;m_k)
 \epsilon^{\delta\zeta\sigma\lambda}p_{3\delta}k_\zeta
 (\slashed p_2+m_2)
 \notag\\
 &\qquad\times
 \left[A_1\gamma_\rho\gamma_5
 +A_2\frac{p_{2\rho}}{m_i}\gamma_5
 +B_1\gamma_\rho+B_2\frac{p_{2\rho}}{m_i}\right]u_i\,
 \eps_{3\lambda}^*\mathcal D_k,
 \label{eq:triangle-VBstarHH}\\
 \Mcal(V_1,\mathcal B_{\bar3};\mathcal B_6^*;\mathcal B_6)
 &=-\int\frac{d^4k}{(2\pi)^4}
 G_{V_1\mathcal B_6^*\mathcal B_6}
 G_{V_3\mathcal B_6^*\mathcal B_{\bar3}}
 \,\bar u_4\gamma_5
 (\slashed p_1g^{\kappa\nu}-p_1^\kappa\gamma^\nu)
 P_\nu{}^\rho(p_1;m_1)
 \notag\\
 &\qquad\times(\slashed k+m_k)R_{\kappa\sigma}(k;m_k)
 \epsilon^{\delta\zeta\sigma\lambda}p_{3\delta}k_\zeta
 (\slashed p_2+m_2)
 \notag\\
 &\qquad\times
 \left[A_1\gamma_\rho\gamma_5
 +A_2\frac{p_{2\rho}}{m_i}\gamma_5
 +B_1\gamma_\rho+B_2\frac{p_{2\rho}}{m_i}\right]u_i\,
 \eps_{3\lambda}^*\mathcal D_k,
 \label{eq:triangle-VBstarSH}\\
 \Mcal(V_1,\mathcal B_6;\mathcal B_6^*;\mathcal B_{\bar3})
 &=-\int\frac{d^4k}{(2\pi)^4}
 G_{V_1\mathcal B_6^*\mathcal B_{\bar3}}
 G_{V_3\mathcal B_6^*\mathcal B_6}
 \,\bar u_4\epsilon^{\alpha\beta\kappa\nu}p_{1\alpha}p_{4\beta}
 P_\nu{}^\rho(p_1;m_1)
 \notag\\
 &\qquad\times(\slashed k+m_k)R_{\kappa\sigma}(k;m_k)
 (\slashed p_3g^{\sigma\lambda}-p_3^\sigma\gamma^\lambda)
 \gamma_5(\slashed p_2+m_2)
 \notag\\
 &\qquad\times
 \left[A_1\gamma_\rho\gamma_5
 +A_2\frac{p_{2\rho}}{m_i}\gamma_5
 +B_1\gamma_\rho+B_2\frac{p_{2\rho}}{m_i}\right]u_i\,
 \eps_{3\lambda}^*\mathcal D_k,
 \label{eq:triangle-VBstarHS}\\
 \Mcal(V_1,\mathcal B_6;\mathcal B_6^*;\mathcal B_6)
 &=-\ii\int\frac{d^4k}{(2\pi)^4}
 G_{V_1\mathcal B_6^*\mathcal B_6}
 G_{V_3\mathcal B_6^*\mathcal B_6}
 \,\bar u_4\gamma_5
 (\slashed p_1g^{\kappa\nu}-p_1^\kappa\gamma^\nu)
 P_\nu{}^\rho(p_1;m_1)
 \notag\\
 &\qquad\times(\slashed k+m_k)R_{\kappa\sigma}(k;m_k)
 (\slashed p_3g^{\sigma\lambda}-p_3^\sigma\gamma^\lambda)
 \gamma_5(\slashed p_2+m_2)
 \notag\\
 &\qquad\times
 \left[A_1\gamma_\rho\gamma_5
 +A_2\frac{p_{2\rho}}{m_i}\gamma_5
 +B_1\gamma_\rho+B_2\frac{p_{2\rho}}{m_i}\right]u_i\,
 \eps_{3\lambda}^*\mathcal D_k .
 \label{eq:triangle-VBstarSS}
\end{align}

\endgroup

We use FeynCalc~\cite{Shtabovenko:2016sxi} to reduce the tensor integrals
to scalar one-loop functions~\cite{Passarino:1978jh,tHooft:1978jhc}
and Package-X~\cite{Patel:2015tea} to evaluate these functions.
The resulting complex amplitudes are summed coherently with the direct
amplitude as in Eq.~\eqref{eq:total-amplitude}.
In Appendix~\ref{app:channels}, we use $\Mcal(M_1,\mathcal B_2;X)$ for simplicity, because the final baryon is fixed by the decay channel.

\section{Numerical results and discussion}
\label{sec:numerical}

\subsection{Input parameters}
\label{sec:inputs}

The numerical calculation uses hadron masses and lifetimes together
with inputs for the weak production and strong rescattering vertices.
The central predictions and their cutoff uncertainties are evaluated
with the same hadronic and weak inputs.

\begin{enumerate}
\item \textit{Masses and lifetimes.}
We take the parent masses and lifetimes from the sources in
Table~\ref{tab:weak-inputs}. The parents $\Xi_{bc}^{+,0}$ and
$\Omega_{bc}^0$ are the $J^P=1/2^+$ states with $S_{bc}=1$
in Ref.~\cite{Hu:2020mxk}, with mixing with the $S_{bc}=0$ states neglected.
Within the heavy quark expansion, lifetime predictions are available
for $bc$ baryons~\cite{Cheng:2019sxr,Dulibic:2026atz} as well as for
$cc$ and $bb$ baryons~\cite{Cheng:2026mlv}.
For bottom baryons and light mesons with measured masses, we use the values
reported by the Particle Data Group (PDG)~\cite{ParticleDataGroup:2026mpi}.
For $\Omega_b^*$ and $\Xi_b^{\prime0}$ we take
$6.085\GeV$~\cite{Brown:2014ena} and $5.935\GeV$~\cite{Hu:2020mxk}.
We use the charged-partner averages for $\Sigma_b^{(*)0}$ and the
Feldmann--Kroll--Stech (FKS) diagonal masses $(m_{\eta_q},m_{\eta_s})=(0.740,0.818)\GeV$
~\cite{Feldmann:1998vh}.

\item \textit{Weak-vertex inputs.}
We use the PDG values $\lambda\simeq0.225$, $A\simeq0.826$,
$\bar\rho\simeq0.158$ and $\bar\eta\simeq0.356$
~\cite{ParticleDataGroup:2026mpi}. The CKM elements through
$\mathcal O(\lambda^5)$ are
\begin{align}
 V_{ud}&=1-\tfrac12\lambda^2-\tfrac18\lambda^4,& V_{us}&=\lambda,\notag\\*
 V_{cd}&=-\lambda+\tfrac12 A^2\lambda^5
 \left[1-\frac{2(\bar\rho+\ii\bar\eta)}{1-\lambda^2/2}\right],&
 V_{cs}&=1-\tfrac12\lambda^2-\tfrac18\lambda^4(1+4A^2).
 \label{eq:ckm-input-convention}
\end{align}
In particular, $\operatorname{Im}\lambda_d\simeq1.404\times10^{-4}$
is retained in the SCS amplitudes.
The light-meson decay constants are given in
Table~\ref{tab:decay-constants}. The weak form factors for both direct
emission and the weak vertices of the triangle diagrams connect the
three parent baryons to the spin-$1/2$ antitriplet $(\Lambda_b,\Xi_b)$
and sextet $(\Sigma_b,\Xi_b',\Omega_b)$.
Previous studies of these transitions have used quark models~\cite{Albertus:2012jt,Wang:2017mqp,Hu:2020mxk},
three-point QCD sum rules~\cite{Shi:2019hbf}, and light-cone sum rules~\cite{Shi:2019fph,Hu:2019bqj}.
For the ten $c\to d,s$ transitions we take the single-pole fits from
Table~V of Ref.~\cite{Hu:2020mxk}. The five $c\to u$ transitions are
reconstructed by isospin from four corresponding $c\to d$ fits.
The scalar and axial-vector $bq_s$ spectator terms carry the spin-flavor
overlaps of its Table~II, including the $\Lambda_b$ phase.

\item \textit{Strong couplings.}
Table~\ref{tab:strong-inputs} lists the reduced couplings, with vertex
conventions in Appendix~\ref{app:lagrangians}. The $\rho\to\pi\pi$ width
fixes $G_{VPP}$. The charged-pion $K^*K\pi$ coupling magnitudes are
$4.558$ for $K^{*+}$ and $4.393$ for $K^{*0}$, using partial widths of
$2/3$ of the PDG total widths~\cite{ParticleDataGroup:2026mpi}. A vertex
with flavor coefficient $c_v$ uses $2|c_v|$ times the corresponding
magnitude with the Lagrangian sign. The $K^*K\eta_{q,s}$ vertices use
$G_{VPP}$. Spin-$3/2$ baryons enter through the strong exchange vertices
~\cite{Wise:1992hn,Burdman:1992gh,Yan:1992gz,Bando:1987br,Aliev:2010ev,Aliev:2011kn}.

\item \textit{Rescattering cutoff.}
With no decay measurements to constrain the cutoff for
$\mathcal B_{bc}$ baryons, we adopt a range comparable to that used
for singly and doubly charmed baryon decays~\cite{Jia:2024pyb,Hu:2024uia,Hu:2026drh},
\begin{equation}
 \eta=1.0\pm0.2.
 \label{eq:eta-inputs}
\end{equation}
We evaluate the central predictions at $\eta=1$ and vary $\eta$
continuously over $0.8\leq\eta\leq1.2$, with all other inputs fixed.
\end{enumerate}

\begin{table}[!t]
\centering
\setlength{\tabcolsep}{10pt}
\caption{Masses (in GeV) and lifetimes (in ps) used in this work. The parent masses are taken from lattice QCD \cite{Brown:2014ena,Hu:2020mxk} and the lifetimes from Ref.~\cite{Berezhnoy:2018bde}. Daughter masses follow the PDG~\cite{ParticleDataGroup:2026mpi}, with the exceptions stated in the text.}
\label{tab:weak-inputs}
\small
\begin{tabular}{@{}cccccc@{}}
\toprule
Quantities & ~$m_{\Xi_{bc}^{+,0}}$~
& ~$m_{\Omega_{bc}^0}$~
& ~$\tau_{\Xi_{bc}^+}$~
& ~$\tau_{\Xi_{bc}^0}$~
& ~$\tau_{\Omega_{bc}^0}$~ \\
\midrule
Value & $6.943$ & $6.998$ & $0.24$ & $0.22$ & $0.18$ \\
\bottomrule
\end{tabular}
\end{table}

\begin{table}[!t]
\centering
\setlength{\tabcolsep}{10pt}
\caption{Decay constants (in GeV) used in this work. The values of $f_\pi$ and $f_K$ are taken from
the PDG~\cite{ParticleDataGroup:2026mpi}, the vector-meson decay constants from Ref.~\cite{Bharucha:2015bzk}, and $f_{\eta_q}$ and $f_{\eta_s}$ from the FKS mixing scheme \cite{Feldmann:1998vh}.}
\label{tab:decay-constants}
\small
\begin{tabular}{@{}ccccccccc@{}}
\toprule
Quantities & $f_\pi$ & $f_K$ & $f_\rho$ & $f_{K^*}$
& $f_\omega$ & $f_\phi$ & $f_{\eta_q}$ & $f_{\eta_s}$ \\
\midrule
Value & $0.131$ & $0.156$
& $0.213$ & $0.204$
& $0.197$ & $0.233$
& $0.140$ & $0.175$ \\
\bottomrule
\end{tabular}
\end{table}

\begin{table}[!t]
\centering
\caption{Central values of the strong couplings used in the calculation.
The meson, spin-$1/2$, and spin-$3/2$ inputs follow
Refs.~\cite{ParticleDataGroup:2026mpi,Nakayama:2006ps,Oset:2010tof,Hu:2026drh},
Refs.~\cite{Aliev:2010yx,Aliev:2010nh}, and Ref.~\cite{Wan:2026xzg},
respectively. The $VPP$ entry is the reduced class coupling $G_{VPP}$.
Vector pairs are ordered as
$(G^{(1)},G^{(2)})$. The mass factor
$M_{\langle\mathcal B_{\bar3}\mathcal B_6\rangle}$ is defined in
Appendix~\ref{app:lagrangians}; the coupling proportional to
$1/M_{\langle\mathcal B_{\bar3}\mathcal B_6\rangle}$ has units of
$\mathrm{GeV}^{-2}$.}
\label{tab:strong-inputs}
\small
\setlength{\tabcolsep}{4pt}
\renewcommand{\arraystretch}{1.05}

\begin{tabular*}{\textwidth}{@{\extracolsep{\fill}}cccccccc@{}}
\toprule
$VPP$ & $VVP$ & $VVV$ & $P\mathcal B_{\bar3}\mathcal B_{\bar3}$ & $P\mathcal B_6\mathcal B_{\bar3}$
& $P\mathcal B_6\mathcal B_6$ & $P\mathcal B_6^*\mathcal B_{\bar3}$ & $P\mathcal B_6^*\mathcal B_6$\\
$-8.404$ & $-14.142$ & $-5.897$ & $1.414$ & $15$ & $24.042$ & $8.030~\mathrm{GeV}^{-1}$ & $6.167~\mathrm{GeV}^{-1}$\\
\midrule
\end{tabular*}

\vspace{-2pt}

\begin{tabular*}{\textwidth}{@{\extracolsep{\fill}}ccccc@{}}
$V\mathcal B_6^*\mathcal B_6$ & $V\mathcal B_6^*\mathcal B_{\bar3}$ & $V\mathcal B_{\bar3}\mathcal B_{\bar3}$ & $V\mathcal B_6\mathcal B_{\bar3}$ & $V\mathcal B_6\mathcal B_6$\\
$-7.838~\mathrm{GeV}^{-1}$
& $\sqrt{2}\,(6.8~\mathrm{GeV}^{-1})/M_{\langle\mathcal B_{\bar3}\mathcal B_6\rangle}$ & $(5,\,7)$
& $(2.8,\,40)$ & $(6.364,\,77.782)$\\
\bottomrule
\end{tabular*}
\end{table}

\subsection{Branching fractions}
\label{sec:observables}

The external energies and common momentum in the parent rest frame are
\begin{equation}
 E_{3,4}=\frac{m_i^2+m_{3,4}^2-m_{4,3}^2}{2m_i},\qquad
 |\bm p|=\frac{\lambda^{1/2}(m_i^2,m_3^2,m_4^2)}{2m_i},
\end{equation}
where $\lambda(x,y,z)=x^2+y^2+z^2-2xy-2xz-2yz$. In the parent rest frame, we choose the vector momentum along $+z$ and the final-baryon momentum along $-z$. Each final helicity is defined along its own momentum. The parent spin projection on the fixed $z$ axis is denoted by $s_i$. The Jacob--Wick convention~\cite{Jacob:1959at} then gives
\begin{equation}
 H_{\lambda_4\lambda_3}
 =\Acal\!\left(s_i=\lambda_3-\lambda_4,
 \lambda_4,\lambda_3\right),\qquad
 \eps^*(p_3,\lambda)\cdot\eps(p_3,\lambda')=-\delta_{\lambda\lambda'} .
 \label{eq:helicity-definition}
\end{equation}
Angular-momentum conservation allows $H_{\frac12,0}$, $H_{-\frac12,0}$,
$H_{\frac12,1}$ and $H_{-\frac12,-1}$. The spin-averaged width and
branching fraction are
\begin{equation}
 \Gamma=\frac{|\bm p|}{8\pi m_i^2}\frac{1}{2}
 \sum_{\lambda_4,\lambda_3}|H_{\lambda_4\lambda_3}|^2,\qquad {\mathcal Br}=\tau_{\mathcal B_{bc}}\Gamma/\hbar.
 \label{eq:width}
\end{equation}
The factor $1/2$ averages over the parent spin. We denote the
branching fractions evaluated from $\Acal_{\rm SD}$ and
$\Acal_{\rm LD}$ alone by ${\mathcal Br}_{\rm SD}$ and
${\mathcal Br}_{\rm LD}$, respectively. The total branching fraction
${\mathcal Br}_{\rm tot}$ is evaluated from the coherent amplitude
$\Acal_{\rm SD}+\Acal_{\rm LD}$. Lifetimes cancel in same-parent rate ratios
and normalized spin observables. 
Tables~\ref{tab:ms-t-rates}--\ref{tab:ms-ldonly-rates} group the tabulated modes according to whether the direct amplitude is $T$, $C$, or absent. The inputs and cutoff variations are specified in  
{Sec.~\ref{sec:inputs}}.

\begingroup
\begin{table}[!t]
\centering
\caption{Branching fractions and quark-flow topologies for modes with
direct $T$ emission. The inputs and cutoff variations are specified in
Sec.~\ref{sec:inputs}. Double lines separate CF, SCS and DCS blocks; rate units
are given in column headings. The $\ddagger$ marks a vanishing
LD contribution within the retained diagram set.}
\label{tab:ms-t-rates}
\normalsize\setlength{\tabcolsep}{10pt}\renewcommand{\arraystretch}{1.100}
\begin{tabular}{@{}llrrr@{}}
\toprule
Decay mode & Topology & $\mathcal Br_{\rm SD}\,[10^{-2}]$ & $\mathcal Br_{\rm LD}\,[10^{-4}]$ & $\mathcal Br_{\rm tot}\,[10^{-2}]$ \\
\midrule
$\Xi_{bc}^+\to \Xi_b^0\,\rho^+$ & $\lambda_{sd}\,\left(T + C^{\prime}\right)$ & $4.53$ & $14.72^{+10.84}_{-7.43}$ & $4.91^{+0.19}_{-0.15}$ \\
$\phantom{\Xi_{bc}^+}\to \Xi_b^{\prime0}\,\rho^+$ & $\frac{\sqrt{2}}{2}\,\lambda_{sd}\,\left(\widetilde{T} + \widetilde{C}^{\prime}\right)$ & $8.91$ & $12.55^{+8.30}_{-6.06}$ & $7.88^{+0.28}_{-0.28}$ \\
\addlinespace[2pt]
$\Xi_{bc}^0\to \Xi_b^-\,\rho^+$ & $\lambda_{sd}\,\left(T - E_2\right)$ & $4.07$ & $5.37^{+3.71}_{-2.62}$ & $3.99^{+0.03}_{-0.04}$ \\
$\phantom{\Xi_{bc}^0}\to \Xi_b^{\prime-}\,\rho^+$ & $\frac{\sqrt{2}}{2}\,\lambda_{sd}\,\left(\widetilde{T} + \widetilde{E}_2\right)$ & $8.17$ & $12.13^{+8.19}_{-5.90}$ & $9.58^{+0.51}_{-0.46}$ \\
\addlinespace[2pt]
$\Omega_{bc}^0\to \Omega_b^-\,\rho^+$ & $\lambda_{sd}\,\widetilde{T}$ & $10.88$ & $\text{--}^{\ddagger}$ & $10.88$ \\
\midrule[0.400pt]
\midrule[0.400pt]
Decay mode & Topology & $\mathcal Br_{\rm SD}\,[10^{-3}]$ & $\mathcal Br_{\rm LD}\,[10^{-5}]$ & $\mathcal Br_{\rm tot}\,[10^{-3}]$ \\
\midrule
$\Xi_{bc}^+\to \Lambda_b^0\,\rho^+$ & $\lambda_d\,\left(T + C^{\prime}\right)$ & $3.11$ & $12.53^{+9.32}_{-6.37}$ & $2.78^{+0.07}_{-0.05}$ \\
$\phantom{\Xi_{bc}^+}\to \Xi_b^0\,K^{*+}$ & $\lambda_s\,\left(T + C^{\prime}\right)$ & $2.00$ & $27.41^{+19.05}_{-13.52}$ & $3.07^{+0.42}_{-0.36}$ \\
$\phantom{\Xi_{bc}^+}\to \Sigma_b^0\,\rho^+$ & $\frac{\sqrt{2}}{2}\,\lambda_d\,\left(\widetilde{T} + \widetilde{C}^{\prime}\right)$ & $5.32$ & $22.48^{+15.70}_{-11.13}$ & $3.61^{+0.44}_{-0.42}$ \\
$\phantom{\Xi_{bc}^+}\to \Xi_b^{\prime0}\,K^{*+}$ & $\frac{\sqrt{2}}{2}\,\lambda_s\,\left(\widetilde{T} + \widetilde{C}^{\prime}\right)$ & $4.25$ & $8.89^{+5.68}_{-4.21}$ & $4.25^{+0.01}_{-0.01}$ \\
\addlinespace[2pt]
$\Xi_{bc}^0\to \Xi_b^-\,K^{*+}$ & $\lambda_s\,T + \lambda_d\,E_2$ & $1.79$ & $3.22^{+2.22}_{-1.56}$ & $2.11^{+0.09}_{-0.09}$ \\
$\phantom{\Xi_{bc}^0}\to \Sigma_b^-\,\rho^+$ & $\lambda_d\,\left(\widetilde{T} + \widetilde{E}_2\right)$ & $9.68$ & $41.18^{+27.62}_{-19.98}$ & $8.64^{+0.17}_{-0.06}$ \\
$\phantom{\Xi_{bc}^0}\to \Xi_b^{\prime-}\,K^{*+}$ & $\frac{\sqrt{2}}{2}\,\left(\lambda_s\,\widetilde{T} + \lambda_d\,\widetilde{E}_2\right)$ & $3.90$ & $6.35^{+4.06}_{-2.99}$ & $4.50^{+0.15}_{-0.15}$ \\
\addlinespace[2pt]
$\Omega_{bc}^0\to \Xi_b^-\,\rho^+$ & $-\lambda_d\,T - \lambda_s\,E_2$ & $1.88$ & $15.38^{+10.68}_{-7.58}$ & $1.72^{+0.03}_{-0.01}$ \\
$\phantom{\Omega_{bc}^0}\to \Xi_b^{\prime-}\,\rho^+$ & $\frac{\sqrt{2}}{2}\,\left(\lambda_d\,\widetilde{T} + \lambda_s\,\widetilde{E}_2\right)$ & $3.43$ & $26.86^{+18.35}_{-13.18}$ & $2.01^{+0.35}_{-0.31}$ \\
$\phantom{\Omega_{bc}^0}\to \Omega_b^-\,K^{*+}$ & $\lambda_s\,\left(\widetilde{T} + \widetilde{E}_2\right)$ & $4.16$ & $17.20^{+11.21}_{-8.20}$ & $5.95^{+0.57}_{-0.53}$ \\
\midrule[0.400pt]
\midrule[0.400pt]
Decay mode & Topology & $\mathcal Br_{\rm SD}\,[10^{-4}]$ & $\mathcal Br_{\rm LD}\,[10^{-7}]$ & $\mathcal Br_{\rm tot}\,[10^{-4}]$ \\
\midrule
$\Xi_{bc}^+\to \Lambda_b^0\,K^{*+}$ & $\lambda_{ds}\,\left(T + C^{\prime}\right)$ & $1.55$ & $58.69^{+42.02}_{-29.16}$ & $1.69^{+0.07}_{-0.06}$ \\
$\phantom{\Xi_{bc}^+}\to \Sigma_b^0\,K^{*+}$ & $\frac{\sqrt{2}}{2}\,\lambda_{ds}\,\left(\widetilde{T} + \widetilde{C}^{\prime}\right)$ & $3.00$ & $49.19^{+33.49}_{-23.89}$ & $2.65^{+0.09}_{-0.09}$ \\
\addlinespace[2pt]
$\Xi_{bc}^0\to \Sigma_b^-\,K^{*+}$ & $\lambda_{ds}\,\widetilde{T}$ & $5.45$ & $0.99^{+0.52}_{-0.35}$ & $5.43^{+0.01}_{-0.01}$ \\
\addlinespace[2pt]
$\Omega_{bc}^0\to \Xi_b^-\,K^{*+}$ & $\lambda_{ds}\,\left(-T + E_2\right)$ & $0.86$ & $6.57^{+5.06}_{-3.33}$ & $0.81^{+0.02}_{-0.02}$ \\
$\phantom{\Omega_{bc}^0}\to \Xi_b^{\prime-}\,K^{*+}$ & $\frac{\sqrt{2}}{2}\,\lambda_{ds}\,\left(\widetilde{T} + \widetilde{E}_2\right)$ & $1.78$ & $14.98^{+10.61}_{-7.59}$ & $2.05^{+0.10}_{-0.09}$ \\
\bottomrule
\end{tabular}
\end{table}
\endgroup

\begingroup
\begin{table}[!t]
\centering
\caption{Branching fractions and quark-flow topology classifications at the squared-monopole benchmark for modes with direct $C$ amplitude.
The inputs and $\eta$ variation are specified in Sec.~\ref{sec:inputs}. The three blocks correspond to CF, SCS, and DCS decays, respectively.
Double rules separate the blocks. The branching-fraction column headings specify their powers of ten. Rates use the particle convention of Sec.~\ref{sec:observables}. }
\label{tab:ms-c-rates}
\normalsize\setlength{\tabcolsep}{10pt}\renewcommand{\arraystretch}{1.100}
\begin{tabular}{@{}llrrr@{}}
\toprule
Decay mode & Topology & $\mathcal Br_{\rm SD}\,[10^{-6}]$ & $\mathcal Br_{\rm LD}\,[10^{-3}]$ & $\mathcal Br_{\rm tot}\,[10^{-3}]$ \\
\midrule
$\Xi_{bc}^+\to \Sigma_b^+\,\bar K^{*0}$ & $\lambda_{sd}\,\widetilde{C}$ & $53.71$ & $9.93^{+7.20}_{-4.98}$ & $10.47^{+7.42}_{-5.17}$ \\
\addlinespace[2pt]
$\Xi_{bc}^0\to \Lambda_b^0\,\bar K^{*0}$ & $\lambda_{sd}\,\left(-C + E_1\right)$ & $12.61$ & $3.48^{+2.43}_{-1.71}$ & $3.60^{+2.46}_{-1.74}$ \\
$\phantom{\Xi_{bc}^0}\to \Sigma_b^0\,\bar K^{*0}$ & $\frac{\sqrt{2}}{2}\,\lambda_{sd}\,\left(\widetilde{C} + \widetilde{E}_1\right)$ & $24.40$ & $4.89^{+3.62}_{-2.47}$ & $5.14^{+3.71}_{-2.55}$ \\
\addlinespace[2pt]
$\Omega_{bc}^0\to \Xi_b^0\,\bar K^{*0}$ & $\lambda_{sd}\,\left(-C + C^{\prime}\right)$ & $7.79$ & $4.31^{+3.09}_{-2.15}$ & $4.44^{+3.13}_{-2.19}$ \\
$\phantom{\Omega_{bc}^0}\to \Xi_b^{\prime0}\,\bar K^{*0}$ & $\frac{\sqrt{2}}{2}\,\lambda_{sd}\,\left(\widetilde{C} + \widetilde{C}^{\prime}\right)$ & $15.69$ & $4.99^{+3.49}_{-2.47}$ & $5.31^{+3.60}_{-2.57}$ \\
\midrule[0.400pt]
\midrule[0.400pt]
Decay mode & Topology & $\mathcal Br_{\rm SD}\,[10^{-7}]$ & $\mathcal Br_{\rm LD}\,[10^{-4}]$ & $\mathcal Br_{\rm tot}\,[10^{-4}]$ \\
\midrule
$\Xi_{bc}^+\to \Sigma_b^+\,\rho^0$ & $-\frac{\sqrt{2}}{2}\,\lambda_d\,\widetilde{C}$ & $13.52$ & $7.31^{+5.02}_{-3.58}$ & $7.15^{+4.99}_{-3.54}$ \\
$\phantom{\Xi_{bc}^+}\to \Sigma_b^+\,\omega$ & $\frac{\sqrt{2}}{2}\,\lambda_d\,\widetilde{C}$ & $11.69$ & $3.43^{+2.68}_{-1.78}$ & $3.70^{+2.78}_{-1.87}$ \\
$\phantom{\Xi_{bc}^+}\to \Sigma_b^+\,\phi$ & $\lambda_s\,\widetilde{C}$ & $37.74$ & $4.71^{+3.26}_{-2.31}$ & $5.30^{+3.45}_{-2.49}$ \\
\addlinespace[2pt]
$\Xi_{bc}^0\to \Lambda_b^0\,\rho^0$ & $\frac{\sqrt{2}}{2}\,\lambda_d\,\left(C - C^{\prime} - E_1 - E_2\right)$ & $3.60$ & $3.33^{+2.51}_{-1.70}$ & $3.32^{+2.51}_{-1.70}$ \\
$\phantom{\Xi_{bc}^0}\to \Lambda_b^0\,\omega$ & $\frac{\sqrt{2}}{2}\,\lambda_d\,\left(-C + C^{\prime} + E_1 - E_2\right)$ & $3.09$ & $1.75^{+1.37}_{-0.91}$ & $1.80^{+1.38}_{-0.92}$ \\
$\phantom{\Xi_{bc}^0}\to \Lambda_b^0\,\phi$ & $-\lambda_s\,C$ & $8.73$ & $2.31^{+1.56}_{-1.12}$ & $2.49^{+1.61}_{-1.17}$ \\
$\phantom{\Xi_{bc}^0}\to \Sigma_b^0\,\rho^0$ & $\frac{1}{2}\,\lambda_d\,\left(-\widetilde{C} - \widetilde{C}^{\prime} - \widetilde{E}_1 + \widetilde{E}_2\right)$ & $6.16$ & $6.73^{+4.67}_{-3.31}$ & $6.74^{+4.68}_{-3.32}$ \\
$\phantom{\Xi_{bc}^0}\to \Sigma_b^0\,\omega$ & $\frac{1}{2}\,\lambda_d\,\left(\widetilde{C} + \widetilde{C}^{\prime} + \widetilde{E}_1 + \widetilde{E}_2\right)$ & $5.32$ & $1.59^{+1.26}_{-0.83}$ & $1.70^{+1.29}_{-0.86}$ \\
$\phantom{\Xi_{bc}^0}\to \Sigma_b^0\,\phi$ & $\frac{\sqrt{2}}{2}\,\lambda_s\,\widetilde{C}$ & $17.05$ & $2.13^{+1.47}_{-1.05}$ & $2.40^{+1.56}_{-1.13}$ \\
\addlinespace[2pt]
$\Omega_{bc}^0\to \Xi_b^0\,\rho^0$ & $\frac{\sqrt{2}}{2}\,\left(\lambda_d\,C - \lambda_s\,E_2\right)$ & $2.42$ & $2.17^{+1.40}_{-1.04}$ & $2.17^{+1.40}_{-1.04}$ \\
$\phantom{\Omega_{bc}^0}\to \Xi_b^0\,\omega$ & $\frac{\sqrt{2}}{2}\,\left(-\lambda_d\,C - \lambda_s\,E_2\right)$ & $2.07$ & $1.11^{+0.85}_{-0.57}$ & $1.16^{+0.86}_{-0.59}$ \\
$\phantom{\Omega_{bc}^0}\to \Xi_b^0\,\phi$ & $\lambda_s\,\left(-C + C^{\prime} + E_1\right)$ & $4.62$ & $2.98^{+2.04}_{-1.46}$ & $3.14^{+2.08}_{-1.50}$ \\
$\phantom{\Omega_{bc}^0}\to \Xi_b^{\prime0}\,\rho^0$ & $\frac{1}{2}\,\left(-\lambda_d\,\widetilde{C} + \lambda_s\,\widetilde{E}_2\right)$ & $4.33$ & $2.76^{+1.80}_{-1.32}$ & $2.67^{+1.78}_{-1.30}$ \\
$\phantom{\Omega_{bc}^0}\to \Xi_b^{\prime0}\,\omega$ & $\frac{1}{2}\,\left(\lambda_d\,\widetilde{C} + \lambda_s\,\widetilde{E}_2\right)$ & $3.73$ & $2.20^{+1.67}_{-1.13}$ & $2.36^{+1.72}_{-1.18}$ \\
$\phantom{\Omega_{bc}^0}\to \Xi_b^{\prime0}\,\phi$ & $\frac{\sqrt{2}}{2}\,\lambda_s\,\left(\widetilde{C} + \widetilde{C}^{\prime} + \widetilde{E}_1\right)$ & $7.91$ & $2.41^{+1.53}_{-1.14}$ & $2.65^{+1.60}_{-1.21}$ \\
\midrule[0.400pt]
\midrule[0.400pt]
Decay mode & Topology & $\mathcal Br_{\rm SD}\,[10^{-8}]$ & $\mathcal Br_{\rm LD}\,[10^{-5}]$ & $\mathcal Br_{\rm tot}\,[10^{-5}]$ \\
\midrule
$\Xi_{bc}^+\to \Sigma_b^+\,K^{*0}$ & $\lambda_{ds}\,\widetilde{C}$ & $15.33$ & $4.19^{+2.93}_{-2.06}$ & $4.39^{+3.00}_{-2.13}$ \\
\addlinespace[2pt]
$\Xi_{bc}^0\to \Lambda_b^0\,K^{*0}$ & $\lambda_{ds}\,\left(-C + C^{\prime}\right)$ & $3.60$ & $2.39^{+1.76}_{-1.21}$ & $2.47^{+1.78}_{-1.23}$ \\
$\phantom{\Xi_{bc}^0}\to \Sigma_b^0\,K^{*0}$ & $\frac{\sqrt{2}}{2}\,\lambda_{ds}\,\left(\widetilde{C} + \widetilde{C}^{\prime}\right)$ & $6.97$ & $4.18^{+2.88}_{-2.05}$ & $4.33^{+2.93}_{-2.10}$ \\
\addlinespace[2pt]
$\Omega_{bc}^0\to \Xi_b^0\,K^{*0}$ & $\lambda_{ds}\,\left(-C + E_1\right)$ & $2.22$ & $0.97^{+0.63}_{-0.46}$ & $1.02^{+0.65}_{-0.48}$ \\
$\phantom{\Omega_{bc}^0}\to \Xi_b^{\prime0}\,K^{*0}$ & $\frac{\sqrt{2}}{2}\,\lambda_{ds}\,\left(\widetilde{C} + \widetilde{E}_1\right)$ & $4.48$ & $1.43^{+0.98}_{-0.70}$ & $1.51^{+1.01}_{-0.73}$ \\
\bottomrule
\end{tabular}
\end{table}
\endgroup

\begingroup
\begin{table}[!t]
\centering
\caption{Branching fractions and quark-flow topology classifications at the squared-monopole benchmark for modes with no direct factorized amplitude.
The inputs and $\eta$ variation are specified in Sec.~\ref{sec:inputs}. The three blocks correspond to CF, SCS, and DCS decays, respectively.
Double rules separate the blocks. The branching-fraction column headings specify their powers of ten. Rates use the particle convention of Sec.~\ref{sec:observables}. }
\label{tab:ms-ldonly-rates}
\normalsize\setlength{\tabcolsep}{22pt}\renewcommand{\arraystretch}{1.100}
\begin{tabular}{@{}llr@{}}
\toprule
Decay mode & Topology & $\mathcal Br_{\rm tot}=\mathcal Br_{\rm LD}\,[10^{-4}]$ \\
\midrule
$\Xi_{bc}^0\to \Xi_b^0\,\rho^0$ & $\frac{\sqrt{2}}{2}\,\lambda_{sd}\,\left(-C^{\prime} - E_2\right)$ & $16.73^{+11.97}_{-8.33}$ \\
$\phantom{\Xi_{bc}^0}\to \Xi_b^0\,\omega$ & $\frac{\sqrt{2}}{2}\,\lambda_{sd}\,\left(C^{\prime} - E_2\right)$ & $2.16^{+1.70}_{-1.12}$ \\
$\phantom{\Xi_{bc}^0}\to \Xi_b^0\,\phi$ & $\lambda_{sd}\,E_1$ & $0.84^{+0.63}_{-0.43}$ \\
$\phantom{\Xi_{bc}^0}\to \Sigma_b^+\,K^{*-}$ & $\lambda_{sd}\,\widetilde{E}_1$ & $2.12^{+1.65}_{-1.06}$ \\
$\phantom{\Xi_{bc}^0}\to \Xi_b^{\prime0}\,\rho^0$ & $\frac{1}{2}\,\lambda_{sd}\,\left(-\widetilde{C}^{\prime} + \widetilde{E}_2\right)$ & $23.23^{+15.46}_{-11.24}$ \\
$\phantom{\Xi_{bc}^0}\to \Xi_b^{\prime0}\,\omega$ & $\frac{1}{2}\,\lambda_{sd}\,\left(\widetilde{C}^{\prime} + \widetilde{E}_2\right)$ & $0.63^{+0.53}_{-0.34}$ \\
$\phantom{\Xi_{bc}^0}\to \Omega_b^-\,K^{*+}$ & $\lambda_{sd}\,\widetilde{E}_2$ & $2.07^{+1.38}_{-1.01}$ \\
\midrule[0.400pt]
\midrule[0.400pt]
Decay mode & Topology & $\mathcal Br_{\rm tot}=\mathcal Br_{\rm LD}\,[10^{-5}]$ \\
\midrule
$\Xi_{bc}^0\to \Xi_b^0\,K^{*0}$ & $\lambda_s\,C^{\prime} + \lambda_d\,E_1$ & $8.27^{+5.83}_{-4.12}$ \\
$\phantom{\Xi_{bc}^0}\to \Sigma_b^+\,\rho^-$ & $\lambda_d\,\widetilde{E}_1$ & $0.72^{+0.60}_{-0.38}$ \\
$\phantom{\Xi_{bc}^0}\to \Xi_b^{\prime0}\,K^{*0}$ & $\frac{\sqrt{2}}{2}\,\left(\lambda_s\,\widetilde{C}^{\prime} + \lambda_d\,\widetilde{E}_1\right)$ & $10.50^{+6.73}_{-4.98}$ \\
\addlinespace[2pt]
$\Omega_{bc}^0\to \Lambda_b^0\,\bar K^{*0}$ & $\lambda_d\,C^{\prime} + \lambda_s\,E_1$ & $6.67^{+5.44}_{-3.51}$ \\
$\phantom{\Omega_{bc}^0}\to \Sigma_b^+\,K^{*-}$ & $\lambda_s\,\widetilde{E}_1$ & $2.24^{+1.90}_{-1.19}$ \\
$\phantom{\Omega_{bc}^0}\to \Sigma_b^0\,\bar K^{*0}$ & $\frac{\sqrt{2}}{2}\,\left(\lambda_d\,\widetilde{C}^{\prime} + \lambda_s\,\widetilde{E}_1\right)$ & $2.74^{+2.07}_{-1.40}$ \\
\midrule[0.400pt]
\midrule[0.400pt]
Decay mode & Topology & $\mathcal Br_{\rm tot}=\mathcal Br_{\rm LD}\,[10^{-6}]$ \\
\midrule
$\Omega_{bc}^0\to \Lambda_b^0\,\rho^0$ & $\frac{\sqrt{2}}{2}\,\lambda_{ds}\,\left(-E_1 - E_2\right)$ & $1.36^{+1.03}_{-0.70}$ \\
$\phantom{\Omega_{bc}^0}\to \Lambda_b^0\,\omega$ & $\frac{\sqrt{2}}{2}\,\lambda_{ds}\,\left(E_1 - E_2\right)$ & $1.46^{+1.27}_{-0.79}$ \\
$\phantom{\Omega_{bc}^0}\to \Lambda_b^0\,\phi$ & $\lambda_{ds}\,C^{\prime}$ & $3.78^{+2.69}_{-1.87}$ \\
$\phantom{\Omega_{bc}^0}\to \Sigma_b^+\,\rho^-$ & $\lambda_{ds}\,\widetilde{E}_1$ & $0.77^{+0.70}_{-0.42}$ \\
$\phantom{\Omega_{bc}^0}\to \Sigma_b^0\,\rho^0$ & $\frac{1}{2}\,\lambda_{ds}\,\left(-\widetilde{E}_1 + \widetilde{E}_2\right)$ & $1.48^{+1.18}_{-0.77}$ \\
$\phantom{\Omega_{bc}^0}\to \Sigma_b^0\,\omega$ & $\frac{1}{2}\,\lambda_{ds}\,\left(\widetilde{E}_1 + \widetilde{E}_2\right)$ & $1.28^{+0.97}_{-0.66}$ \\
$\phantom{\Omega_{bc}^0}\to \Sigma_b^0\,\phi$ & $\frac{\sqrt{2}}{2}\,\lambda_{ds}\,\widetilde{C}^{\prime}$ & $1.98^{+1.32}_{-0.96}$ \\
$\phantom{\Omega_{bc}^0}\to \Sigma_b^-\,\rho^+$ & $\lambda_{ds}\,\widetilde{E}_2$ & $4.69^{+3.56}_{-2.41}$ \\
\bottomrule
\end{tabular}
\end{table}
\endgroup

\begin{enumerate}

\item \textit{Color-allowed external emission gives the largest rates.}
The largest branching fraction is
$\mathcal Br(\Omega_{bc}^0\to\Omega_b^-\rho^+)=\MSBROmegaLeading$,
with a vanishing LD contribution for the retained diagrams. The leading
$\Xi_{bc}$ modes give
\begin{align}
 \mathcal Br(\Xi_{bc}^+\to\Xi_b^{\prime0}\rho^+)&=\MSBRChargedPrime,
 &\mathcal Br(\Xi_{bc}^+\to\Xi_b^0\rho^+)&=\MSBRChargedXi,\notag\\
 \mathcal Br(\Xi_{bc}^0\to\Xi_b^{\prime-}\rho^+)&=\MSBRNeutralPrime,
 &\mathcal Br(\Xi_{bc}^0\to\Xi_b^-\rho^+)&=\MSBRNeutralXi.
 \label{eq:ms-leading-xi}
\end{align}
The factorization calculation of Ref.~\cite{Wang:2017mqp} also gives
percent-level branching fractions for $\Xi_{bc}^+\to\Xi_b^{\prime0}\rho^+$
and $\Xi_{bc}^+\to\Xi_b^0\rho^+$.
For modes with direct $T$ emission, the central ratio
$\mathcal Br_{\rm tot}/\mathcal Br_{\rm SD}$ ranges from $0.59$ to
$1.53$, reflecting constructive or destructive SD--LD interference.
The median of the largest relative deviations from the central rate is $3.57\%$.

\item \textit{Rescattering dominates the color-suppressed modes.}
The small magnitude of $a_2$ suppresses the direct $C$ amplitude.
For the 25 modes with direct $C$ emission, the central total rates
exceed their direct values by factors of $140.45$--$1095.44$.
The highest-rate direct-$C$ channel is $\Xi_{bc}^+\to\Sigma_b^+\bar K^{*0}$, whose rate exceeds its direct value by a factor
of $\MSEnhancementTarget$ at $\eta=1$.
\begin{align}
 \mathcal Br_{\rm SD}&=\MSSDTarget,
 &\mathcal Br_{\rm LD}&=\MSLDTarget,\notag\\
 I_{\rm SD,LD}&=\MSInterferenceTarget,
 &\mathcal Br_{\rm tot}&=\MSBRTarget .
 \label{eq:ms-target-decomposition}
\end{align}
The squared LD amplitude drives the enhancement. The net SD--LD
interference contributes $\MSInterferencePercentTarget\%$ of the total
rate. Within the LD amplitude, meson exchange gives the largest
isolated rate. Spin-$3/2$ exchange alone gives $2.86\times10^{-5}$.
Including it raises the coherent rate by $6.18\%$, mainly through interference.
The CF modes $\Xi_{bc}^0\to\Lambda_b^0\bar K^{*0}$ and
$\Omega_{bc}^0\to\Xi_b^0\bar K^{*0}$ reach $\MSBRNeutral$ and
$\MSBROmegaC$, respectively. The median of the largest relative
cutoff deviations for the direct-$C$ modes is $68.37\%$.

\item \textit{Pure rescattering can produce branching fractions of order
$10^{-3}$.} Among modes without a direct amplitude,
$\Xi_{bc}^0\to\Xi_b^{\prime0}\rho^0$ has the largest branching fraction,
$\mathcal Br=\MSBRNullLeading$. The median of the largest relative
cutoff deviations for this class is $76.08\%$.

\end{enumerate}

Near threshold, the available phase space is sensitive to the spread
in quark-model predictions for the $\Xi_{bc}$ mass~\cite{Karliner:2014gca,Li:2022ywz,Song:2023cyk}.
The nominal $\Omega_b^-K^{*+}$ threshold lies $5.32\,\mathrm{MeV}$
below $m_{\Xi_{bc}^0}=6.943\GeV$ and above the alternative mass of
$6.914\GeV$ \cite{Karliner:2014gca}. The $\Omega_b^-K\pi$ final state
is accessible at both masses. Its reconstruction depends on the
$K\pi$ mass window and the $K^{*+}$ line shape
($\Gamma_{K^{*+}}\simeq48.5\,\mathrm{MeV}$) \cite{ParticleDataGroup:2026mpi}.
The nominal $\Xi_b^{\prime0}\phi$ threshold lies above both masses.

\begin{figure}[!t]
\centering
\includegraphics[width=0.95\linewidth]{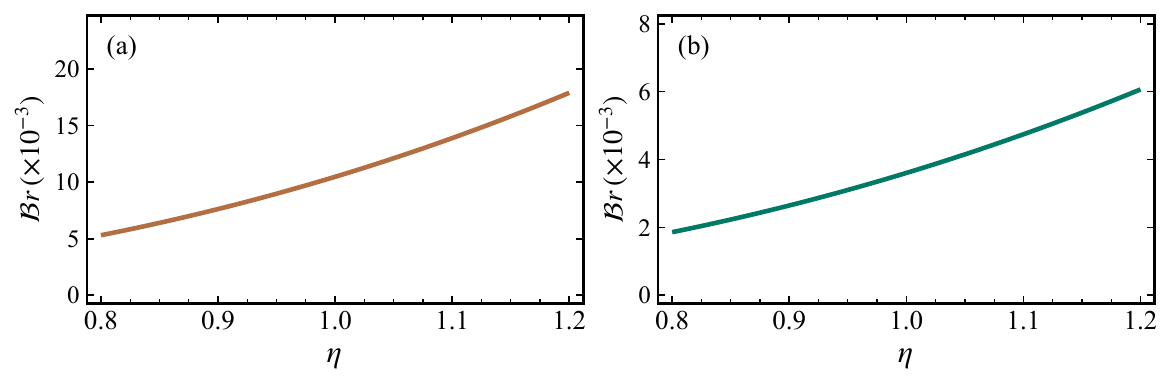}
\caption{Dependence of the total branching fractions on $\eta$ for
(a) $\Xi_{bc}^+\to\Sigma_b^+\bar K^{*0}$ and
(b) $\Xi_{bc}^0\to\Lambda_b^0\bar K^{*0}$.}
\label{fig:target-parameter-rate}
\end{figure}

For comparison with the proposed search channel
$\Xi_{bc}^+\to\Sigma_b^+\bar K^{*0}$, we consider
$\Xi_{bc}^0\to\Lambda_b^0\bar K^{*0}$, which contains the same vector meson
and requires one fewer charged pion in the final state.
The branching fractions of the charged and neutral modes are
$\MSBRTargetWithError$ and $\MSBRNeutralWithError$, respectively.
Both increase with $\eta$ in Fig.~\ref{fig:target-parameter-rate}.

\subsection{Relative sizes of the topological amplitudes}
\label{sec:topology-hierarchy}

We use the hierarchy of Refs.~\cite{Han:2021azw,Han:2021gkl}
as an order-of-magnitude reference,
\begin{equation}
 |T_R|:|C_R|:|C'_R|:|E_{1R}|:|E_{2R}|
 \sim 1:\epsilon_c:\epsilon_c^2:\epsilon_c^2:\epsilon_c^2,
 \qquad \epsilon_c=\frac{\Lambda_{\rm had}}{m_c},
 \label{eq:topology-power-counting}
\end{equation}
where $R=\bar{\mathbf 3},\mathbf 6$ labels the final baryon multiplet.
The leading spectator-$b$ mass cancels in the parent--daughter mass
difference, leaving the energy release at the charm scale.
The estimates $\Lambda_{\rm had}\sim0.3$--$0.5\GeV$ and
$m_c\sim1.3$--$1.5\GeV$ give $\epsilon_c\sim0.2$--$0.4$.
We use $\epsilon_c=0.3$ for comparison.

For a pure mode $f$ with a single CKM factor, we define
\begin{equation}
 \mathcal N_X(f)=
 \frac{\bigl[\sum_{\lambda_4,\lambda_3}|H_{\lambda_4\lambda_3}(f)|^2\bigr]^{1/2}}
 {|\lambda_f c_f|},
 \label{eq:topology-helicity-norm}
\end{equation}
where $X$ is the topology, $\lambda_f$ is the CKM factor, and $c_f$ is
the flavor-wavefunction coefficient in
Tables~\ref{tab:ms-t-rates}--\ref{tab:ms-ldonly-rates}.
The vector $\boldsymbol H$ contains the four allowed amplitudes of
Eq.~\eqref{eq:helicity-definition}. The resulting norms exclude the lifetimes
and explicit two-body phase-space factors that enter the branching fractions.
We evaluate them at $\eta=1$ with the squared-monopole form factor.

\begin{enumerate}
\item \textit{External emission has the largest sextet norm.}
The representative modes for $\widetilde T$, $\widetilde C$,
$\widetilde C'$, $\widetilde E_1$ and $\widetilde E_2$ are
$\Omega_{bc}^0\to\Omega_b^-\rho^+$,
$\Xi_{bc}^+\to\Sigma_b^+\bar K^{*0}$,
$\Omega_{bc}^0\to\Sigma_b^0\phi$,
$\Xi_{bc}^0\to\Sigma_b^+K^{*-}$ and
$\Xi_{bc}^0\to\Omega_b^-K^{*+}$, respectively. Their norms give
\begin{equation}
 \mathcal N_{\widetilde T}:\mathcal N_{\widetilde C}:
 \mathcal N_{\widetilde C'}:\mathcal N_{\widetilde E_1}:
 \mathcal N_{\widetilde E_2}
 =1:0.24:0.11:0.04:0.09.
 \label{eq:sextet-topology-norms}
\end{equation}
The $\widetilde C$ norm is second largest, followed by comparable
$\widetilde C'$ and $\widetilde E_2$ norms, with $\widetilde E_1$ smallest.

\item \textit{The antitriplet $C'$ norm exceeds the $E_1$ norm.}
The pure modes $\Omega_{bc}^0\to\Lambda_b^0\phi$ and
$\Xi_{bc}^0\to\Xi_b^0\phi$ give $\mathcal N_{C'}/\mathcal N_{E_1}=3.38$.
Relative to the direct $T_{\rm SD}$ norm in
$\Xi_{bc}^+\to\Xi_b^0\rho^+$, the $C'$ and $E_1$ norms are
$0.19$ and $0.06$, respectively.

\item \textit{The $C'$-to-$C$ norm ratio is larger in the selected antitriplet modes.}
In the SCS mode $\Xi_{bc}^0\to\Lambda_b^0\phi$, classified by
$-\lambda_s C$, the direct and rescattering amplitudes share the CKM
factor $\lambda_s$. Dividing the full helicity norm by $|\lambda_s|$
gives $\mathcal N_C^{\rm eff}/\mathcal N_{T_{\rm SD}}=0.34$.
The resulting ratio $\mathcal N_{C'}/\mathcal N_C^{\rm eff}=0.57$
exceeds the sextet ratio $\mathcal N_{\widetilde C'}/\mathcal N_{\widetilde C}=0.45$.
\end{enumerate}

\subsection{Isospin relations and \texorpdfstring{$U$}{U}-spin breaking}
\label{sec:flavor-symmetry-breaking}

Flavor SU(3) symmetry relates the weak decay amplitudes of doubly
heavy baryons~\cite{Egolf:2002nk,Wang:2017azm,Pan:2020qqo}.
We test isospin with helicity-amplitude triangles and $U$-spin with
partial-width ratios~\cite{Jia:2019zxi,Han:2021azw,Hu:2024uia}.
In the isospin limit, the CF amplitudes satisfy
\begin{align}
 H(\Xi_{bc}^+\to\Sigma_b^+\bar K^{*0})
 -\sqrt{2}\,H(\Xi_{bc}^0\to\Sigma_b^0\bar K^{*0})
 +H(\Xi_{bc}^0\to\Sigma_b^+K^{*-})&=0,\notag\\
 H(\Xi_{bc}^+\to\Xi_b^0\rho^+)
 -H(\Xi_{bc}^0\to\Xi_b^-\rho^+)
 +\sqrt{2}\,H(\Xi_{bc}^0\to\Xi_b^0\rho^0)&=0,\notag\\
 H(\Xi_{bc}^+\to\Xi_b^{\prime0}\rho^+)
 -H(\Xi_{bc}^0\to\Xi_b^{\prime-}\rho^+)
 +\sqrt{2}\,H(\Xi_{bc}^0\to\Xi_b^{\prime0}\rho^0)&=0.
 \label{eq:isospin-helicity-triangles}
\end{align}
These relations hold for each allowed helicity in our phase convention.
The first two triangles have the same isospin coefficients as the
corresponding $\Sigma_b\bar K$ and $\Xi_b\pi$ relations in
Ref.~\cite{Pan:2020qqo}.
For a relation with coefficients $c_i$, the residual is
\begin{equation}
 \epsilon_I=
 \frac{\left\|\sum_i c_i\boldsymbol H_i\right\|}
      {\sum_i|c_i|\,\|\boldsymbol H_i\|}.
 \label{eq:isospin-residual}
\end{equation}

We define four $U$-spin ratios,
\begin{equation}
\begin{aligned}
 R_A&=\left|\frac{\lambda_s}{\lambda_d}\right|^2
 \frac{\Gamma(\Xi_{bc}^0\to\Sigma_b^+\rho^-)}
      {\Gamma(\Omega_{bc}^0\to\Sigma_b^+K^{*-})},&\qquad
 R_B&=\frac{\Gamma(\Xi_{bc}^0\to\Xi_b^0K^{*0})}
           {\Gamma(\Omega_{bc}^0\to\Lambda_b^0\bar K^{*0})},\\[1ex]
 R_C&=\left|\frac{\lambda_s}{\lambda_d}\right|^2
 \frac{\Gamma(\Xi_{bc}^+\to\Lambda_b^0\rho^+)}
      {\Gamma(\Xi_{bc}^+\to\Xi_b^0K^{*+})},&\qquad
 R_D&=\frac{\Gamma(\Xi_{bc}^0\to\Xi_b^{\prime-}K^{*+})}
           {\Gamma(\Omega_{bc}^0\to\Xi_b^{\prime-}\rho^+)}.
\end{aligned}
 \label{eq:uspin-ratio-definitions}
\end{equation}
These ratios approach unity in the $U$-spin limit when
$\lambda_b=V_{cb}^*V_{ub}$ is neglected in
$\lambda_d+\lambda_s=-\lambda_b$. The numerical results retain the
complex CKM factors and both SCS weak sources. The same $\eta$ is used
for the numerator and denominator of each ratio.

\begin{enumerate}
\item \textit{The three isospin triangles close within $0.5\%$.}
At $\eta=1$, the residuals in Eq.~\eqref{eq:isospin-residual} are
$0.23\%$, $0.41\%$ and $0.04\%$, in the order of
Eq.~\eqref{eq:isospin-helicity-triangles}. Their largest values under the
cutoff variation are $0.24\%$, $0.42\%$ and $0.05\%$. The calculation
retains charge-dependent masses and couplings.

\item \textit{The two ratios from pure rescattering probe different effects.}
$R_A=0.26$ varies over $[0.26,0.27]$. Removing the external phase
space gives $0.24$. To identify the source of the suppression, define
\begin{equation}
 C_{\rm coh}=
 \frac{\left\|\sum_j\boldsymbol H_j\right\|^2}{\sum_j\|\boldsymbol H_j\|^2},
 \label{eq:ld-coherence-factor}
\end{equation}
where $\boldsymbol H_j$ is the helicity vector of diagram $j$.
For $R_A$, the CKM-weighted incoherent width ratio $0.95$ is reduced by the
coherence-factor ratio $0.28$. Interference between the two
baryon-spin exchange groups enhances the denominator more strongly.
Omitting spin-$3/2$ exchange gives $R_A=0.75$. Setting
$f_K=f_\pi$ and $f_{K^*}=f_\rho$ in the weak sources gives $R_A=0.49$.
$R_B=1.01$ varies over $[0.95,1.07]$, and its
phase-space-corrected value of $1.42$ shows how the external
kinematics compensate for unequal helicity norms.

\item \textit{Rescattering shifts the ratios with direct emission.}
$R_C$ changes from $1.56$ with the direct amplitudes alone to $0.91$
with the coherent sum, with a range of $[0.78,1.05]$.
For $R_D$, the corresponding values are $0.93$ and $1.83$, with a
range of $[1.51,2.24]$. Within the chosen $\eta$ interval, $R_C$
can reach unity, while the deviation of $R_D$ persists.
\end{enumerate}

\subsection{Decay asymmetry parameters}
\label{sec:ms-polarization}

The longitudinal and transverse vector fractions are
\begin{equation}
 F_L=\frac{\sum_{\lambda_4}|H_{\lambda_4,0}|^2}{\mathcal N_H},\qquad
 F_T=\frac{\sum_{\lambda_4}\sum_{\lambda_3=\pm1}|H_{\lambda_4,\lambda_3}|^2}
 {\mathcal N_H},\qquad
 \mathcal N_H=\sum_{\lambda_4,\lambda_3}|H_{\lambda_4,\lambda_3}|^2.
\end{equation}
Following Refs.~\cite{Hong:2022prk,Duan:2024zjv}, we define the baryon
helicity asymmetries in the transverse and longitudinal sectors and
the ratio of the two polarization fractions as
\begin{equation}
 \alpha=\frac{|H_{\frac12,1}|^2-|H_{-\frac12,-1}|^2}
 {|H_{\frac12,1}|^2+|H_{-\frac12,-1}|^2},\qquad
 \beta=\frac{|H_{\frac12,0}|^2-|H_{-\frac12,0}|^2}
 {|H_{\frac12,0}|^2+|H_{-\frac12,0}|^2},\qquad
 \gamma=\frac{F_T}{F_L}.
 \label{eq:angular-parameters-0}
\end{equation}
With $F_L+F_T=1$, the baryon polarization along its own momentum
$\bm p_4$ is
\begin{equation}
 P_L=\alpha F_T+\beta F_L.
 \label{eq:angular-parameters-1}
\end{equation}
Since $\bm p_4$ is along $-z$, the fixed-axis polarization is
$P_z=-P_L$. The $\alpha$ and $\beta$ in
Eq.~\eqref{eq:angular-parameters-0} refer to vector helicity sectors.
The Lee--Yang convention applies to spin-$1/2\to1/2+0$
decays~\cite{Lee:1957qs}. Relative helicity phases can enter
angular correlations in the full cascade~\cite{Bialas:1992ny}.

For an unpolarized parent and a two-pseudoscalar vector decay, the
normalized distribution after integration over the other angles is
\begin{equation}
 \frac{1}{\Gamma}\frac{d\Gamma}{dx}
 =\frac34(1-F_L)(1-x^2)+\frac32F_Lx^2,\qquad x=\cos\theta_V,
 \label{eq:ms-vector-angle}
\end{equation}
where $\theta_V$ is measured in the vector rest frame from its flight
direction in the parent rest frame. For $\bar K^{*0}\to K^-\pi^+$ we
use the $K^-$ direction. The acceptance-corrected moment
$\langle P_2(x)\rangle=(3F_L-1)/5$ gives $F_L$. The distribution is
flat at $F_L=1/3$, and equal longitudinal and transverse rates give
$F_L=1/2$. The three-body decay $\omega\to3\pi$ requires a separate
angular analysis. Measuring $P_L$ requires a baryon-spin analyzer;
measuring $\alpha$ and $\beta$ also requires resolving the two vector
polarization sectors. Tables~\ref{tab:ms-t-parameters}--\ref{tab:ms-ldonly-parameters}
give the five parameters in the same decay classes as the branching fractions.

\begingroup
\begin{table}[!t]
\centering
\caption{Decay asymmetry parameters for modes with direct $T$ emission.
Double rules separate CF, SCS and DCS modes. The cutoff variation
follows Sec.~\ref{sec:inputs}.}
\label{tab:ms-t-parameters}
\small\setlength{\tabcolsep}{3.100pt}\renewcommand{\arraystretch}{1.100}
\begin{tabular}{@{}lrrrrr@{}}
\toprule
Decay mode & $\alpha$ & $\beta$ & $\gamma$ & $P_L$ & $F_L$ \\
\midrule
$\Xi_{bc}^+\to \Xi_b^0\,\rho^+$ & $-0.91^{+0.01}_{-0.01}$ & $-0.86^{+0.03}_{-0.03}$ & $0.63^{+0.09}_{-0.08}$ & $-0.88^{+0.02}_{-0.02}$ & $0.61^{+0.03}_{-0.03}$ \\
$\phantom{\Xi_{bc}^+}\to \Xi_b^{\prime0}\,\rho^+$ & $-0.52^{+0.01}_{-0.01}$ & $-0.71^{+0.01}_{-0.01}$ & $1.50^{+0.01}_{-0.01}$ & $-0.60^{+0.01}_{-0.01}$ & $0.40^{+0.01}_{-0.01}$ \\
\addlinespace[2pt]
$\Xi_{bc}^0\to \Xi_b^-\,\rho^+$ & $-0.89^{+0.01}_{-0.01}$ & $-0.61^{+0.04}_{-0.04}$ & $0.27^{+0.03}_{-0.03}$ & $-0.67^{+0.04}_{-0.03}$ & $0.79^{+0.02}_{-0.02}$ \\
$\phantom{\Xi_{bc}^0}\to \Xi_b^{\prime-}\,\rho^+$ & $-0.55^{+0.01}_{-0.01}$ & $-0.70^{+0.01}_{-0.01}$ & $1.44^{+0.01}_{-0.01}$ & $-0.61^{+0.01}_{-0.01}$ & $0.41^{+0.01}_{-0.01}$ \\
\addlinespace[2pt]
$\Omega_{bc}^0\to \Omega_b^-\,\rho^+$ & $-0.57$ & $-0.68$ & $1.46$ & $-0.62$ & $0.41$ \\
\midrule[0.400pt]
\midrule[0.400pt]
$\Xi_{bc}^+\to \Lambda_b^0\,\rho^+$ & $-0.99^{+0.01}_{-0.01}$ & $-0.66^{+0.01}_{-0.01}$ & $0.45^{+0.08}_{-0.06}$ & $-0.76^{+0.01}_{-0.01}$ & $0.69^{+0.03}_{-0.04}$ \\
$\phantom{\Xi_{bc}^+}\to \Xi_b^0\,K^{*+}$ & $-0.77^{+0.02}_{-0.02}$ & $-0.99^{+0.02}_{-0.01}$ & $1.03^{+0.12}_{-0.12}$ & $-0.88^{+0.01}_{-0.01}$ & $0.49^{+0.03}_{-0.03}$ \\
$\phantom{\Xi_{bc}^+}\to \Sigma_b^0\,\rho^+$ & $-0.58^{+0.03}_{-0.02}$ & $-0.79^{+0.01}_{-0.01}$ & $1.32^{+0.01}_{-0.02}$ & $-0.67^{+0.02}_{-0.01}$ & $0.43^{+0.01}_{-0.01}$ \\
$\phantom{\Xi_{bc}^+}\to \Xi_b^{\prime0}\,K^{*+}$ & $-0.45^{+0.01}_{-0.01}$ & $-0.58^{+0.02}_{-0.02}$ & $1.81^{+0.01}_{-0.01}$ & $-0.50^{+0.01}_{-0.01}$ & $0.36^{+0.01}_{-0.01}$ \\
\addlinespace[2pt]
$\Xi_{bc}^0\to \Xi_b^-\,K^{*+}$ & $-0.81^{+0.01}_{-0.01}$ & $-0.86^{+0.01}_{-0.01}$ & $0.60^{+0.01}_{-0.01}$ & $-0.84^{+0.01}_{-0.01}$ & $0.63^{+0.01}_{-0.01}$ \\
$\phantom{\Xi_{bc}^0}\to \Sigma_b^-\,\rho^+$ & $-0.65^{+0.01}_{-0.01}$ & $-0.81^{+0.01}_{-0.01}$ & $1.29^{+0.01}_{-0.01}$ & $-0.72^{+0.01}_{-0.01}$ & $0.44^{+0.01}_{-0.01}$ \\
$\phantom{\Xi_{bc}^0}\to \Xi_b^{\prime-}\,K^{*+}$ & $-0.44^{+0.01}_{-0.01}$ & $-0.53^{+0.01}_{-0.01}$ & $1.76^{+0.01}_{-0.01}$ & $-0.47^{+0.01}_{-0.01}$ & $0.36^{+0.01}_{-0.01}$ \\
\addlinespace[2pt]
$\Omega_{bc}^0\to \Xi_b^-\,\rho^+$ & $-0.99^{+0.01}_{-0.01}$ & $-0.41^{+0.09}_{-0.08}$ & $0.19^{+0.03}_{-0.02}$ & $-0.50^{+0.09}_{-0.08}$ & $0.84^{+0.02}_{-0.02}$ \\
$\phantom{\Omega_{bc}^0}\to \Xi_b^{\prime-}\,\rho^+$ & $-0.73^{+0.02}_{-0.02}$ & $-0.86^{+0.03}_{-0.03}$ & $1.26^{+0.02}_{-0.01}$ & $-0.79^{+0.02}_{-0.03}$ & $0.44^{+0.01}_{-0.01}$ \\
$\phantom{\Omega_{bc}^0}\to \Omega_b^-\,K^{*+}$ & $-0.38^{+0.01}_{-0.01}$ & $-0.43^{+0.01}_{-0.01}$ & $1.82^{+0.01}_{-0.01}$ & $-0.40^{+0.01}_{-0.01}$ & $0.35^{+0.01}_{-0.01}$ \\
\midrule[0.400pt]
\midrule[0.400pt]
$\Xi_{bc}^+\to \Lambda_b^0\,K^{*+}$ & $-0.90^{+0.01}_{-0.01}$ & $-0.89^{+0.03}_{-0.03}$ & $0.74^{+0.10}_{-0.09}$ & $-0.89^{+0.02}_{-0.01}$ & $0.58^{+0.03}_{-0.03}$ \\
$\phantom{\Xi_{bc}^+}\to \Sigma_b^0\,K^{*+}$ & $-0.52^{+0.01}_{-0.01}$ & $-0.69^{+0.01}_{-0.01}$ & $1.67^{+0.01}_{-0.02}$ & $-0.59^{+0.01}_{-0.01}$ & $0.38^{+0.01}_{-0.01}$ \\
\addlinespace[2pt]
$\Xi_{bc}^0\to \Sigma_b^-\,K^{*+}$ & $-0.56^{+0.01}_{-0.01}$ & $-0.68^{+0.01}_{-0.01}$ & $1.59^{+0.01}_{-0.01}$ & $-0.60^{+0.01}_{-0.01}$ & $0.39^{+0.01}_{-0.01}$ \\
\addlinespace[2pt]
$\Omega_{bc}^0\to \Xi_b^-\,K^{*+}$ & $-0.91^{+0.01}_{-0.01}$ & $-0.71^{+0.03}_{-0.02}$ & $0.39^{+0.03}_{-0.03}$ & $-0.77^{+0.02}_{-0.02}$ & $0.72^{+0.02}_{-0.02}$ \\
$\phantom{\Omega_{bc}^0}\to \Xi_b^{\prime-}\,K^{*+}$ & $-0.57^{+0.01}_{-0.01}$ & $-0.64^{+0.01}_{-0.01}$ & $1.60^{+0.01}_{-0.01}$ & $-0.60^{+0.01}_{-0.01}$ & $0.38^{+0.01}_{-0.01}$ \\
\bottomrule
\end{tabular}
\end{table}
\endgroup

\begingroup
\begin{table}[!t]
\centering
\caption{Decay asymmetry parameters for modes with direct $C$ emission.
Double rules separate CF, SCS and DCS modes. The cutoff variation
follows Sec.~\ref{sec:inputs}.}
\label{tab:ms-c-parameters}
\normalsize\setlength{\tabcolsep}{3.100pt}\renewcommand{\arraystretch}{1.100}
\begin{tabular}{@{}lrrrrr@{}}
\toprule
Decay mode & $\alpha$ & $\beta$ & $\gamma$ & $P_L$ & $F_L$ \\
\midrule
$\Xi_{bc}^+\to \Sigma_b^+\,\bar K^{*0}$ & $-0.88^{+0.01}_{-0.01}$ & $0.21^{+0.03}_{-0.03}$ & $2.16^{+0.01}_{-0.01}$ & $-0.53^{+0.01}_{-0.01}$ & $0.32^{+0.01}_{-0.01}$ \\
\addlinespace[2pt]
$\Xi_{bc}^0\to \Lambda_b^0\,\bar K^{*0}$ & $-0.71^{+0.01}_{-0.01}$ & $-0.01^{+0.12}_{-0.14}$ & $2.90^{+0.03}_{-0.08}$ & $-0.53^{+0.04}_{-0.04}$ & $0.26^{+0.01}_{-0.01}$ \\
$\phantom{\Xi_{bc}^0}\to \Sigma_b^0\,\bar K^{*0}$ & $-0.91^{+0.01}_{-0.01}$ & $0.12^{+0.04}_{-0.05}$ & $3.02^{+0.01}_{-0.01}$ & $-0.65^{+0.02}_{-0.02}$ & $0.25^{+0.01}_{-0.01}$ \\
\addlinespace[2pt]
$\Omega_{bc}^0\to \Xi_b^0\,\bar K^{*0}$ & $-0.87^{+0.01}_{-0.01}$ & $0.15^{+0.06}_{-0.08}$ & $3.47^{+0.08}_{-0.08}$ & $-0.64^{+0.01}_{-0.02}$ & $0.22^{+0.01}_{-0.01}$ \\
$\phantom{\Omega_{bc}^0}\to \Xi_b^{\prime0}\,\bar K^{*0}$ & $-0.80^{+0.01}_{-0.01}$ & $0.33^{+0.05}_{-0.05}$ & $2.45^{+0.01}_{-0.01}$ & $-0.47^{+0.01}_{-0.01}$ & $0.29^{+0.01}_{-0.01}$ \\
\midrule[0.400pt]
\midrule[0.400pt]
$\Xi_{bc}^+\to \Sigma_b^+\,\rho^0$ & $-0.82^{+0.01}_{-0.01}$ & $-0.77^{+0.02}_{-0.01}$ & $1.80^{+0.05}_{-0.05}$ & $-0.80^{+0.01}_{-0.01}$ & $0.36^{+0.01}_{-0.01}$ \\
$\phantom{\Xi_{bc}^+}\to \Sigma_b^+\,\omega$ & $-0.93^{+0.01}_{-0.01}$ & $0.62^{+0.01}_{-0.01}$ & $1.94^{+0.01}_{-0.02}$ & $-0.40^{+0.01}_{-0.01}$ & $0.34^{+0.01}_{-0.01}$ \\
$\phantom{\Xi_{bc}^+}\to \Sigma_b^+\,\phi$ & $-0.75^{+0.01}_{-0.01}$ & $-0.01^{+0.04}_{-0.05}$ & $2.25^{+0.03}_{-0.04}$ & $-0.52^{+0.01}_{-0.01}$ & $0.31^{+0.01}_{-0.01}$ \\
\addlinespace[2pt]
$\Xi_{bc}^0\to \Lambda_b^0\,\rho^0$ & $-0.73^{+0.01}_{-0.01}$ & $0.28^{+0.01}_{-0.01}$ & $2.46^{+0.18}_{-0.15}$ & $-0.44^{+0.01}_{-0.01}$ & $0.29^{+0.01}_{-0.01}$ \\
$\phantom{\Xi_{bc}^0}\to \Lambda_b^0\,\omega$ & $-0.85^{+0.01}_{-0.01}$ & $0.54^{+0.07}_{-0.10}$ & $1.42^{+0.05}_{-0.05}$ & $-0.27^{+0.05}_{-0.06}$ & $0.41^{+0.01}_{-0.01}$ \\
$\phantom{\Xi_{bc}^0}\to \Lambda_b^0\,\phi$ & $-0.76^{+0.01}_{-0.01}$ & $-0.85^{+0.04}_{-0.04}$ & $1.97^{+0.10}_{-0.14}$ & $-0.79^{+0.02}_{-0.02}$ & $0.34^{+0.02}_{-0.01}$ \\
$\phantom{\Xi_{bc}^0}\to \Sigma_b^0\,\rho^0$ & $-0.76^{+0.01}_{-0.01}$ & $-0.33^{+0.02}_{-0.02}$ & $2.69^{+0.06}_{-0.06}$ & $-0.65^{+0.01}_{-0.01}$ & $0.27^{+0.01}_{-0.01}$ \\
$\phantom{\Xi_{bc}^0}\to \Sigma_b^0\,\omega$ & $-0.89^{+0.02}_{-0.02}$ & $0.76^{+0.04}_{-0.06}$ & $1.94^{+0.01}_{-0.01}$ & $-0.33^{+0.03}_{-0.03}$ & $0.34^{+0.01}_{-0.01}$ \\
$\phantom{\Xi_{bc}^0}\to \Sigma_b^0\,\phi$ & $-0.74^{+0.01}_{-0.01}$ & $-0.02^{+0.04}_{-0.05}$ & $2.25^{+0.03}_{-0.04}$ & $-0.52^{+0.01}_{-0.01}$ & $0.31^{+0.01}_{-0.01}$ \\
\addlinespace[2pt]
$\Omega_{bc}^0\to \Xi_b^0\,\rho^0$ & $-0.86^{+0.01}_{-0.01}$ & $-0.77^{+0.02}_{-0.02}$ & $1.75^{+0.05}_{-0.06}$ & $-0.83^{+0.01}_{-0.01}$ & $0.36^{+0.01}_{-0.01}$ \\
$\phantom{\Omega_{bc}^0}\to \Xi_b^0\,\omega$ & $-0.93^{+0.01}_{-0.01}$ & $0.10^{+0.01}_{-0.01}$ & $1.20^{+0.01}_{-0.01}$ & $-0.46^{+0.01}_{-0.01}$ & $0.45^{+0.01}_{-0.01}$ \\
$\phantom{\Omega_{bc}^0}\to \Xi_b^0\,\phi$ & $-0.51^{+0.01}_{-0.01}$ & $0.28^{+0.08}_{-0.09}$ & $2.01^{+0.01}_{-0.02}$ & $-0.25^{+0.03}_{-0.04}$ & $0.33^{+0.01}_{-0.01}$ \\
$\phantom{\Omega_{bc}^0}\to \Xi_b^{\prime0}\,\rho^0$ & $-0.66^{+0.01}_{-0.01}$ & $-0.95^{+0.01}_{-0.01}$ & $1.71^{+0.05}_{-0.05}$ & $-0.77^{+0.01}_{-0.01}$ & $0.37^{+0.01}_{-0.01}$ \\
$\phantom{\Omega_{bc}^0}\to \Xi_b^{\prime0}\,\omega$ & $-0.91^{+0.01}_{-0.01}$ & $0.28^{+0.01}_{-0.02}$ & $1.70^{+0.02}_{-0.02}$ & $-0.47^{+0.01}_{-0.01}$ & $0.37^{+0.01}_{-0.01}$ \\
$\phantom{\Omega_{bc}^0}\to \Xi_b^{\prime0}\,\phi$ & $-0.53^{+0.02}_{-0.02}$ & $0.06^{+0.03}_{-0.04}$ & $2.10^{+0.02}_{-0.03}$ & $-0.34^{+0.01}_{-0.01}$ & $0.32^{+0.01}_{-0.01}$ \\
\midrule[0.400pt]
\midrule[0.400pt]
$\Xi_{bc}^+\to \Sigma_b^+\,K^{*0}$ & $-0.80^{+0.01}_{-0.01}$ & $-0.24^{+0.05}_{-0.05}$ & $2.17^{+0.01}_{-0.01}$ & $-0.63^{+0.01}_{-0.01}$ & $0.32^{+0.01}_{-0.01}$ \\
\addlinespace[2pt]
$\Xi_{bc}^0\to \Lambda_b^0\,K^{*0}$ & $-0.80^{+0.01}_{-0.01}$ & $0.02^{+0.06}_{-0.08}$ & $2.42^{+0.01}_{-0.02}$ & $-0.56^{+0.02}_{-0.02}$ & $0.29^{+0.01}_{-0.01}$ \\
$\phantom{\Xi_{bc}^0}\to \Sigma_b^0\,K^{*0}$ & $-0.64^{+0.01}_{-0.01}$ & $-0.04^{+0.04}_{-0.05}$ & $2.03^{+0.01}_{-0.01}$ & $-0.45^{+0.01}_{-0.01}$ & $0.33^{+0.01}_{-0.01}$ \\
\addlinespace[2pt]
$\Omega_{bc}^0\to \Xi_b^0\,K^{*0}$ & $-0.73^{+0.01}_{-0.01}$ & $-0.63^{+0.09}_{-0.09}$ & $1.98^{+0.08}_{-0.11}$ & $-0.69^{+0.03}_{-0.03}$ & $0.34^{+0.01}_{-0.01}$ \\
$\phantom{\Omega_{bc}^0}\to \Xi_b^{\prime0}\,K^{*0}$ & $-0.86^{+0.01}_{-0.01}$ & $-0.22^{+0.06}_{-0.06}$ & $2.50^{+0.06}_{-0.06}$ & $-0.68^{+0.01}_{-0.01}$ & $0.29^{+0.01}_{-0.01}$ \\
\bottomrule
\end{tabular}
\end{table}
\endgroup

\begingroup
\begin{table}[!t]
\centering
\caption{Decay asymmetry parameters for modes without a direct amplitude.
Double rules separate CF, SCS and DCS modes. The cutoff variation
follows Sec.~\ref{sec:inputs}.}
\label{tab:ms-ldonly-parameters}
\normalsize\setlength{\tabcolsep}{3.100pt}\renewcommand{\arraystretch}{1.100}
\begin{tabular}{@{}lrrrrr@{}}
\toprule
Decay mode & $\alpha$ & $\beta$ & $\gamma$ & $P_L$ & $F_L$ \\
\midrule
$\Xi_{bc}^0\to \Xi_b^0\,\rho^0$ & $-0.83^{+0.01}_{-0.01}$ & $0.86^{+0.03}_{-0.04}$ & $0.91^{+0.07}_{-0.07}$ & $0.06^{+0.01}_{-0.02}$ & $0.52^{+0.02}_{-0.02}$ \\
$\phantom{\Xi_{bc}^0}\to \Xi_b^0\,\omega$ & $-0.31^{+0.01}_{-0.01}$ & $0.14^{+0.03}_{-0.03}$ & $0.42^{+0.02}_{-0.02}$ & $0.00^{+0.02}_{-0.03}$ & $0.70^{+0.01}_{-0.01}$ \\
$\phantom{\Xi_{bc}^0}\to \Xi_b^0\,\phi$ & $0.68^{+0.02}_{-0.02}$ & $0.36^{+0.02}_{-0.02}$ & $0.25^{+0.01}_{-0.01}$ & $0.43^{+0.02}_{-0.02}$ & $0.80^{+0.01}_{-0.01}$ \\
$\phantom{\Xi_{bc}^0}\to \Sigma_b^+\,K^{*-}$ & $0.29^{+0.02}_{-0.04}$ & $0.44^{+0.10}_{-0.12}$ & $5.12^{+1.70}_{-1.40}$ & $0.31^{+0.03}_{-0.05}$ & $0.16^{+0.05}_{-0.04}$ \\
$\phantom{\Xi_{bc}^0}\to \Xi_b^{\prime0}\,\rho^0$ & $-0.34^{+0.01}_{-0.01}$ & $-0.05^{+0.01}_{-0.01}$ & $1.79^{+0.01}_{-0.01}$ & $-0.24^{+0.01}_{-0.01}$ & $0.36^{+0.01}_{-0.01}$ \\
$\phantom{\Xi_{bc}^0}\to \Xi_b^{\prime0}\,\omega$ & $-0.12^{+0.02}_{-0.03}$ & $0.39^{+0.05}_{-0.04}$ & $0.91^{+0.01}_{-0.01}$ & $0.15^{+0.01}_{-0.01}$ & $0.52^{+0.01}_{-0.01}$ \\
$\phantom{\Xi_{bc}^0}\to \Omega_b^-\,K^{*+}$ & $-0.10^{+0.01}_{-0.01}$ & $-0.11^{+0.01}_{-0.01}$ & $2.00^{+0.01}_{-0.01}$ & $-0.10^{+0.01}_{-0.01}$ & $0.33^{+0.01}_{-0.01}$ \\
\midrule[0.400pt]
\midrule[0.400pt]
$\Xi_{bc}^0\to \Xi_b^0\,K^{*0}$ & $-0.45^{+0.01}_{-0.03}$ & $0.94^{+0.01}_{-0.01}$ & $0.98^{+0.04}_{-0.06}$ & $0.25^{+0.01}_{-0.01}$ & $0.51^{+0.02}_{-0.01}$ \\
$\phantom{\Xi_{bc}^0}\to \Sigma_b^+\,\rho^-$ & $0.16^{+0.05}_{-0.09}$ & $-0.28^{+0.01}_{-0.01}$ & $2.52^{+0.40}_{-0.36}$ & $0.03^{+0.05}_{-0.08}$ & $0.28^{+0.03}_{-0.03}$ \\
$\phantom{\Xi_{bc}^0}\to \Xi_b^{\prime0}\,K^{*0}$ & $0.09^{+0.02}_{-0.02}$ & $0.17^{+0.01}_{-0.01}$ & $1.61^{+0.02}_{-0.02}$ & $0.12^{+0.02}_{-0.02}$ & $0.38^{+0.01}_{-0.01}$ \\
\addlinespace[2pt]
$\Omega_{bc}^0\to \Lambda_b^0\,\bar K^{*0}$ & $-0.72^{+0.01}_{-0.01}$ & $0.43^{+0.17}_{-0.18}$ & $12.90^{+0.50}_{-0.79}$ & $-0.64^{+0.03}_{-0.02}$ & $0.07^{+0.01}_{-0.01}$ \\
$\phantom{\Omega_{bc}^0}\to \Sigma_b^+\,K^{*-}$ & $0.11^{+0.01}_{-0.01}$ & $0.23^{+0.05}_{-0.07}$ & $24.01^{+11.44}_{-8.48}$ & $0.11^{+0.01}_{-0.01}$ & $0.04^{+0.02}_{-0.01}$ \\
$\phantom{\Omega_{bc}^0}\to \Sigma_b^0\,\bar K^{*0}$ & $0.75^{+0.04}_{-0.05}$ & $0.69^{+0.01}_{-0.01}$ & $1.89^{+0.07}_{-0.07}$ & $0.73^{+0.03}_{-0.03}$ & $0.35^{+0.01}_{-0.01}$ \\
\midrule[0.400pt]
\midrule[0.400pt]
$\Omega_{bc}^0\to \Lambda_b^0\,\rho^0$ & $-0.33^{+0.02}_{-0.02}$ & $0.77^{+0.02}_{-0.02}$ & $0.25^{+0.01}_{-0.01}$ & $0.55^{+0.01}_{-0.01}$ & $0.80^{+0.01}_{-0.01}$ \\
$\phantom{\Omega_{bc}^0}\to \Lambda_b^0\,\omega$ & $-0.85^{+0.01}_{-0.01}$ & $0.13^{+0.07}_{-0.06}$ & $0.24^{+0.02}_{-0.02}$ & $-0.06^{+0.07}_{-0.06}$ & $0.81^{+0.01}_{-0.01}$ \\
$\phantom{\Omega_{bc}^0}\to \Lambda_b^0\,\phi$ & $-0.83^{+0.01}_{-0.01}$ & $0.91^{+0.01}_{-0.01}$ & $1.09^{+0.05}_{-0.06}$ & $0.00^{+0.02}_{-0.01}$ & $0.48^{+0.01}_{-0.01}$ \\
$\phantom{\Omega_{bc}^0}\to \Sigma_b^+\,\rho^-$ & $0.11^{+0.01}_{-0.01}$ & $-0.03^{+0.13}_{-0.17}$ & $70.53^{+14.81}_{-16.57}$ & $0.11^{+0.01}_{-0.01}$ & $0.01^{+0.01}_{-0.01}$ \\
$\phantom{\Omega_{bc}^0}\to \Sigma_b^0\,\rho^0$ & $-0.99^{+0.01}_{-0.01}$ & $-0.49^{+0.02}_{-0.02}$ & $2.22^{+0.09}_{-0.09}$ & $-0.83^{+0.02}_{-0.01}$ & $0.31^{+0.01}_{-0.01}$ \\
$\phantom{\Omega_{bc}^0}\to \Sigma_b^0\,\omega$ & $0.37^{+0.02}_{-0.02}$ & $-0.42^{+0.06}_{-0.05}$ & $1.32^{+0.02}_{-0.02}$ & $0.03^{+0.02}_{-0.02}$ & $0.43^{+0.01}_{-0.01}$ \\
$\phantom{\Omega_{bc}^0}\to \Sigma_b^0\,\phi$ & $-0.21^{+0.01}_{-0.01}$ & $0.40^{+0.02}_{-0.02}$ & $1.85^{+0.01}_{-0.03}$ & $0.01^{+0.01}_{-0.01}$ & $0.35^{+0.01}_{-0.01}$ \\
$\phantom{\Omega_{bc}^0}\to \Sigma_b^-\,\rho^+$ & $-0.57^{+0.02}_{-0.02}$ & $-0.45^{+0.04}_{-0.04}$ & $1.36^{+0.01}_{-0.01}$ & $-0.52^{+0.03}_{-0.03}$ & $0.42^{+0.01}_{-0.01}$ \\
\bottomrule
\end{tabular}
\end{table}
\endgroup
\par

\begin{figure}[!t]
\centering
\includegraphics[width=\linewidth]{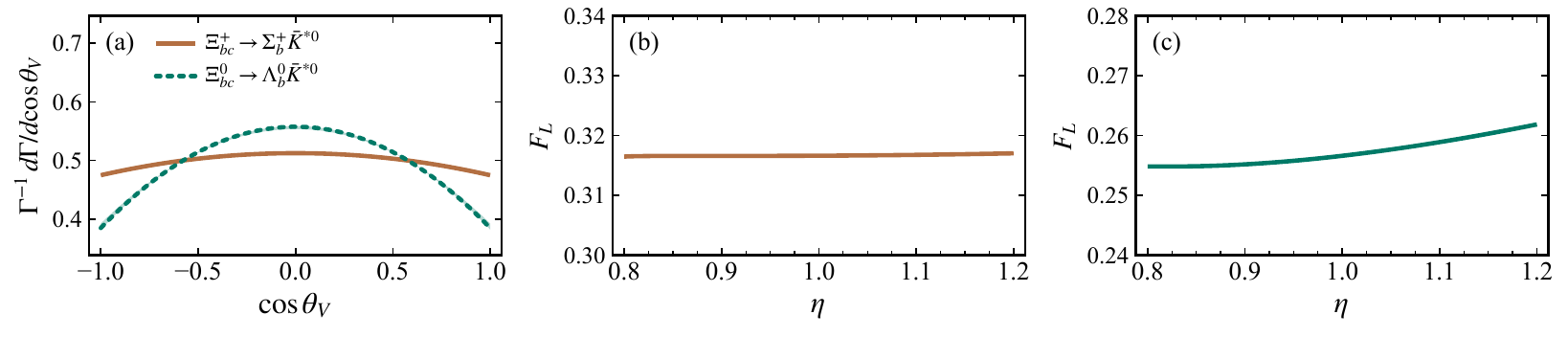}
\caption{(a) Normalized $\bar K^{*0}\to K^-\pi^+$ angular distributions
for the two representative modes before detector acceptance effects.
The solid and dotted curves show the charged and neutral cascades,
respectively, at $\eta=1$. The bands show the variation for
$\eta=1.0\pm0.2$. The longitudinal fractions $F_L$ as functions of $\eta$
are shown for (b) $\Xi_{bc}^+\to\Sigma_b^+\bar K^{*0}$ and
(c) $\Xi_{bc}^0\to\Lambda_b^0\bar K^{*0}$.}
\label{fig:ms-angular-parameters}
\end{figure}

\begin{figure}[!t]
\centering
\includegraphics[width=0.95\linewidth]{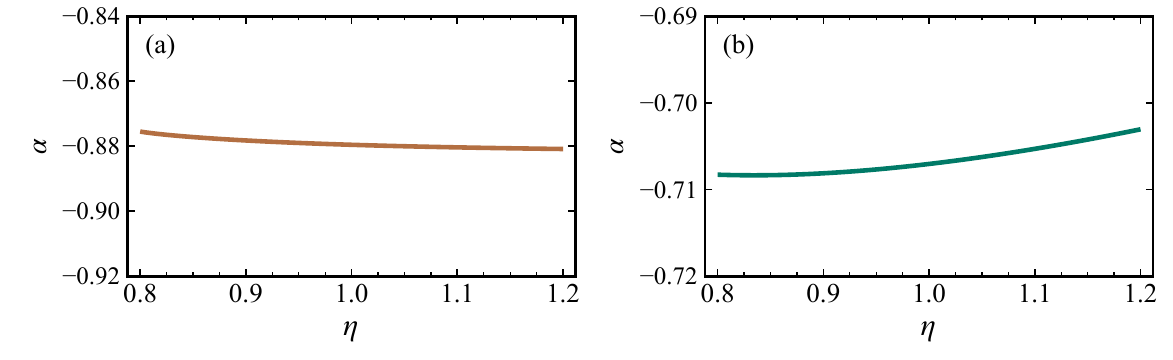}
\caption{Dependence of the transverse-sector baryon helicity asymmetry
$\alpha$ on $\eta$ for (a) $\Xi_{bc}^+\to\Sigma_b^+\bar K^{*0}$ and
(b) $\Xi_{bc}^0\to\Lambda_b^0\bar K^{*0}$.}
\label{fig:target-parameter-alpha}
\end{figure}

\begin{enumerate}
\item \textit{The direct-$T$ modes have negative baryon polarization.}
At the central inputs, $P_L$ ranges from $-0.89$ to $-0.40$ and $F_L$
from $0.35$ to $0.84$. The $\Xi_b\rho^+$ and $\Xi_b'\rho^+$
channels have different vector polarizations despite sharing the
direct-$T$ topology. Their $F_L$ values are
$(\MSFLChargedXi,\MSFLChargedPrime)$ for the charged parent and
$(\MSFLNeutralXi,\MSFLNeutralPrime)$ for the neutral parent.

\item \textit{Both representative modes favor transverse vector polarization.}
At $\eta=1$, their polarization parameters are
\begin{equation}
 \begin{aligned}
  F_L(\Xi_{bc}^+\to\Sigma_b^+\bar K^{*0})&=0.32,\qquad
   &P_L(\Xi_{bc}^+\to\Sigma_b^+\bar K^{*0})&=\MSPLTargetWithError,\\
  F_L(\Xi_{bc}^0\to\Lambda_b^0\bar K^{*0})&=0.26,\qquad
   &P_L(\Xi_{bc}^0\to\Lambda_b^0\bar K^{*0})&=\MSPLNeutralWithError.
 \end{aligned}
 \label{eq:ms-updated-polarizations}
\end{equation}
The errors shown for $P_L$ reflect the cutoff variation. Across
$\eta=1.0\pm0.2$, both $P_L$ values remain negative and both $F_L$
values stay below $1/3$, giving negative second Legendre moments.
At a common $\eta$, the charged-mode $F_L$ exceeds the neutral-mode
value by $0.055$--$0.062$. The angular observables probe relative
helicity weights and generally depend weakly on $\eta$. We illustrate
this behavior with $F_L$ in Fig.~\ref{fig:ms-angular-parameters}(b,c)
and $\alpha$ in Fig.~\ref{fig:target-parameter-alpha}.

\item \textit{Transverse interference lowers $F_L$ in the charged mode.}
The isolated spin-$3/2$ exchange is predominantly transverse
($F_L=0.07$). Its interference with the other amplitudes adds
$5.40\times10^{-4}$ to the transverse branching fraction and
$4.08\times10^{-5}$ to the longitudinal one at $\eta=1$.
This predominantly transverse enhancement lowers the coherent
$F_L$ from $0.33$ to $0.32$.
\end{enumerate}

\subsection{\texorpdfstring{$CP$ violation}{CP violation}}
\label{sec:ms-cp}

For the $CP$ comparison, we pair opposite final helicities~\cite{Wang:2024qff},
$(\lambda_4,\lambda_3)\leftrightarrow(-\lambda_4,-\lambda_3)$
between conjugate decays, and define
\begin{align}
 A_{CP}^{\rm dir}
 &=\frac{\Gamma-\bar\Gamma}{\Gamma+\bar\Gamma},\notag\\
 A_{CP}^{\alpha}
 &=\frac{\alpha+\bar\alpha}{\alpha-\bar\alpha},\qquad
 A_{CP}^{\beta}=\frac{\beta+\bar\beta}{\beta-\bar\beta},\qquad
 A_{CP}^{\gamma}=\frac{\gamma-\bar\gamma}{\gamma+\bar\gamma},\qquad
 A_{CP}^{P_L}=\frac{P_L+\bar P_L}{P_L-\bar P_L}.
 \label{eq:cp-definitions}
\end{align}
For equal particle and antiparticle lifetimes, the $CP$-averaged
branching fraction is $\mathcal Br_{\rm av}=(\mathcal Br+\bar{\mathcal Br})/2
=\mathcal Br/(1+A_{CP}^{\rm dir})$. For the two CF modes compared in Fig.~\ref{fig:ms-angular-parameters},
$A_{CP}^{\rm dir}=0$ in the retained approximation, so the quoted
particle and $CP$-averaged rates coincide.
In the $CP$-symmetric limit, the parity-odd parameters satisfy
$\bar O=-O$, whereas $\bar\gamma=\gamma$.
The angular ratios are undefined when their denominators vanish.
The role of final-state rescattering in $CP$ violation has been
studied in charmed baryon decays~\cite{He:2024unv,Yang:2025orn,Lai:2025ryi}
and bottom baryon decays~\cite{Wang:2024oyi,Duan:2024zjv}.
We evaluate $CP$ violation in the tree-source rescattering model of
Eq.~\eqref{eq:Heff}, retaining the small relative weak phase of the SCS
sources. Penguin operators enter at the same weak-phase order and are
outside this approximation. Direct $CP$ violation arises from
interference between weak sources
with different weak and strong phases.
For an SCS channel, write $H=\lambda_d h_d+\lambda_s h_s$, with
strong amplitudes $h_d,h_s$ and $\lambda_q=V_{cq}^*V_{uq}$.
The rate difference entering Table~\ref{tab:ms-scs-cp} is
\begin{equation}
 \Gamma-\bar\Gamma=-4\Phi\,
 \operatorname{Im}(\lambda_d\lambda_s^*)\,
 \operatorname{Im}\sum_{\lambda_4,\lambda_3}
 h_{d,\lambda_4\lambda_3}h_{s,\lambda_4\lambda_3}^*,
 \qquad \Phi=\frac{|\bm p|}{16\pi m_i^2}.
 \label{eq:ms-cp-interference}
\end{equation}
The CF and DCS modes each have a single retained weak phase.
Three of the SCS modes also carry a single weak factor, $\lambda_s$.
In all these single-phase modes, the decay rate and each helicity
strength equal those of their $CP$ partners. Table~\ref{tab:ms-scs-cp}
gives the asymmetries for the other SCS modes.
The largest central direct magnitude occurs in
$\Omega_{bc}^0\to\Xi_b^{\prime0}\rho^0$, with
$A_{CP}^{\rm dir}=-1.13\times10^{-3}$ and $\mathcal Br=\MSBRCPMax$.
Varying $\eta$ gives $[-1.16,-1.11]\times10^{-3}$.
The next-largest central magnitude is
$|A_{CP}^{\rm dir}|=9.20\times10^{-4}$ in
$\Omega_{bc}^0\to\Xi_b^0\rho^0$, with $\mathcal Br=\MSBRCPSecond$.

A common rescaling of the helicity amplitudes cancels from the $CP$
ratios in Eq.~\eqref{eq:cp-definitions}. Varying $\eta$ can still change
the relative magnitudes and strong phases of the amplitudes. The largest
absolute shift in $A_{CP}^{\rm dir}$ from its central value is
$8.20\times10^{-5}$ across the channels in Table~\ref{tab:ms-scs-cp}.
The largest central magnitudes of $A_{CP}^{\alpha}$ and $A_{CP}^{P_L}$
are $3.53\times10^{-3}$ and $6.27\times10^{-3}$, respectively, both
in $\Xi_{bc}^0\to\Sigma_b^+\rho^-$. The largest central magnitudes
of $A_{CP}^{\beta}$ and $A_{CP}^{\gamma}$ are $6.62\times10^{-3}$
and $3.13\times10^{-3}$, respectively, both in
$\Omega_{bc}^0\to\Sigma_b^+K^{*-}$.

\begingroup
\begin{table}[!t]
\centering
\caption{$CP$ observables for SCS modes, in units of $10^{-4}$, with
the inputs and cutoff variations of Sec.~\ref{sec:inputs}. Double
rules separate the three parent species. The three modes
$\Xi_{bc}^+\to\Sigma_b^+\phi$, $\Xi_{bc}^0\to\Lambda_b^0\phi$
and $\Xi_{bc}^0\to\Sigma_b^0\phi$ have one weak phase and are
omitted.}
\label{tab:ms-scs-cp}
\normalsize\setlength{\tabcolsep}{5pt}\renewcommand{\arraystretch}{1.060}
\begin{tabular}{@{}lrrrrr@{}}
\toprule
Decay mode & $A_{CP}^{\rm dir}\,[10^{-4}]$ & $A_{CP}^{\alpha}\,[10^{-4}]$ & $A_{CP}^{\beta}\,[10^{-4}]$ & $A_{CP}^{\gamma}\,[10^{-4}]$ & $A_{CP}^{P_L}\,[10^{-4}]$ \\
\midrule
$\Xi_{bc}^+\to \Lambda_b^0\,\rho^+$ & $0.64^{+0.01}_{-0.10}$ & $-0.08^{+0.27}_{-0.14}$ & $1.17^{+0.41}_{-0.37}$ & $0.69^{+0.19}_{-0.47}$ & $0.73^{+0.26}_{-0.23}$ \\
$\phantom{\Xi_{bc}^+}\to \Xi_b^0\,K^{*+}$ & $-2.63^{+0.68}_{-0.65}$ & $0.16^{+0.01}_{-0.01}$ & $-0.07^{+0.02}_{-0.03}$ & $-0.76^{+0.07}_{-0.01}$ & $0.08^{+0.02}_{-0.04}$ \\
$\phantom{\Xi_{bc}^+}\to \Sigma_b^+\,\rho^0$ & $-8.86^{+0.22}_{-0.20}$ & $0.08^{+0.03}_{-0.02}$ & $-5.33^{+0.38}_{-0.53}$ & $0.12^{+0.18}_{-0.17}$ & $-1.78^{+0.17}_{-0.20}$ \\
$\phantom{\Xi_{bc}^+}\to \Sigma_b^+\,\omega$ & $-0.13^{+0.03}_{-0.07}$ & $-0.73^{+0.10}_{-0.08}$ & $-9.15^{+0.14}_{-0.01}$ & $1.59^{+0.08}_{-0.06}$ & $5.09^{+0.07}_{-0.13}$ \\
$\phantom{\Xi_{bc}^+}\to \Sigma_b^0\,\rho^+$ & $1.83^{+0.52}_{-0.54}$ & $-0.35^{+0.16}_{-0.25}$ & $-0.63^{+0.20}_{-0.22}$ & $1.32^{+0.75}_{-0.53}$ & $-0.60^{+0.23}_{-0.32}$ \\
$\phantom{\Xi_{bc}^+}\to \Xi_b^{\prime0}\,K^{*+}$ & $-2.08^{+0.62}_{-0.67}$ & $-0.72^{+0.21}_{-0.21}$ & $-0.30^{+0.08}_{-0.08}$ & $-0.19^{+0.05}_{-0.06}$ & $-0.54^{+0.15}_{-0.16}$ \\
\midrule[0.400pt]
\midrule[0.400pt]
$\Xi_{bc}^0\to \Lambda_b^0\,\rho^0$ & $-5.09^{+0.04}_{-0.01}$ & $1.17^{+0.03}_{-0.03}$ & $26.41^{+0.58}_{-0.58}$ & $0.07^{+0.19}_{-0.16}$ & $-3.47^{+0.30}_{-0.24}$ \\
$\phantom{\Xi_{bc}^0}\to \Lambda_b^0\,\omega$ & $-3.81^{+0.18}_{-0.15}$ & $-0.63^{+0.08}_{-0.04}$ & $2.51^{+0.62}_{-1.15}$ & $8.93^{+0.20}_{-0.38}$ & $7.76^{+1.73}_{-1.46}$ \\
$\phantom{\Xi_{bc}^0}\to \Xi_b^0\,K^{*0}$ & $-2.17^{+0.14}_{-0.13}$ & $4.67^{+0.02}_{-0.30}$ & $-1.03^{+0.02}_{-0.01}$ & $1.50^{+0.20}_{-0.15}$ & $-8.13^{+0.37}_{-0.61}$ \\
$\phantom{\Xi_{bc}^0}\to \Xi_b^-\,K^{*+}$ & $-2.73^{+0.78}_{-0.82}$ & $0.18^{+0.01}_{-0.02}$ & $-0.75^{+0.21}_{-0.22}$ & $-2.49^{+0.70}_{-0.72}$ & $-0.38^{+0.12}_{-0.13}$ \\
$\phantom{\Xi_{bc}^0}\to \Sigma_b^+\,\rho^-$ & $-3.82^{+0.50}_{-0.23}$ & $-35.27^{+8.57}_{-45.63}$ & $-52.98^{+4.15}_{-2.59}$ & $22.24^{+2.61}_{-3.01}$ & $62.70^{+262.09}_{-307.68}$ \\
$\phantom{\Xi_{bc}^0}\to \Sigma_b^0\,\rho^0$ & $-4.20^{+0.09}_{-0.06}$ & $0.06^{+0.01}_{-0.01}$ & $-7.41^{+0.92}_{-1.03}$ & $1.00^{+0.01}_{-0.03}$ & $-0.85^{+0.10}_{-0.10}$ \\
$\phantom{\Xi_{bc}^0}\to \Sigma_b^0\,\omega$ & $0.62^{+0.01}_{-0.04}$ & $-1.70^{+0.20}_{-0.15}$ & $-3.74^{+0.23}_{-0.24}$ & $4.95^{+0.02}_{-0.08}$ & $5.52^{+0.41}_{-0.51}$ \\
$\phantom{\Xi_{bc}^0}\to \Sigma_b^-\,\rho^+$ & $1.26^{+0.07}_{-0.23}$ & $-0.63^{+0.27}_{-0.34}$ & $-0.49^{+0.16}_{-0.17}$ & $0.43^{+0.05}_{-0.09}$ & $-0.58^{+0.22}_{-0.26}$ \\
$\phantom{\Xi_{bc}^0}\to \Xi_b^{\prime0}\,K^{*0}$ & $-0.78^{+0.06}_{-0.05}$ & $3.97^{+1.12}_{-0.66}$ & $7.12^{+0.34}_{-0.31}$ & $-0.68^{+0.06}_{-0.05}$ & $5.79^{+0.82}_{-0.57}$ \\
$\phantom{\Xi_{bc}^0}\to \Xi_b^{\prime-}\,K^{*+}$ & $-2.75^{+0.77}_{-0.79}$ & $-0.52^{+0.16}_{-0.17}$ & $-0.22^{+0.08}_{-0.10}$ & $-0.23^{+0.06}_{-0.06}$ & $-0.39^{+0.13}_{-0.14}$ \\
\midrule[0.400pt]
\midrule[0.400pt]
$\Omega_{bc}^0\to \Lambda_b^0\,\bar K^{*0}$ & $-2.45^{+0.18}_{-0.20}$ & $2.67^{+0.11}_{-0.07}$ & $-2.89^{+9.16}_{-2.64}$ & $-21.69^{+1.46}_{-1.05}$ & $0.33^{+0.02}_{-0.01}$ \\
$\phantom{\Omega_{bc}^0}\to \Xi_b^0\,\rho^0$ & $-9.20^{+0.51}_{-0.49}$ & $0.16^{+0.05}_{-0.04}$ & $-1.84^{+0.19}_{-0.18}$ & $1.10^{+0.33}_{-0.35}$ & $-0.49^{+0.04}_{-0.04}$ \\
$\phantom{\Omega_{bc}^0}\to \Xi_b^0\,\omega$ & $0.60^{+0.03}_{-0.04}$ & $0.78^{+0.10}_{-0.08}$ & $-46.22^{+0.02}_{-5.21}$ & $0.08^{+0.16}_{-0.18}$ & $5.23^{+0.11}_{-0.24}$ \\
$\phantom{\Omega_{bc}^0}\to \Xi_b^0\,\phi$ & $0.31^{+0.01}_{-0.01}$ & $0.51^{+0.01}_{-0.01}$ & $5.64^{+3.02}_{-1.31}$ & $-0.15^{+0.09}_{-0.08}$ & $-1.46^{+0.23}_{-0.28}$ \\
$\phantom{\Omega_{bc}^0}\to \Xi_b^-\,\rho^+$ & $-0.61^{+0.42}_{-0.68}$ & $0.10^{+0.37}_{-0.19}$ & $0.78^{+0.12}_{-0.23}$ & $-0.81^{+1.10}_{-2.43}$ & $0.44^{+0.01}_{-0.33}$ \\
$\phantom{\Omega_{bc}^0}\to \Sigma_b^+\,K^{*-}$ & $-2.25^{+0.16}_{-0.18}$ & $23.85^{+0.64}_{-1.33}$ & $66.18^{+11.44}_{-4.66}$ & $31.30^{+8.84}_{-7.18}$ & $26.01^{+1.05}_{-1.37}$ \\
$\phantom{\Omega_{bc}^0}\to \Sigma_b^0\,\bar K^{*0}$ & $0.99^{+0.02}_{-0.01}$ & $1.58^{+0.13}_{-0.11}$ & $-5.17^{+0.09}_{-0.15}$ & $6.01^{+0.25}_{-0.27}$ & $-0.54^{+0.10}_{-0.12}$ \\
$\phantom{\Omega_{bc}^0}\to \Xi_b^{\prime0}\,\rho^0$ & $-11.34^{+0.26}_{-0.27}$ & $-1.37^{+0.23}_{-0.21}$ & $0.50^{+0.13}_{-0.17}$ & $-0.11^{+0.28}_{-0.26}$ & $-0.51^{+0.14}_{-0.16}$ \\
$\phantom{\Omega_{bc}^0}\to \Xi_b^{\prime0}\,\omega$ & $-0.10^{+0.04}_{-0.05}$ & $-0.08^{+0.08}_{-0.07}$ & $-4.93^{+0.31}_{-0.34}$ & $0.55^{+0.01}_{-0.01}$ & $1.32^{+0.11}_{-0.12}$ \\
$\phantom{\Omega_{bc}^0}\to \Xi_b^{\prime0}\,\phi$ & $-0.23^{+0.01}_{-0.01}$ & $0.11^{+0.01}_{-0.01}$ & $6.21^{+7.36}_{-1.95}$ & $0.02^{+0.01}_{-0.01}$ & $-0.26^{+0.01}_{-0.01}$ \\
$\phantom{\Omega_{bc}^0}\to \Xi_b^{\prime-}\,\rho^+$ & $0.82^{+0.03}_{-0.40}$ & $-0.95^{+0.39}_{-0.51}$ & $-0.78^{+0.26}_{-0.26}$ & $0.92^{+0.29}_{-0.29}$ & $-0.91^{+0.34}_{-0.40}$ \\
$\phantom{\Omega_{bc}^0}\to \Omega_b^-\,K^{*+}$ & $-1.64^{+0.41}_{-0.39}$ & $-0.51^{+0.15}_{-0.14}$ & $-0.37^{+0.11}_{-0.11}$ & $-0.10^{+0.02}_{-0.02}$ & $-0.45^{+0.13}_{-0.13}$ \\
\bottomrule
\end{tabular}
\end{table}
\endgroup
\par

\subsection{Experimental prospects}
\label{sec:search-implications}

Among the $\mathcal B_{bc}\to\mathcal B_b V$ decays studied above, several modes have branching fractions at the percent level.
Some color-allowed modes, such as $\Xi_{bc}^{+}\to\Xi_b^0\rho^+$, have larger branching fractions but require $\pi^0$ through $\rho^+\to\pi^+\pi^0$ whose reconstruction efficiency is very low at LHCb.
Taking into account both the branching fractions and the feasibility of experimental reconstruction, we identify $\Xi_{bc}^{+}\to\Sigma_b^{+}\bar K^{*0}$ as a promising channel for the discovery of the $\Xi_{bc}^{+}$ baryon.
Final-state rescattering substantially enhances this color-suppressed CF decay, for which we predict a two-body branching fraction of about $1.05\%$.
The proposed decay chain
\[
  \Xi_{bc}^{+}\to\Sigma_b^{+}\bar K^{*0}
  \to(\Lambda_b^0\pi^+)(K^-\pi^+)
\]
can be fully reconstructed with charged tracks with $\Lambda_b^0\to \Lambda_c^+\pi^-(\pi^+\pi^-)$ and $\Lambda_c^+\to pK^-\pi^+$, which are all easily detected by LHCb.
The expected signal yield of 
$\Xi_{bc}^{+}\to\Lambda_b^0 K^-\pi^+\pi^+$ 
can be estimated by taking 
$\Xi_{cc}^{++}\to\Lambda_c^+ K^-\pi^+\pi^+$ 
as a reference channel. 
Both decays proceed through the CF transition $c\to su\bar d$,
with the other heavy quark acting as a spectator.
This analogy motivates our assumption that the two four-body decays
have comparable branching fractions.

Within the framework of nonrelativistic QCD, the production cross 
sections of $\Xi_{cc}$ and $\Xi_{bc}$ at the LHC are predicted to be 
$86.45$~nb and $34.87$~nb, respectively, at $\sqrt{s}=14$~TeV 
with $p_T>4$~GeV and $|y|<1.5$~\cite{Zhang:2011hi}. 
Interestingly, despite the substantially smaller production cross 
section of bottom quarks compared with charm quarks, the production 
rate of $\Xi_{bc}$ is approximately $40\%$ of that of $\Xi_{cc}$. 
This relatively large production rate can be attributed in part 
to the larger wave function at the origin of the $(bc)$ diquark 
and the additional spin and color configurations allowed for the 
$(bc)$ system, which are forbidden for the $(cc)$ system by the 
Pauli exclusion principle. 
We adopt this production ratio as a rough estimate for the LHCb 
kinematic region.

For the two $\Lambda_b^0$ decay modes studied by LHCb~\cite{LHCb:2011poy}, the PDG~\cite{ParticleDataGroup:2026mpi} gives branching fractions for
$\Lambda_b^0\to\Lambda_c^+\pi^-$ and 
$\Lambda_b^0\to\Lambda_c^+\pi^-\pi^+\pi^-$ of
$(4.9\pm0.4)\times10^{-3}$ and $(7.6\pm1.1)\times10^{-3}$, 
respectively. 
Extrapolating from the measured signal yield reported by 
LHCb~\cite{LHCb:2026pxn}, we assume a total yield of approximately 
$3\times10^4$ reconstructed 
$\Xi_{cc}^{++}\to\Lambda_c^+ K^-\pi^+\pi^+$ events 
in the combined LHCb Run~1, 2 and 3 datasets. 
Taking the two four-body branching fractions to be equal and neglecting
differences in reconstruction and selection efficiencies, we obtain
about 150 signal events of $\Xi_{bc}^{+}\to\Lambda_b^0 K^-\pi^+\pi^+$
when the two $\Lambda_b^0$ decay modes are combined.
The additional charged tracks and the longer decay chain are likely
to reduce the efficiency. Allowing for these losses, we estimate
that several tens of signal events could be reconstructed.

\section{Conclusions}\label{sec:conclusion}
We have systematically studied FSIs in $\mathcal B_{bc}\to\mathcal B_b V$ decays by evaluating the full hadronic triangle loop integrals, including both dispersive and absorptive contributions.
Color-allowed external $W$ emission gives the largest branching fractions.
LD rescattering dominates the color-suppressed decays and can generate sizable branching fractions even when the direct factorized amplitude vanishes.
The isospin amplitude relations hold to good accuracy, while the size of $U$-spin breaking varies considerably among channels.
With only tree operators in the weak Hamiltonian, the predicted direct $CP$ asymmetries reach the per mille level.

Among the color-suppressed modes, $\Xi_{bc}^+\to\Sigma_b^+\bar K^{*0}$ has the largest two-body branching fraction, about $1.05\%$.
This enhancement is driven primarily by LD rescattering of intermediate states produced in color-allowed decays.
The longitudinal polarization fraction of the $\bar K^{*0}$ is much less sensitive to the cutoff parameter than the branching fraction.
The $K^-$ helicity-angle distribution provides a test of the predicted dominance of transverse polarization.

Selecting an all-charged $\Lambda_b^0$ decay mode allows the entire chain to be reconstructed from charged tracks, while the two resonance mass constraints help suppress combinatorial background.
To estimate the yield of $\Xi_{bc}^+\to\Lambda_b^0K^-\pi^+\pi^+$, we use the measured yield of $\Xi_{cc}^{++}\to\Lambda_c^+K^-\pi^+\pi^+$ as a reference and assume comparable four-body branching fractions.
The additional charged tracks and the longer decay chain are likely to reduce the reconstruction and selection efficiencies.
We estimate that several tens of signal events could be reconstructed in the combined LHCb Run~1--3 data.
We recommend that LHCb search for the $\Xi_{bc}^+$ in this four-body final state, focusing on the $\Sigma_b^+\bar K^{*0}$ channel.

\section*{Acknowledgments}

This work is supported by the National Natural Science Foundation of China under grants (No. 12647175, No. 12075126, No. 12505114, No. 12335003, No. 12247101, No. 12275277, No. 12435004), the Postdoctoral Fellowship Program of CPSF (No. 2026M803011), the Fundamental Research Funds for the Central Universities (No. lzujbky-2025-jdzx07), the Natural Science Foundation of Gansu Province (No. 25JRRA799), the `111 Center' (No. B20063) and the National Key Research and Development Program of China (2023YFA1606000).

\appendix
\section{Strong Lagrangians and vertex conventions}
\label{app:lagrangians}
\begingroup
\interdisplaylinepenalty=10000

We obtain the bottom-baryon flavor tensors from the singly charmed
phase convention by replacing $c$ with $b$. The antitriplet and
spin-$1/2$ and spin-$3/2$ sextets are
\begin{align}
\mathcal B_{\bar3}\!\left(J^P=\frac{1}{2}^+\right)&=
\begin{pmatrix}
0&\Lambda_b^0&\Xi_b^0\\
-\Lambda_b^0&0&\Xi_b^-\\
-\Xi_b^0&-\Xi_b^-&0
\end{pmatrix},\label{eq:B3-matrix}\displaybreak[0]\\[1ex]
\mathcal B_6\!\left(J^P=\frac{1}{2}^+\right)&=
\begin{pmatrix}
\Sigma_b^+&\Sigma_b^0/\sqrt2&\Xi_b^{\prime0}/\sqrt2\\
\Sigma_b^0/\sqrt2&\Sigma_b^-&\Xi_b^{\prime-}/\sqrt2\\
\Xi_b^{\prime0}/\sqrt2&\Xi_b^{\prime-}/\sqrt2&\Omega_b^-
\end{pmatrix},\label{eq:B6-matrix}\displaybreak[0]\\[1ex]
\mathcal B_6^*\!\left(J^P=\frac{3}{2}^+\right)&=
\begin{pmatrix}
\Sigma_b^{*+}&\Sigma_b^{*0}/\sqrt2&\Xi_b^{\prime *0}/\sqrt2\\
\Sigma_b^{*0}/\sqrt2&\Sigma_b^{*-}&\Xi_b^{\prime *-}/\sqrt2\\
\Xi_b^{\prime *0}/\sqrt2&\Xi_b^{\prime *-}/\sqrt2&\Omega_b^{*-}
\end{pmatrix}.
\label{eq:B6star-matrix}
\end{align}
The light pseudoscalar and vector nonets are
\begin{align}
P={}&
\begin{pmatrix}
\frac{\pi^0+\eta_q}{\sqrt2}
 &\pi^+&K^+\\
\pi^-&\frac{-\pi^0+\eta_q}{\sqrt2}
 &K^0\\
K^-&\bar K^0&\eta_s
\end{pmatrix},&\qquad V_\mu={}&
\begin{pmatrix}
\frac{\rho^0+\omega}{\sqrt2}&\rho^+&K^{*+}\\
\rho^-&\frac{-\rho^0+\omega}{\sqrt2}&K^{*0}\\
K^{*-}&\bar K^{*0}&\phi
\end{pmatrix}_{\!\mu}.
\label{eq:meson-matrices}
\end{align}

The brackets $\langle\cdots\rangle$ denote a flavor trace.
We use ideal $\omega$--$\phi$ mixing and the quark-flavor pseudoscalar
fields $\eta_q=(u\bar u+d\bar d)/\sqrt2$, $\eta_s=s\bar s$,
with the diagonal masses specified in Sec.~\ref{sec:inputs}.
The meson interactions are
\begin{align}
 \mathcal L_{VPP}&=\frac{\ii G_{VPP}}{2}\langle V^\mu[P,\partial_\mu P]\rangle,\notag\\
 \mathcal L_{VVP}&=\frac{G_{VVP}}{2\sqrt{m_{V_1}m_{V_2}}}
 \epsilon_{\mu\nu\alpha\beta}
 \langle\partial^\mu V_1^\nu\partial^\alpha P V_2^\beta\rangle,\notag\\
 \mathcal L_{VVV}&=-\frac{\ii G_{VVV}}{2\sqrt2}
 \langle(\partial_\mu V_\nu-\partial_\nu V_\mu)[V^\mu,V^\nu]\rangle .
 \label{eq:lag-meson}
\end{align}

For spin-$1/2$ baryons, the component interactions are
\begin{align}
 \mathcal L_{P\mathcal B_i\mathcal B_j}&=G_{P\mathcal B_i\mathcal B_j}\overline{\mathcal B}_j\ii\gamma_5P\mathcal B_i+\hc,\notag\\
 \mathcal L_{V\mathcal B_i\mathcal B_j}&=\overline{\mathcal B}_j\left[G^{(1)}_{V\mathcal B_i\mathcal B_j}\gamma_\mu V^\mu
 +\frac{G^{(2)}_{V\mathcal B_i\mathcal B_j}}{m_i+m_j}\sigma_{\mu\nu}\partial^\mu V^\nu\right]\mathcal B_i+\hc ,
 \label{eq:lag-baryon12}
\end{align}
where $i,j\in\{\bar3,6\}$. The physical vertex couplings are
$G_{M\mathcal B_i\mathcal B_j}=C_{M\mathcal B_i\mathcal B_j}G_{\rm class}$
and $G^{(1,2)}_{V\mathcal B_i\mathcal B_j}
=C_{V\mathcal B_i\mathcal B_j}G^{(1,2)}_{\rm class}$.
The coefficients follow from the displayed flavor tensors and the
single-trace contractions $\langle\overline{\mathcal B}_jM\mathcal B_i\rangle$;
each vertex contains its flavor coefficient once, with the reverse
orientation fixed by Hermitian conjugation.
No independent singlet double-trace term is included.

The spin-$3/2$ component interactions used in the triangle amplitudes are
\begin{align}
 \mathcal L_{P\mathcal B_6^*\mathcal B_{\bar3}}
 &=-G_{P\mathcal B_6^*\mathcal B_{\bar3}}
 [\overline{\mathcal B}_{\bar3}(\partial^\mu P)\mathcal B^*_{6\mu}+\hc],\notag\\
 \mathcal L_{P\mathcal B_6^*\mathcal B_6}
 &=+G_{P\mathcal B_6^*\mathcal B_6}
 [\overline{\mathcal B}_6(\partial^\mu P)\mathcal B^*_{6\mu}+\hc],\notag\\
 \mathcal L_{V\mathcal B_6^*\mathcal B_{\bar3}}
 &=-G_{V\mathcal B_6^*\mathcal B_{\bar3}}\epsilon^{\alpha\beta\mu\nu}
 [\ii(\partial_\beta\overline{\mathcal B}_{\bar3})
 (\partial_\alpha V_\nu)\mathcal B^*_{6\mu}+\hc],\notag\\
 \mathcal L_{V\mathcal B_6^*\mathcal B_6}
 &=-\ii G_{V\mathcal B_6^*\mathcal B_6}
 [\overline{\mathcal B}_6\gamma_\alpha\gamma_5V^{\alpha\beta}
 \mathcal B^*_{6\beta}-\hc],
 \label{eq:lag-star}
\end{align}
where $V^{\alpha\beta}=\partial^\alpha V^\beta-\partial^\beta V^\alpha$.
These Hermitian combinations fix the incoming and outgoing vertex
factors used in Sec.~\ref{sec:rescattering}.
The mass factor in $G_{V\mathcal B_6^*\mathcal B_{\bar3}}$ is
\begin{equation}
 M_{\langle AB\rangle}=\frac{2m_Am_B}{m_A+m_B}.
 \label{eq:lag-star-reduced}
\end{equation}
where $\mathcal B_6$ is the spin-$1/2$ partner of the spin-$3/2$
baryon at that vertex. This coupling has units GeV$^{-2}$;
the other spin-$3/2$ couplings have units GeV$^{-1}$.
The coupling values and their sources are specified in
Sec.~\ref{sec:inputs} and Table~\ref{tab:strong-inputs}.
\endgroup

\par
\begingroup
\section{Complete decay amplitudes}
\label{app:channels}
The decay amplitudes are grouped by parent baryon and Cabibbo class. In the numerical notation,
$\Mcal(M_1,\mathcal B_2;X)$ identifies the weakly produced meson, baryon and
exchanged particle. A slash between particle labels denotes a sum over the allowed
particle assignments, each with its own mass.
Each term uses its own weak coefficients, physical masses and oriented
strong couplings, with the squared-monopole factor of
Eq.~\eqref{eq:off-shell-ff} evaluated at its exchanged-particle mass
using the common $\eta$. The symbols $\mathcal T_{\rm SD}$ and $\mathcal C_{\rm SD}$ denote
factorizable contributions, including the flavor weights of their
specified transitions. The topology columns in the main-text rate tables instead classify
quark flow. Channels without either symbol have no direct factorized
term in this decomposition.
\fontsize{7}{8.500}\selectfont
\subsection{\texorpdfstring{$\Xi_{bc}^+$}{XiBcP}}
\begin{itemize}
    \item CF decays:
\end{itemize}
\begin{align}
\mathcal{A}\!\left(\Xi_{bc}^+\to \Xi_b^0\,\rho^+\right) &= \mathcal{T}_{\mathrm{SD}}\!\left(\Xi_{bc}^+\to \Xi_b^0\,\rho^+\right) + \mathcal{M}\!\left(\pi^+,\Xi_b^0\,/\,\Xi_b^{\prime 0};\pi^0\right) + \mathcal{M}\!\left(\pi^+,\Xi_b^0\,/\,\Xi_b^{\prime 0};\omega\right) + \mathcal{M}\!\left(\pi^+,\Xi_b^0\,/\,\Xi_b^{\prime 0};\Xi_b^-\,/\,\Xi_b^{\prime -}\right) \notag \\
&\quad {}+{} \mathcal{M}\!\left(\pi^+,\Xi_b^0\,/\,\Xi_b^{\prime 0};\Xi_b^{\prime *-}\right) + \mathcal{M}\!\left(\rho^+,\Xi_b^0\,/\,\Xi_b^{\prime 0};\eta_q\right) + \mathcal{M}\!\left(\rho^+,\Xi_b^0\,/\,\Xi_b^{\prime 0};\rho^0\right) + \mathcal{M}\!\left(\rho^+,\Xi_b^0\,/\,\Xi_b^{\prime 0};\Xi_b^-\,/\,\Xi_b^{\prime -}\right) \notag \\
&\quad {}+{} \mathcal{M}\!\left(\rho^+,\Xi_b^0\,/\,\Xi_b^{\prime 0};\Xi_b^{\prime *-}\right),
\end{align}
\bigskip
\begin{align}
\mathcal{A}\!\left(\Xi_{bc}^+\to \Sigma_b^+\,\bar K^{*0}\right) &= \mathcal{C}_{\mathrm{SD}}\!\left(\Xi_{bc}^+\to \Sigma_b^+\,\bar K^{*0}\right) + \mathcal{M}\!\left(\pi^+,\Xi_b^0\,/\,\Xi_b^{\prime 0};K^-\right) + \mathcal{M}\!\left(\pi^+,\Xi_b^0\,/\,\Xi_b^{\prime 0};K^{*-}\right) + \mathcal{M}\!\left(\pi^+,\Xi_b^0\,/\,\Xi_b^{\prime 0};\Lambda_b^0\,/\,\Sigma_b^0\right) \notag \\
&\quad {}+{} \mathcal{M}\!\left(\pi^+,\Xi_b^0\,/\,\Xi_b^{\prime 0};\Sigma_b^{*0}\right) + \mathcal{M}\!\left(\rho^+,\Xi_b^0\,/\,\Xi_b^{\prime 0};K^-\right) + \mathcal{M}\!\left(\rho^+,\Xi_b^0\,/\,\Xi_b^{\prime 0};K^{*-}\right) + \mathcal{M}\!\left(\rho^+,\Xi_b^0\,/\,\Xi_b^{\prime 0};\Lambda_b^0\,/\,\Sigma_b^0\right) \notag \\
&\quad {}+{} \mathcal{M}\!\left(\rho^+,\Xi_b^0\,/\,\Xi_b^{\prime 0};\Sigma_b^{*0}\right),
\label{eq:channel-charged-signal}
\end{align}
\bigskip
\begin{align}
\mathcal{A}\!\left(\Xi_{bc}^+\to \Xi_b^{\prime 0}\,\rho^+\right) &= \mathcal{T}_{\mathrm{SD}}\!\left(\Xi_{bc}^+\to \Xi_b^{\prime 0}\,\rho^+\right) + \mathcal{M}\!\left(\pi^+,\Xi_b^0\,/\,\Xi_b^{\prime 0};\pi^0\right) + \mathcal{M}\!\left(\pi^+,\Xi_b^0\,/\,\Xi_b^{\prime 0};\omega\right) + \mathcal{M}\!\left(\pi^+,\Xi_b^0\,/\,\Xi_b^{\prime 0};\Xi_b^-\,/\,\Xi_b^{\prime -}\right) \notag \\
&\quad {}+{} \mathcal{M}\!\left(\pi^+,\Xi_b^0\,/\,\Xi_b^{\prime 0};\Xi_b^{\prime *-}\right) + \mathcal{M}\!\left(\rho^+,\Xi_b^0\,/\,\Xi_b^{\prime 0};\eta_q\right) + \mathcal{M}\!\left(\rho^+,\Xi_b^0\,/\,\Xi_b^{\prime 0};\rho^0\right) + \mathcal{M}\!\left(\rho^+,\Xi_b^0\,/\,\Xi_b^{\prime 0};\Xi_b^-\,/\,\Xi_b^{\prime -}\right) \notag \\
&\quad {}+{} \mathcal{M}\!\left(\rho^+,\Xi_b^0\,/\,\Xi_b^{\prime 0};\Xi_b^{\prime *-}\right),
\end{align}
\bigskip
\begin{itemize}
    \item SCS decays:
\end{itemize}
\begin{align}
\mathcal{A}\!\left(\Xi_{bc}^+\to \Lambda_b^0\,\rho^+\right) &= \mathcal{T}_{\mathrm{SD}}\!\left(\Xi_{bc}^+\to \Lambda_b^0\,\rho^+\right) + \mathcal{M}\!\left(\pi^+,\Sigma_b^0;\pi^0\right) + \mathcal{M}\!\left(K^+,\Xi_b^0\,/\,\Xi_b^{\prime 0};\bar K^0\right) + \mathcal{M}\!\left(\pi^+,\Lambda_b^0;\omega\right) \notag \\
&\quad {}+{} \mathcal{M}\!\left(K^+,\Xi_b^0\,/\,\Xi_b^{\prime 0};\bar K^{*0}\right) + \mathcal{M}\!\left(\pi^+,\Lambda_b^0\,/\,\Sigma_b^0;\Sigma_b^-\right) + \mathcal{M}\!\left(K^+,\Xi_b^0\,/\,\Xi_b^{\prime 0};\Xi_b^-\,/\,\Xi_b^{\prime -}\right) + \mathcal{M}\!\left(\pi^+,\Lambda_b^0\,/\,\Sigma_b^0;\Sigma_b^{*-}\right) \notag \\
&\quad {}+{} \mathcal{M}\!\left(K^+,\Xi_b^0\,/\,\Xi_b^{\prime 0};\Xi_b^{\prime *-}\right) + \mathcal{M}\!\left(\rho^+,\Lambda_b^0;\eta_q\right) + \mathcal{M}\!\left(K^{*+},\Xi_b^0\,/\,\Xi_b^{\prime 0};\bar K^0\right) + \mathcal{M}\!\left(\rho^+,\Sigma_b^0;\rho^0\right) \notag \\
&\quad {}+{} \mathcal{M}\!\left(K^{*+},\Xi_b^0\,/\,\Xi_b^{\prime 0};\bar K^{*0}\right) + \mathcal{M}\!\left(\rho^+,\Lambda_b^0\,/\,\Sigma_b^0;\Sigma_b^-\right) + \mathcal{M}\!\left(K^{*+},\Xi_b^0\,/\,\Xi_b^{\prime 0};\Xi_b^-\,/\,\Xi_b^{\prime -}\right) + \mathcal{M}\!\left(\rho^+,\Lambda_b^0\,/\,\Sigma_b^0;\Sigma_b^{*-}\right) \notag \\
&\quad {}+{} \mathcal{M}\!\left(K^{*+},\Xi_b^0\,/\,\Xi_b^{\prime 0};\Xi_b^{\prime *-}\right),
\end{align}
\bigskip
\begin{align}
\mathcal{A}\!\left(\Xi_{bc}^+\to \Xi_b^0\,K^{*+}\right) &= \mathcal{T}_{\mathrm{SD}}\!\left(\Xi_{bc}^+\to \Xi_b^0\,K^{*+}\right) + \mathcal{M}\!\left(\pi^+,\Lambda_b^0\,/\,\Sigma_b^0;K^0\right) + \mathcal{M}\!\left(K^+,\Xi_b^0\,/\,\Xi_b^{\prime 0};\eta_q\right) + \mathcal{M}\!\left(K^+,\Xi_b^0\,/\,\Xi_b^{\prime 0};\eta_s\right) \notag \\
&\quad {}+{} \mathcal{M}\!\left(K^+,\Xi_b^0\,/\,\Xi_b^{\prime 0};\pi^0\right) + \mathcal{M}\!\left(\pi^+,\Lambda_b^0\,/\,\Sigma_b^0;K^{*0}\right) + \mathcal{M}\!\left(K^+,\Xi_b^0\,/\,\Xi_b^{\prime 0};\omega\right) + \mathcal{M}\!\left(K^+,\Xi_b^0\,/\,\Xi_b^{\prime 0};\phi\right) \notag \\
&\quad {}+{} \mathcal{M}\!\left(K^+,\Xi_b^0\,/\,\Xi_b^{\prime 0};\rho^0\right) + \mathcal{M}\!\left(\pi^+,\Lambda_b^0\,/\,\Sigma_b^0;\Xi_b^-\,/\,\Xi_b^{\prime -}\right) + \mathcal{M}\!\left(K^+,\Xi_b^0\,/\,\Xi_b^{\prime 0};\Omega_b^-\right) + \mathcal{M}\!\left(\pi^+,\Lambda_b^0\,/\,\Sigma_b^0;\Xi_b^{\prime *-}\right) \notag \\
&\quad {}+{} \mathcal{M}\!\left(K^+,\Xi_b^0\,/\,\Xi_b^{\prime 0};\Omega_b^{*-}\right) + \mathcal{M}\!\left(\rho^+,\Lambda_b^0\,/\,\Sigma_b^0;K^0\right) + \mathcal{M}\!\left(K^{*+},\Xi_b^0\,/\,\Xi_b^{\prime 0};\eta_q\right) + \mathcal{M}\!\left(K^{*+},\Xi_b^0\,/\,\Xi_b^{\prime 0};\eta_s\right) \notag \\
&\quad {}+{} \mathcal{M}\!\left(K^{*+},\Xi_b^0\,/\,\Xi_b^{\prime 0};\pi^0\right) + \mathcal{M}\!\left(\rho^+,\Lambda_b^0\,/\,\Sigma_b^0;K^{*0}\right) + \mathcal{M}\!\left(K^{*+},\Xi_b^0\,/\,\Xi_b^{\prime 0};\omega\right) + \mathcal{M}\!\left(K^{*+},\Xi_b^0\,/\,\Xi_b^{\prime 0};\phi\right) \notag \\
&\quad {}+{} \mathcal{M}\!\left(K^{*+},\Xi_b^0\,/\,\Xi_b^{\prime 0};\rho^0\right) + \mathcal{M}\!\left(\rho^+,\Lambda_b^0\,/\,\Sigma_b^0;\Xi_b^-\,/\,\Xi_b^{\prime -}\right) + \mathcal{M}\!\left(K^{*+},\Xi_b^0\,/\,\Xi_b^{\prime 0};\Omega_b^-\right) + \mathcal{M}\!\left(\rho^+,\Lambda_b^0\,/\,\Sigma_b^0;\Xi_b^{\prime *-}\right) \notag \\
&\quad {}+{} \mathcal{M}\!\left(K^{*+},\Xi_b^0\,/\,\Xi_b^{\prime 0};\Omega_b^{*-}\right),
\end{align}
\bigskip
\begin{align}
\mathcal{A}\!\left(\Xi_{bc}^+\to \Sigma_b^+\,\rho^0\right) &= \mathcal{C}_{\mathrm{SD}}\!\left(\Xi_{bc}^+\to \Sigma_b^+\,\rho^0\right) + \mathcal{M}\!\left(\pi^+,\Lambda_b^0\,/\,\Sigma_b^0;\pi^-\right) + \mathcal{M}\!\left(K^+,\Xi_b^0\,/\,\Xi_b^{\prime 0};K^-\right) + \mathcal{M}\!\left(K^+,\Xi_b^0\,/\,\Xi_b^{\prime 0};K^{*-}\right) \notag \\
&\quad {}+{} \mathcal{M}\!\left(\pi^+,\Lambda_b^0\,/\,\Sigma_b^0;\Lambda_b^0\,/\,\Sigma_b^0\right) + \mathcal{M}\!\left(K^+,\Xi_b^0\,/\,\Xi_b^{\prime 0};\Xi_b^0\,/\,\Xi_b^{\prime 0}\right) + \mathcal{M}\!\left(\pi^+,\Lambda_b^0;\Sigma_b^{*0}\right) + \mathcal{M}\!\left(K^+,\Xi_b^0\,/\,\Xi_b^{\prime 0};\Xi_b^{\prime *0}\right) \notag \\
&\quad {}+{} \mathcal{M}\!\left(K^{*+},\Xi_b^0\,/\,\Xi_b^{\prime 0};K^-\right) + \mathcal{M}\!\left(\rho^+,\Lambda_b^0\,/\,\Sigma_b^0;\rho^-\right) + \mathcal{M}\!\left(K^{*+},\Xi_b^0\,/\,\Xi_b^{\prime 0};K^{*-}\right) + \mathcal{M}\!\left(\rho^+,\Lambda_b^0\,/\,\Sigma_b^0;\Lambda_b^0\,/\,\Sigma_b^0\right) \notag \\
&\quad {}+{} \mathcal{M}\!\left(K^{*+},\Xi_b^0\,/\,\Xi_b^{\prime 0};\Xi_b^0\,/\,\Xi_b^{\prime 0}\right) + \mathcal{M}\!\left(\rho^+,\Lambda_b^0;\Sigma_b^{*0}\right) + \mathcal{M}\!\left(K^{*+},\Xi_b^0\,/\,\Xi_b^{\prime 0};\Xi_b^{\prime *0}\right),
\end{align}
\bigskip
\begin{align}
\mathcal{A}\!\left(\Xi_{bc}^+\to \Sigma_b^+\,\omega\right) &= \mathcal{C}_{\mathrm{SD}}\!\left(\Xi_{bc}^+\to \Sigma_b^+\,\omega\right) + \mathcal{M}\!\left(K^+,\Xi_b^0\,/\,\Xi_b^{\prime 0};K^-\right) + \mathcal{M}\!\left(\pi^+,\Lambda_b^0\,/\,\Sigma_b^0;\rho^-\right) + \mathcal{M}\!\left(K^+,\Xi_b^0\,/\,\Xi_b^{\prime 0};K^{*-}\right) \notag \\
&\quad {}+{} \mathcal{M}\!\left(\pi^+,\Lambda_b^0\,/\,\Sigma_b^0;\Lambda_b^0\,/\,\Sigma_b^0\right) + \mathcal{M}\!\left(K^+,\Xi_b^0\,/\,\Xi_b^{\prime 0};\Xi_b^0\,/\,\Xi_b^{\prime 0}\right) + \mathcal{M}\!\left(\pi^+,\Sigma_b^0;\Sigma_b^{*0}\right) + \mathcal{M}\!\left(K^+,\Xi_b^0\,/\,\Xi_b^{\prime 0};\Xi_b^{\prime *0}\right) \notag \\
&\quad {}+{} \mathcal{M}\!\left(\rho^+,\Lambda_b^0\,/\,\Sigma_b^0;\pi^-\right) + \mathcal{M}\!\left(K^{*+},\Xi_b^0\,/\,\Xi_b^{\prime 0};K^-\right) + \mathcal{M}\!\left(K^{*+},\Xi_b^0\,/\,\Xi_b^{\prime 0};K^{*-}\right) + \mathcal{M}\!\left(\rho^+,\Lambda_b^0\,/\,\Sigma_b^0;\Lambda_b^0\,/\,\Sigma_b^0\right) \notag \\
&\quad {}+{} \mathcal{M}\!\left(K^{*+},\Xi_b^0\,/\,\Xi_b^{\prime 0};\Xi_b^0\,/\,\Xi_b^{\prime 0}\right) + \mathcal{M}\!\left(\rho^+,\Sigma_b^0;\Sigma_b^{*0}\right) + \mathcal{M}\!\left(K^{*+},\Xi_b^0\,/\,\Xi_b^{\prime 0};\Xi_b^{\prime *0}\right),
\end{align}
\bigskip
\begin{align}
\mathcal{A}\!\left(\Xi_{bc}^+\to \Sigma_b^+\,\phi\right) &= \mathcal{C}_{\mathrm{SD}}\!\left(\Xi_{bc}^+\to \Sigma_b^+\,\phi\right) + \mathcal{M}\!\left(K^+,\Xi_b^0\,/\,\Xi_b^{\prime 0};K^-\right) + \mathcal{M}\!\left(K^+,\Xi_b^0\,/\,\Xi_b^{\prime 0};K^{*-}\right) + \mathcal{M}\!\left(K^+,\Xi_b^0\,/\,\Xi_b^{\prime 0};\Xi_b^0\,/\,\Xi_b^{\prime 0}\right) \notag \\
&\quad {}+{} \mathcal{M}\!\left(K^+,\Xi_b^0\,/\,\Xi_b^{\prime 0};\Xi_b^{\prime *0}\right) + \mathcal{M}\!\left(K^{*+},\Xi_b^0\,/\,\Xi_b^{\prime 0};K^-\right) + \mathcal{M}\!\left(K^{*+},\Xi_b^0\,/\,\Xi_b^{\prime 0};K^{*-}\right) + \mathcal{M}\!\left(K^{*+},\Xi_b^0\,/\,\Xi_b^{\prime 0};\Xi_b^0\,/\,\Xi_b^{\prime 0}\right) \notag \\
&\quad {}+{} \mathcal{M}\!\left(K^{*+},\Xi_b^0\,/\,\Xi_b^{\prime 0};\Xi_b^{\prime *0}\right),
\end{align}
\bigskip
\begin{align}
\mathcal{A}\!\left(\Xi_{bc}^+\to \Sigma_b^0\,\rho^+\right) &= \mathcal{T}_{\mathrm{SD}}\!\left(\Xi_{bc}^+\to \Sigma_b^0\,\rho^+\right) + \mathcal{M}\!\left(\pi^+,\Lambda_b^0;\pi^0\right) + \mathcal{M}\!\left(K^+,\Xi_b^0\,/\,\Xi_b^{\prime 0};\bar K^0\right) + \mathcal{M}\!\left(\pi^+,\Sigma_b^0;\omega\right) \notag \\
&\quad {}+{} \mathcal{M}\!\left(K^+,\Xi_b^0\,/\,\Xi_b^{\prime 0};\bar K^{*0}\right) + \mathcal{M}\!\left(\pi^+,\Lambda_b^0\,/\,\Sigma_b^0;\Sigma_b^-\right) + \mathcal{M}\!\left(K^+,\Xi_b^0\,/\,\Xi_b^{\prime 0};\Xi_b^-\,/\,\Xi_b^{\prime -}\right) + \mathcal{M}\!\left(\pi^+,\Lambda_b^0\,/\,\Sigma_b^0;\Sigma_b^{*-}\right) \notag \\
&\quad {}+{} \mathcal{M}\!\left(K^+,\Xi_b^0\,/\,\Xi_b^{\prime 0};\Xi_b^{\prime *-}\right) + \mathcal{M}\!\left(\rho^+,\Sigma_b^0;\eta_q\right) + \mathcal{M}\!\left(K^{*+},\Xi_b^0\,/\,\Xi_b^{\prime 0};\bar K^0\right) + \mathcal{M}\!\left(\rho^+,\Lambda_b^0;\rho^0\right) \notag \\
&\quad {}+{} \mathcal{M}\!\left(K^{*+},\Xi_b^0\,/\,\Xi_b^{\prime 0};\bar K^{*0}\right) + \mathcal{M}\!\left(\rho^+,\Lambda_b^0\,/\,\Sigma_b^0;\Sigma_b^-\right) + \mathcal{M}\!\left(K^{*+},\Xi_b^0\,/\,\Xi_b^{\prime 0};\Xi_b^-\,/\,\Xi_b^{\prime -}\right) + \mathcal{M}\!\left(\rho^+,\Lambda_b^0\,/\,\Sigma_b^0;\Sigma_b^{*-}\right) \notag \\
&\quad {}+{} \mathcal{M}\!\left(K^{*+},\Xi_b^0\,/\,\Xi_b^{\prime 0};\Xi_b^{\prime *-}\right),
\end{align}
\bigskip
\begin{align}
\mathcal{A}\!\left(\Xi_{bc}^+\to \Xi_b^{\prime 0}\,K^{*+}\right) &= \mathcal{T}_{\mathrm{SD}}\!\left(\Xi_{bc}^+\to \Xi_b^{\prime 0}\,K^{*+}\right) + \mathcal{M}\!\left(\pi^+,\Lambda_b^0\,/\,\Sigma_b^0;K^0\right) + \mathcal{M}\!\left(K^+,\Xi_b^0\,/\,\Xi_b^{\prime 0};\eta_q\right) + \mathcal{M}\!\left(K^+,\Xi_b^0\,/\,\Xi_b^{\prime 0};\eta_s\right) \notag \\
&\quad {}+{} \mathcal{M}\!\left(K^+,\Xi_b^0\,/\,\Xi_b^{\prime 0};\pi^0\right) + \mathcal{M}\!\left(\pi^+,\Lambda_b^0\,/\,\Sigma_b^0;K^{*0}\right) + \mathcal{M}\!\left(K^+,\Xi_b^0\,/\,\Xi_b^{\prime 0};\omega\right) + \mathcal{M}\!\left(K^+,\Xi_b^0\,/\,\Xi_b^{\prime 0};\phi\right) \notag \\
&\quad {}+{} \mathcal{M}\!\left(K^+,\Xi_b^0\,/\,\Xi_b^{\prime 0};\rho^0\right) + \mathcal{M}\!\left(\pi^+,\Lambda_b^0\,/\,\Sigma_b^0;\Xi_b^-\,/\,\Xi_b^{\prime -}\right) + \mathcal{M}\!\left(K^+,\Xi_b^0\,/\,\Xi_b^{\prime 0};\Omega_b^-\right) + \mathcal{M}\!\left(\pi^+,\Lambda_b^0\,/\,\Sigma_b^0;\Xi_b^{\prime *-}\right) \notag \\
&\quad {}+{} \mathcal{M}\!\left(K^+,\Xi_b^0\,/\,\Xi_b^{\prime 0};\Omega_b^{*-}\right) + \mathcal{M}\!\left(\rho^+,\Lambda_b^0\,/\,\Sigma_b^0;K^0\right) + \mathcal{M}\!\left(K^{*+},\Xi_b^0\,/\,\Xi_b^{\prime 0};\eta_q\right) + \mathcal{M}\!\left(K^{*+},\Xi_b^0\,/\,\Xi_b^{\prime 0};\eta_s\right) \notag \\
&\quad {}+{} \mathcal{M}\!\left(K^{*+},\Xi_b^0\,/\,\Xi_b^{\prime 0};\pi^0\right) + \mathcal{M}\!\left(\rho^+,\Lambda_b^0\,/\,\Sigma_b^0;K^{*0}\right) + \mathcal{M}\!\left(K^{*+},\Xi_b^0\,/\,\Xi_b^{\prime 0};\omega\right) + \mathcal{M}\!\left(K^{*+},\Xi_b^0\,/\,\Xi_b^{\prime 0};\phi\right) \notag \\
&\quad {}+{} \mathcal{M}\!\left(K^{*+},\Xi_b^0\,/\,\Xi_b^{\prime 0};\rho^0\right) + \mathcal{M}\!\left(\rho^+,\Lambda_b^0\,/\,\Sigma_b^0;\Xi_b^-\,/\,\Xi_b^{\prime -}\right) + \mathcal{M}\!\left(K^{*+},\Xi_b^0\,/\,\Xi_b^{\prime 0};\Omega_b^-\right) + \mathcal{M}\!\left(\rho^+,\Lambda_b^0\,/\,\Sigma_b^0;\Xi_b^{\prime *-}\right) \notag \\
&\quad {}+{} \mathcal{M}\!\left(K^{*+},\Xi_b^0\,/\,\Xi_b^{\prime 0};\Omega_b^{*-}\right),
\end{align}
\bigskip
\begin{itemize}
    \item DCS decays:
\end{itemize}
\begin{align}
\mathcal{A}\!\left(\Xi_{bc}^+\to \Lambda_b^0\,K^{*+}\right) &= \mathcal{T}_{\mathrm{SD}}\!\left(\Xi_{bc}^+\to \Lambda_b^0\,K^{*+}\right) + \mathcal{M}\!\left(K^+,\Lambda_b^0;\eta_q\right) + \mathcal{M}\!\left(K^+,\Sigma_b^0;\pi^0\right) + \mathcal{M}\!\left(K^+,\Lambda_b^0;\omega\right) \notag \\
&\quad {}+{} \mathcal{M}\!\left(K^+,\Sigma_b^0;\rho^0\right) + \mathcal{M}\!\left(K^+,\Lambda_b^0\,/\,\Sigma_b^0;\Xi_b^-\,/\,\Xi_b^{\prime -}\right) + \mathcal{M}\!\left(K^+,\Lambda_b^0\,/\,\Sigma_b^0;\Xi_b^{\prime *-}\right) + \mathcal{M}\!\left(K^{*+},\Lambda_b^0;\eta_q\right) \notag \\
&\quad {}+{} \mathcal{M}\!\left(K^{*+},\Sigma_b^0;\pi^0\right) + \mathcal{M}\!\left(K^{*+},\Lambda_b^0;\omega\right) + \mathcal{M}\!\left(K^{*+},\Sigma_b^0;\rho^0\right) + \mathcal{M}\!\left(K^{*+},\Lambda_b^0\,/\,\Sigma_b^0;\Xi_b^-\,/\,\Xi_b^{\prime -}\right) \notag \\
&\quad {}+{} \mathcal{M}\!\left(K^{*+},\Lambda_b^0\,/\,\Sigma_b^0;\Xi_b^{\prime *-}\right),
\end{align}
\bigskip
\begin{align}
\mathcal{A}\!\left(\Xi_{bc}^+\to \Sigma_b^+\,K^{*0}\right) &= \mathcal{C}_{\mathrm{SD}}\!\left(\Xi_{bc}^+\to \Sigma_b^+\,K^{*0}\right) + \mathcal{M}\!\left(K^+,\Lambda_b^0\,/\,\Sigma_b^0;\pi^-\right) + \mathcal{M}\!\left(K^+,\Lambda_b^0\,/\,\Sigma_b^0;\rho^-\right) + \mathcal{M}\!\left(K^+,\Lambda_b^0\,/\,\Sigma_b^0;\Xi_b^0\,/\,\Xi_b^{\prime 0}\right) \notag \\
&\quad {}+{} \mathcal{M}\!\left(K^+,\Lambda_b^0\,/\,\Sigma_b^0;\Xi_b^{\prime *0}\right) + \mathcal{M}\!\left(K^{*+},\Lambda_b^0\,/\,\Sigma_b^0;\pi^-\right) + \mathcal{M}\!\left(K^{*+},\Lambda_b^0\,/\,\Sigma_b^0;\rho^-\right) + \mathcal{M}\!\left(K^{*+},\Lambda_b^0\,/\,\Sigma_b^0;\Xi_b^0\,/\,\Xi_b^{\prime 0}\right) \notag \\
&\quad {}+{} \mathcal{M}\!\left(K^{*+},\Lambda_b^0\,/\,\Sigma_b^0;\Xi_b^{\prime *0}\right),
\end{align}
\bigskip
\begin{align}
\mathcal{A}\!\left(\Xi_{bc}^+\to \Sigma_b^0\,K^{*+}\right) &= \mathcal{T}_{\mathrm{SD}}\!\left(\Xi_{bc}^+\to \Sigma_b^0\,K^{*+}\right) + \mathcal{M}\!\left(K^+,\Lambda_b^0;\pi^0\right) + \mathcal{M}\!\left(K^+,\Sigma_b^0;\eta_q\right) + \mathcal{M}\!\left(K^+,\Lambda_b^0;\rho^0\right) \notag \\
&\quad {}+{} \mathcal{M}\!\left(K^+,\Sigma_b^0;\omega\right) + \mathcal{M}\!\left(K^+,\Lambda_b^0\,/\,\Sigma_b^0;\Xi_b^-\,/\,\Xi_b^{\prime -}\right) + \mathcal{M}\!\left(K^+,\Lambda_b^0\,/\,\Sigma_b^0;\Xi_b^{\prime *-}\right) + \mathcal{M}\!\left(K^{*+},\Lambda_b^0;\pi^0\right) \notag \\
&\quad {}+{} \mathcal{M}\!\left(K^{*+},\Sigma_b^0;\eta_q\right) + \mathcal{M}\!\left(K^{*+},\Lambda_b^0;\rho^0\right) + \mathcal{M}\!\left(K^{*+},\Sigma_b^0;\omega\right) + \mathcal{M}\!\left(K^{*+},\Lambda_b^0\,/\,\Sigma_b^0;\Xi_b^-\,/\,\Xi_b^{\prime -}\right) \notag \\
&\quad {}+{} \mathcal{M}\!\left(K^{*+},\Lambda_b^0\,/\,\Sigma_b^0;\Xi_b^{\prime *-}\right),
\end{align}
\bigskip
\subsection{\texorpdfstring{$\Xi_{bc}^0$}{XiBc0}}
\begin{itemize}
    \item CF decays:
\end{itemize}
\begin{align}
\mathcal{A}\!\left(\Xi_{bc}^0\to \Lambda_b^0\,\bar K^{*0}\right) &= \mathcal{C}_{\mathrm{SD}}\!\left(\Xi_{bc}^0\to \Lambda_b^0\,\bar K^{*0}\right) + \mathcal{M}\!\left(\pi^+,\Xi_b^-\,/\,\Xi_b^{\prime -};K^-\right) + \mathcal{M}\!\left(\pi^+,\Xi_b^-\,/\,\Xi_b^{\prime -};K^{*-}\right) + \mathcal{M}\!\left(\pi^+,\Xi_b^-\,/\,\Xi_b^{\prime -};\Sigma_b^-\right) \notag \\
&\quad {}+{} \mathcal{M}\!\left(\pi^+,\Xi_b^-\,/\,\Xi_b^{\prime -};\Sigma_b^{*-}\right) + \mathcal{M}\!\left(\rho^+,\Xi_b^-\,/\,\Xi_b^{\prime -};K^-\right) + \mathcal{M}\!\left(\rho^+,\Xi_b^-\,/\,\Xi_b^{\prime -};K^{*-}\right) + \mathcal{M}\!\left(\rho^+,\Xi_b^-\,/\,\Xi_b^{\prime -};\Sigma_b^-\right) \notag \\
&\quad {}+{} \mathcal{M}\!\left(\rho^+,\Xi_b^-\,/\,\Xi_b^{\prime -};\Sigma_b^{*-}\right),
\label{eq:channel-neutral-signal}
\end{align}
\bigskip
\begin{align}
\mathcal{A}\!\left(\Xi_{bc}^0\to \Xi_b^0\,\rho^0\right) &= \mathcal{M}\!\left(\pi^+,\Xi_b^-\,/\,\Xi_b^{\prime -};\pi^-\right) + \mathcal{M}\!\left(\pi^+,\Xi_b^-\,/\,\Xi_b^{\prime -};\Xi_b^-\,/\,\Xi_b^{\prime -}\right) + \mathcal{M}\!\left(\pi^+,\Xi_b^-\,/\,\Xi_b^{\prime -};\Xi_b^{\prime *-}\right) + \mathcal{M}\!\left(\rho^+,\Xi_b^-\,/\,\Xi_b^{\prime -};\rho^-\right) \notag \\
&\quad {}+{} \mathcal{M}\!\left(\rho^+,\Xi_b^-\,/\,\Xi_b^{\prime -};\Xi_b^-\,/\,\Xi_b^{\prime -}\right) + \mathcal{M}\!\left(\rho^+,\Xi_b^-\,/\,\Xi_b^{\prime -};\Xi_b^{\prime *-}\right),
\end{align}
\bigskip
\begin{align}
\mathcal{A}\!\left(\Xi_{bc}^0\to \Xi_b^0\,\omega\right) &= \mathcal{M}\!\left(\pi^+,\Xi_b^-\,/\,\Xi_b^{\prime -};\rho^-\right) + \mathcal{M}\!\left(\pi^+,\Xi_b^-\,/\,\Xi_b^{\prime -};\Xi_b^-\,/\,\Xi_b^{\prime -}\right) + \mathcal{M}\!\left(\pi^+,\Xi_b^-\,/\,\Xi_b^{\prime -};\Xi_b^{\prime *-}\right) + \mathcal{M}\!\left(\rho^+,\Xi_b^-\,/\,\Xi_b^{\prime -};\pi^-\right) \notag \\
&\quad {}+{} \mathcal{M}\!\left(\rho^+,\Xi_b^-\,/\,\Xi_b^{\prime -};\Xi_b^-\,/\,\Xi_b^{\prime -}\right) + \mathcal{M}\!\left(\rho^+,\Xi_b^-\,/\,\Xi_b^{\prime -};\Xi_b^{\prime *-}\right),
\end{align}
\bigskip
\begin{align}
\mathcal{A}\!\left(\Xi_{bc}^0\to \Xi_b^0\,\phi\right) &= \mathcal{M}\!\left(\pi^+,\Xi_b^-\,/\,\Xi_b^{\prime -};\Xi_b^-\,/\,\Xi_b^{\prime -}\right) + \mathcal{M}\!\left(\pi^+,\Xi_b^-\,/\,\Xi_b^{\prime -};\Xi_b^{\prime *-}\right) + \mathcal{M}\!\left(\rho^+,\Xi_b^-\,/\,\Xi_b^{\prime -};\Xi_b^-\,/\,\Xi_b^{\prime -}\right) + \mathcal{M}\!\left(\rho^+,\Xi_b^-\,/\,\Xi_b^{\prime -};\Xi_b^{\prime *-}\right),
\end{align}
\bigskip
\begin{align}
\mathcal{A}\!\left(\Xi_{bc}^0\to \Xi_b^-\,\rho^+\right) &= \mathcal{T}_{\mathrm{SD}}\!\left(\Xi_{bc}^0\to \Xi_b^-\,\rho^+\right) + \mathcal{M}\!\left(\pi^+,\Xi_b^-\,/\,\Xi_b^{\prime -};\pi^0\right) + \mathcal{M}\!\left(\pi^+,\Xi_b^-\,/\,\Xi_b^{\prime -};\omega\right) + \mathcal{M}\!\left(\rho^+,\Xi_b^-\,/\,\Xi_b^{\prime -};\eta_q\right) \notag \\
&\quad {}+{} \mathcal{M}\!\left(\rho^+,\Xi_b^-\,/\,\Xi_b^{\prime -};\rho^0\right),
\end{align}
\bigskip
\begin{align}
\mathcal{A}\!\left(\Xi_{bc}^0\to \Sigma_b^+\,K^{*-}\right) &= \mathcal{M}\!\left(\pi^+,\Xi_b^-\,/\,\Xi_b^{\prime -};\Lambda_b^0\,/\,\Sigma_b^0\right) + \mathcal{M}\!\left(\pi^+,\Xi_b^-\,/\,\Xi_b^{\prime -};\Sigma_b^{*0}\right) + \mathcal{M}\!\left(\rho^+,\Xi_b^-\,/\,\Xi_b^{\prime -};\Lambda_b^0\,/\,\Sigma_b^0\right) + \mathcal{M}\!\left(\rho^+,\Xi_b^-\,/\,\Xi_b^{\prime -};\Sigma_b^{*0}\right),
\end{align}
\bigskip
\begin{align}
\mathcal{A}\!\left(\Xi_{bc}^0\to \Sigma_b^0\,\bar K^{*0}\right) &= \mathcal{C}_{\mathrm{SD}}\!\left(\Xi_{bc}^0\to \Sigma_b^0\,\bar K^{*0}\right) + \mathcal{M}\!\left(\pi^+,\Xi_b^-\,/\,\Xi_b^{\prime -};K^-\right) + \mathcal{M}\!\left(\pi^+,\Xi_b^-\,/\,\Xi_b^{\prime -};K^{*-}\right) + \mathcal{M}\!\left(\pi^+,\Xi_b^-\,/\,\Xi_b^{\prime -};\Sigma_b^-\right) \notag \\
&\quad {}+{} \mathcal{M}\!\left(\pi^+,\Xi_b^-\,/\,\Xi_b^{\prime -};\Sigma_b^{*-}\right) + \mathcal{M}\!\left(\rho^+,\Xi_b^-\,/\,\Xi_b^{\prime -};K^-\right) + \mathcal{M}\!\left(\rho^+,\Xi_b^-\,/\,\Xi_b^{\prime -};K^{*-}\right) + \mathcal{M}\!\left(\rho^+,\Xi_b^-\,/\,\Xi_b^{\prime -};\Sigma_b^-\right) \notag \\
&\quad {}+{} \mathcal{M}\!\left(\rho^+,\Xi_b^-\,/\,\Xi_b^{\prime -};\Sigma_b^{*-}\right),
\end{align}
\bigskip
\begin{align}
\mathcal{A}\!\left(\Xi_{bc}^0\to \Xi_b^{\prime 0}\,\rho^0\right) &= \mathcal{M}\!\left(\pi^+,\Xi_b^-\,/\,\Xi_b^{\prime -};\pi^-\right) + \mathcal{M}\!\left(\pi^+,\Xi_b^-\,/\,\Xi_b^{\prime -};\Xi_b^-\,/\,\Xi_b^{\prime -}\right) + \mathcal{M}\!\left(\pi^+,\Xi_b^-\,/\,\Xi_b^{\prime -};\Xi_b^{\prime *-}\right) + \mathcal{M}\!\left(\rho^+,\Xi_b^-\,/\,\Xi_b^{\prime -};\rho^-\right) \notag \\
&\quad {}+{} \mathcal{M}\!\left(\rho^+,\Xi_b^-\,/\,\Xi_b^{\prime -};\Xi_b^-\,/\,\Xi_b^{\prime -}\right) + \mathcal{M}\!\left(\rho^+,\Xi_b^-\,/\,\Xi_b^{\prime -};\Xi_b^{\prime *-}\right),
\end{align}
\bigskip
\begin{align}
\mathcal{A}\!\left(\Xi_{bc}^0\to \Xi_b^{\prime 0}\,\omega\right) &= \mathcal{M}\!\left(\pi^+,\Xi_b^-\,/\,\Xi_b^{\prime -};\rho^-\right) + \mathcal{M}\!\left(\pi^+,\Xi_b^-\,/\,\Xi_b^{\prime -};\Xi_b^-\,/\,\Xi_b^{\prime -}\right) + \mathcal{M}\!\left(\pi^+,\Xi_b^-\,/\,\Xi_b^{\prime -};\Xi_b^{\prime *-}\right) + \mathcal{M}\!\left(\rho^+,\Xi_b^-\,/\,\Xi_b^{\prime -};\pi^-\right) \notag \\
&\quad {}+{} \mathcal{M}\!\left(\rho^+,\Xi_b^-\,/\,\Xi_b^{\prime -};\Xi_b^-\,/\,\Xi_b^{\prime -}\right) + \mathcal{M}\!\left(\rho^+,\Xi_b^-\,/\,\Xi_b^{\prime -};\Xi_b^{\prime *-}\right),
\end{align}
\bigskip
\begin{align}
\mathcal{A}\!\left(\Xi_{bc}^0\to \Xi_b^{\prime 0}\,\phi\right) &= \mathcal{M}\!\left(\pi^+,\Xi_b^-\,/\,\Xi_b^{\prime -};\Xi_b^-\,/\,\Xi_b^{\prime -}\right) + \mathcal{M}\!\left(\pi^+,\Xi_b^-\,/\,\Xi_b^{\prime -};\Xi_b^{\prime *-}\right) + \mathcal{M}\!\left(\rho^+,\Xi_b^-\,/\,\Xi_b^{\prime -};\Xi_b^-\,/\,\Xi_b^{\prime -}\right) + \mathcal{M}\!\left(\rho^+,\Xi_b^-\,/\,\Xi_b^{\prime -};\Xi_b^{\prime *-}\right),
\end{align}
\bigskip
\begin{align}
\mathcal{A}\!\left(\Xi_{bc}^0\to \Xi_b^{\prime -}\,\rho^+\right) &= \mathcal{T}_{\mathrm{SD}}\!\left(\Xi_{bc}^0\to \Xi_b^{\prime -}\,\rho^+\right) + \mathcal{M}\!\left(\pi^+,\Xi_b^-\,/\,\Xi_b^{\prime -};\pi^0\right) + \mathcal{M}\!\left(\pi^+,\Xi_b^-\,/\,\Xi_b^{\prime -};\omega\right) + \mathcal{M}\!\left(\rho^+,\Xi_b^-\,/\,\Xi_b^{\prime -};\eta_q\right) \notag \\
&\quad {}+{} \mathcal{M}\!\left(\rho^+,\Xi_b^-\,/\,\Xi_b^{\prime -};\rho^0\right),
\end{align}
\bigskip
\begin{align}
\mathcal{A}\!\left(\Xi_{bc}^0\to \Omega_b^-\,K^{*+}\right) &= \mathcal{M}\!\left(\pi^+,\Xi_b^-\,/\,\Xi_b^{\prime -};K^0\right) + \mathcal{M}\!\left(\pi^+,\Xi_b^-\,/\,\Xi_b^{\prime -};K^{*0}\right) + \mathcal{M}\!\left(\rho^+,\Xi_b^-\,/\,\Xi_b^{\prime -};K^0\right) + \mathcal{M}\!\left(\rho^+,\Xi_b^-\,/\,\Xi_b^{\prime -};K^{*0}\right),
\end{align}
\bigskip
\begin{itemize}
    \item SCS decays:
\end{itemize}
\begin{align}
\mathcal{A}\!\left(\Xi_{bc}^0\to \Lambda_b^0\,\rho^0\right) &= \mathcal{C}_{\mathrm{SD}}\!\left(\Xi_{bc}^0\to \Lambda_b^0\,\rho^0\right) + \mathcal{M}\!\left(\pi^+,\Sigma_b^-;\pi^-\right) + \mathcal{M}\!\left(K^+,\Xi_b^-\,/\,\Xi_b^{\prime -};K^-\right) + \mathcal{M}\!\left(K^+,\Xi_b^-\,/\,\Xi_b^{\prime -};K^{*-}\right) \notag \\
&\quad {}+{} \mathcal{M}\!\left(\pi^+,\Sigma_b^-;\Sigma_b^-\right) + \mathcal{M}\!\left(K^+,\Xi_b^-\,/\,\Xi_b^{\prime -};\Xi_b^-\,/\,\Xi_b^{\prime -}\right) + \mathcal{M}\!\left(\pi^+,\Sigma_b^-;\Sigma_b^{*-}\right) + \mathcal{M}\!\left(K^+,\Xi_b^-\,/\,\Xi_b^{\prime -};\Xi_b^{\prime *-}\right) \notag \\
&\quad {}+{} \mathcal{M}\!\left(K^{*+},\Xi_b^-\,/\,\Xi_b^{\prime -};K^-\right) + \mathcal{M}\!\left(\rho^+,\Sigma_b^-;\rho^-\right) + \mathcal{M}\!\left(K^{*+},\Xi_b^-\,/\,\Xi_b^{\prime -};K^{*-}\right) + \mathcal{M}\!\left(\rho^+,\Sigma_b^-;\Sigma_b^-\right) \notag \\
&\quad {}+{} \mathcal{M}\!\left(K^{*+},\Xi_b^-\,/\,\Xi_b^{\prime -};\Xi_b^-\,/\,\Xi_b^{\prime -}\right) + \mathcal{M}\!\left(\rho^+,\Sigma_b^-;\Sigma_b^{*-}\right) + \mathcal{M}\!\left(K^{*+},\Xi_b^-\,/\,\Xi_b^{\prime -};\Xi_b^{\prime *-}\right),
\end{align}
\bigskip
\begin{align}
\mathcal{A}\!\left(\Xi_{bc}^0\to \Lambda_b^0\,\omega\right) &= \mathcal{C}_{\mathrm{SD}}\!\left(\Xi_{bc}^0\to \Lambda_b^0\,\omega\right) + \mathcal{M}\!\left(K^+,\Xi_b^-\,/\,\Xi_b^{\prime -};K^-\right) + \mathcal{M}\!\left(\pi^+,\Sigma_b^-;\rho^-\right) + \mathcal{M}\!\left(K^+,\Xi_b^-\,/\,\Xi_b^{\prime -};K^{*-}\right) \notag \\
&\quad {}+{} \mathcal{M}\!\left(\pi^+,\Sigma_b^-;\Sigma_b^-\right) + \mathcal{M}\!\left(K^+,\Xi_b^-\,/\,\Xi_b^{\prime -};\Xi_b^-\,/\,\Xi_b^{\prime -}\right) + \mathcal{M}\!\left(\pi^+,\Sigma_b^-;\Sigma_b^{*-}\right) + \mathcal{M}\!\left(K^+,\Xi_b^-\,/\,\Xi_b^{\prime -};\Xi_b^{\prime *-}\right) \notag \\
&\quad {}+{} \mathcal{M}\!\left(\rho^+,\Sigma_b^-;\pi^-\right) + \mathcal{M}\!\left(K^{*+},\Xi_b^-\,/\,\Xi_b^{\prime -};K^-\right) + \mathcal{M}\!\left(K^{*+},\Xi_b^-\,/\,\Xi_b^{\prime -};K^{*-}\right) + \mathcal{M}\!\left(\rho^+,\Sigma_b^-;\Sigma_b^-\right) \notag \\
&\quad {}+{} \mathcal{M}\!\left(K^{*+},\Xi_b^-\,/\,\Xi_b^{\prime -};\Xi_b^-\,/\,\Xi_b^{\prime -}\right) + \mathcal{M}\!\left(\rho^+,\Sigma_b^-;\Sigma_b^{*-}\right) + \mathcal{M}\!\left(K^{*+},\Xi_b^-\,/\,\Xi_b^{\prime -};\Xi_b^{\prime *-}\right),
\end{align}
\bigskip
\begin{align}
\mathcal{A}\!\left(\Xi_{bc}^0\to \Lambda_b^0\,\phi\right) &= \mathcal{C}_{\mathrm{SD}}\!\left(\Xi_{bc}^0\to \Lambda_b^0\,\phi\right) + \mathcal{M}\!\left(K^+,\Xi_b^-\,/\,\Xi_b^{\prime -};K^-\right) + \mathcal{M}\!\left(K^+,\Xi_b^-\,/\,\Xi_b^{\prime -};K^{*-}\right) + \mathcal{M}\!\left(K^+,\Xi_b^-\,/\,\Xi_b^{\prime -};\Xi_b^-\,/\,\Xi_b^{\prime -}\right) \notag \\
&\quad {}+{} \mathcal{M}\!\left(K^+,\Xi_b^-\,/\,\Xi_b^{\prime -};\Xi_b^{\prime *-}\right) + \mathcal{M}\!\left(K^{*+},\Xi_b^-\,/\,\Xi_b^{\prime -};K^-\right) + \mathcal{M}\!\left(K^{*+},\Xi_b^-\,/\,\Xi_b^{\prime -};K^{*-}\right) + \mathcal{M}\!\left(K^{*+},\Xi_b^-\,/\,\Xi_b^{\prime -};\Xi_b^-\,/\,\Xi_b^{\prime -}\right) \notag \\
&\quad {}+{} \mathcal{M}\!\left(K^{*+},\Xi_b^-\,/\,\Xi_b^{\prime -};\Xi_b^{\prime *-}\right),
\end{align}
\bigskip
\begin{align}
\mathcal{A}\!\left(\Xi_{bc}^0\to \Xi_b^0\,K^{*0}\right) &= \mathcal{M}\!\left(K^+,\Xi_b^-\,/\,\Xi_b^{\prime -};\pi^-\right) + \mathcal{M}\!\left(K^+,\Xi_b^-\,/\,\Xi_b^{\prime -};\rho^-\right) + \mathcal{M}\!\left(\pi^+,\Sigma_b^-;\Xi_b^-\,/\,\Xi_b^{\prime -}\right) + \mathcal{M}\!\left(K^+,\Xi_b^-\,/\,\Xi_b^{\prime -};\Omega_b^-\right) \notag \\
&\quad {}+{} \mathcal{M}\!\left(\pi^+,\Sigma_b^-;\Xi_b^{\prime *-}\right) + \mathcal{M}\!\left(K^+,\Xi_b^-\,/\,\Xi_b^{\prime -};\Omega_b^{*-}\right) + \mathcal{M}\!\left(K^{*+},\Xi_b^-\,/\,\Xi_b^{\prime -};\pi^-\right) + \mathcal{M}\!\left(K^{*+},\Xi_b^-\,/\,\Xi_b^{\prime -};\rho^-\right) \notag \\
&\quad {}+{} \mathcal{M}\!\left(\rho^+,\Sigma_b^-;\Xi_b^-\,/\,\Xi_b^{\prime -}\right) + \mathcal{M}\!\left(K^{*+},\Xi_b^-\,/\,\Xi_b^{\prime -};\Omega_b^-\right) + \mathcal{M}\!\left(\rho^+,\Sigma_b^-;\Xi_b^{\prime *-}\right) + \mathcal{M}\!\left(K^{*+},\Xi_b^-\,/\,\Xi_b^{\prime -};\Omega_b^{*-}\right),
\end{align}
\bigskip
\begin{align}
\mathcal{A}\!\left(\Xi_{bc}^0\to \Xi_b^-\,K^{*+}\right) &= \mathcal{T}_{\mathrm{SD}}\!\left(\Xi_{bc}^0\to \Xi_b^-\,K^{*+}\right) + \mathcal{M}\!\left(\pi^+,\Sigma_b^-;K^0\right) + \mathcal{M}\!\left(K^+,\Xi_b^-\,/\,\Xi_b^{\prime -};\eta_q\right) + \mathcal{M}\!\left(K^+,\Xi_b^-\,/\,\Xi_b^{\prime -};\eta_s\right) \notag \\
&\quad {}+{} \mathcal{M}\!\left(K^+,\Xi_b^-\,/\,\Xi_b^{\prime -};\pi^0\right) + \mathcal{M}\!\left(\pi^+,\Sigma_b^-;K^{*0}\right) + \mathcal{M}\!\left(K^+,\Xi_b^-\,/\,\Xi_b^{\prime -};\omega\right) + \mathcal{M}\!\left(K^+,\Xi_b^-\,/\,\Xi_b^{\prime -};\phi\right) \notag \\
&\quad {}+{} \mathcal{M}\!\left(K^+,\Xi_b^-\,/\,\Xi_b^{\prime -};\rho^0\right) + \mathcal{M}\!\left(\rho^+,\Sigma_b^-;K^0\right) + \mathcal{M}\!\left(K^{*+},\Xi_b^-\,/\,\Xi_b^{\prime -};\eta_q\right) + \mathcal{M}\!\left(K^{*+},\Xi_b^-\,/\,\Xi_b^{\prime -};\eta_s\right) \notag \\
&\quad {}+{} \mathcal{M}\!\left(K^{*+},\Xi_b^-\,/\,\Xi_b^{\prime -};\pi^0\right) + \mathcal{M}\!\left(\rho^+,\Sigma_b^-;K^{*0}\right) + \mathcal{M}\!\left(K^{*+},\Xi_b^-\,/\,\Xi_b^{\prime -};\omega\right) + \mathcal{M}\!\left(K^{*+},\Xi_b^-\,/\,\Xi_b^{\prime -};\phi\right) \notag \\
&\quad {}+{} \mathcal{M}\!\left(K^{*+},\Xi_b^-\,/\,\Xi_b^{\prime -};\rho^0\right),
\end{align}
\bigskip
\begin{align}
\mathcal{A}\!\left(\Xi_{bc}^0\to \Sigma_b^+\,\rho^-\right) &= \mathcal{M}\!\left(\pi^+,\Sigma_b^-;\Lambda_b^0\,/\,\Sigma_b^0\right) + \mathcal{M}\!\left(K^+,\Xi_b^-\,/\,\Xi_b^{\prime -};\Xi_b^0\,/\,\Xi_b^{\prime 0}\right) + \mathcal{M}\!\left(\pi^+,\Sigma_b^-;\Sigma_b^{*0}\right) + \mathcal{M}\!\left(K^+,\Xi_b^-\,/\,\Xi_b^{\prime -};\Xi_b^{\prime *0}\right) \notag \\
&\quad {}+{} \mathcal{M}\!\left(\rho^+,\Sigma_b^-;\Lambda_b^0\,/\,\Sigma_b^0\right) + \mathcal{M}\!\left(K^{*+},\Xi_b^-\,/\,\Xi_b^{\prime -};\Xi_b^0\,/\,\Xi_b^{\prime 0}\right) + \mathcal{M}\!\left(\rho^+,\Sigma_b^-;\Sigma_b^{*0}\right) + \mathcal{M}\!\left(K^{*+},\Xi_b^-\,/\,\Xi_b^{\prime -};\Xi_b^{\prime *0}\right),
\end{align}
\bigskip
\begin{align}
\mathcal{A}\!\left(\Xi_{bc}^0\to \Sigma_b^0\,\rho^0\right) &= \mathcal{C}_{\mathrm{SD}}\!\left(\Xi_{bc}^0\to \Sigma_b^0\,\rho^0\right) + \mathcal{M}\!\left(\pi^+,\Sigma_b^-;\pi^-\right) + \mathcal{M}\!\left(K^+,\Xi_b^-\,/\,\Xi_b^{\prime -};K^-\right) + \mathcal{M}\!\left(K^+,\Xi_b^-\,/\,\Xi_b^{\prime -};K^{*-}\right) \notag \\
&\quad {}+{} \mathcal{M}\!\left(\pi^+,\Sigma_b^-;\Sigma_b^-\right) + \mathcal{M}\!\left(K^+,\Xi_b^-\,/\,\Xi_b^{\prime -};\Xi_b^-\,/\,\Xi_b^{\prime -}\right) + \mathcal{M}\!\left(\pi^+,\Sigma_b^-;\Sigma_b^{*-}\right) + \mathcal{M}\!\left(K^+,\Xi_b^-\,/\,\Xi_b^{\prime -};\Xi_b^{\prime *-}\right) \notag \\
&\quad {}+{} \mathcal{M}\!\left(K^{*+},\Xi_b^-\,/\,\Xi_b^{\prime -};K^-\right) + \mathcal{M}\!\left(\rho^+,\Sigma_b^-;\rho^-\right) + \mathcal{M}\!\left(K^{*+},\Xi_b^-\,/\,\Xi_b^{\prime -};K^{*-}\right) + \mathcal{M}\!\left(\rho^+,\Sigma_b^-;\Sigma_b^-\right) \notag \\
&\quad {}+{} \mathcal{M}\!\left(K^{*+},\Xi_b^-\,/\,\Xi_b^{\prime -};\Xi_b^-\,/\,\Xi_b^{\prime -}\right) + \mathcal{M}\!\left(\rho^+,\Sigma_b^-;\Sigma_b^{*-}\right) + \mathcal{M}\!\left(K^{*+},\Xi_b^-\,/\,\Xi_b^{\prime -};\Xi_b^{\prime *-}\right),
\end{align}
\bigskip
\begin{align}
\mathcal{A}\!\left(\Xi_{bc}^0\to \Sigma_b^0\,\omega\right) &= \mathcal{C}_{\mathrm{SD}}\!\left(\Xi_{bc}^0\to \Sigma_b^0\,\omega\right) + \mathcal{M}\!\left(K^+,\Xi_b^-\,/\,\Xi_b^{\prime -};K^-\right) + \mathcal{M}\!\left(\pi^+,\Sigma_b^-;\rho^-\right) + \mathcal{M}\!\left(K^+,\Xi_b^-\,/\,\Xi_b^{\prime -};K^{*-}\right) \notag \\
&\quad {}+{} \mathcal{M}\!\left(\pi^+,\Sigma_b^-;\Sigma_b^-\right) + \mathcal{M}\!\left(K^+,\Xi_b^-\,/\,\Xi_b^{\prime -};\Xi_b^-\,/\,\Xi_b^{\prime -}\right) + \mathcal{M}\!\left(\pi^+,\Sigma_b^-;\Sigma_b^{*-}\right) + \mathcal{M}\!\left(K^+,\Xi_b^-\,/\,\Xi_b^{\prime -};\Xi_b^{\prime *-}\right) \notag \\
&\quad {}+{} \mathcal{M}\!\left(\rho^+,\Sigma_b^-;\pi^-\right) + \mathcal{M}\!\left(K^{*+},\Xi_b^-\,/\,\Xi_b^{\prime -};K^-\right) + \mathcal{M}\!\left(K^{*+},\Xi_b^-\,/\,\Xi_b^{\prime -};K^{*-}\right) + \mathcal{M}\!\left(\rho^+,\Sigma_b^-;\Sigma_b^-\right) \notag \\
&\quad {}+{} \mathcal{M}\!\left(K^{*+},\Xi_b^-\,/\,\Xi_b^{\prime -};\Xi_b^-\,/\,\Xi_b^{\prime -}\right) + \mathcal{M}\!\left(\rho^+,\Sigma_b^-;\Sigma_b^{*-}\right) + \mathcal{M}\!\left(K^{*+},\Xi_b^-\,/\,\Xi_b^{\prime -};\Xi_b^{\prime *-}\right),
\end{align}
\bigskip
\begin{align}
\mathcal{A}\!\left(\Xi_{bc}^0\to \Sigma_b^0\,\phi\right) &= \mathcal{C}_{\mathrm{SD}}\!\left(\Xi_{bc}^0\to \Sigma_b^0\,\phi\right) + \mathcal{M}\!\left(K^+,\Xi_b^-\,/\,\Xi_b^{\prime -};K^-\right) + \mathcal{M}\!\left(K^+,\Xi_b^-\,/\,\Xi_b^{\prime -};K^{*-}\right) + \mathcal{M}\!\left(K^+,\Xi_b^-\,/\,\Xi_b^{\prime -};\Xi_b^-\,/\,\Xi_b^{\prime -}\right) \notag \\
&\quad {}+{} \mathcal{M}\!\left(K^+,\Xi_b^-\,/\,\Xi_b^{\prime -};\Xi_b^{\prime *-}\right) + \mathcal{M}\!\left(K^{*+},\Xi_b^-\,/\,\Xi_b^{\prime -};K^-\right) + \mathcal{M}\!\left(K^{*+},\Xi_b^-\,/\,\Xi_b^{\prime -};K^{*-}\right) + \mathcal{M}\!\left(K^{*+},\Xi_b^-\,/\,\Xi_b^{\prime -};\Xi_b^-\,/\,\Xi_b^{\prime -}\right) \notag \\
&\quad {}+{} \mathcal{M}\!\left(K^{*+},\Xi_b^-\,/\,\Xi_b^{\prime -};\Xi_b^{\prime *-}\right),
\end{align}
\bigskip
\begin{align}
\mathcal{A}\!\left(\Xi_{bc}^0\to \Sigma_b^-\,\rho^+\right) &= \mathcal{T}_{\mathrm{SD}}\!\left(\Xi_{bc}^0\to \Sigma_b^-\,\rho^+\right) + \mathcal{M}\!\left(\pi^+,\Sigma_b^-;\pi^0\right) + \mathcal{M}\!\left(K^+,\Xi_b^-\,/\,\Xi_b^{\prime -};\bar K^0\right) + \mathcal{M}\!\left(\pi^+,\Sigma_b^-;\omega\right) \notag \\
&\quad {}+{} \mathcal{M}\!\left(K^+,\Xi_b^-\,/\,\Xi_b^{\prime -};\bar K^{*0}\right) + \mathcal{M}\!\left(\rho^+,\Sigma_b^-;\eta_q\right) + \mathcal{M}\!\left(K^{*+},\Xi_b^-\,/\,\Xi_b^{\prime -};\bar K^0\right) + \mathcal{M}\!\left(\rho^+,\Sigma_b^-;\rho^0\right) \notag \\
&\quad {}+{} \mathcal{M}\!\left(K^{*+},\Xi_b^-\,/\,\Xi_b^{\prime -};\bar K^{*0}\right),
\end{align}
\bigskip
\begin{align}
\mathcal{A}\!\left(\Xi_{bc}^0\to \Xi_b^{\prime 0}\,K^{*0}\right) &= \mathcal{M}\!\left(K^+,\Xi_b^-\,/\,\Xi_b^{\prime -};\pi^-\right) + \mathcal{M}\!\left(K^+,\Xi_b^-\,/\,\Xi_b^{\prime -};\rho^-\right) + \mathcal{M}\!\left(\pi^+,\Sigma_b^-;\Xi_b^-\,/\,\Xi_b^{\prime -}\right) + \mathcal{M}\!\left(K^+,\Xi_b^-\,/\,\Xi_b^{\prime -};\Omega_b^-\right) \notag \\
&\quad {}+{} \mathcal{M}\!\left(\pi^+,\Sigma_b^-;\Xi_b^{\prime *-}\right) + \mathcal{M}\!\left(K^+,\Xi_b^-\,/\,\Xi_b^{\prime -};\Omega_b^{*-}\right) + \mathcal{M}\!\left(K^{*+},\Xi_b^-\,/\,\Xi_b^{\prime -};\pi^-\right) + \mathcal{M}\!\left(K^{*+},\Xi_b^-\,/\,\Xi_b^{\prime -};\rho^-\right) \notag \\
&\quad {}+{} \mathcal{M}\!\left(\rho^+,\Sigma_b^-;\Xi_b^-\,/\,\Xi_b^{\prime -}\right) + \mathcal{M}\!\left(K^{*+},\Xi_b^-\,/\,\Xi_b^{\prime -};\Omega_b^-\right) + \mathcal{M}\!\left(\rho^+,\Sigma_b^-;\Xi_b^{\prime *-}\right) + \mathcal{M}\!\left(K^{*+},\Xi_b^-\,/\,\Xi_b^{\prime -};\Omega_b^{*-}\right),
\end{align}
\bigskip
\begin{align}
\mathcal{A}\!\left(\Xi_{bc}^0\to \Xi_b^{\prime -}\,K^{*+}\right) &= \mathcal{T}_{\mathrm{SD}}\!\left(\Xi_{bc}^0\to \Xi_b^{\prime -}\,K^{*+}\right) + \mathcal{M}\!\left(\pi^+,\Sigma_b^-;K^0\right) + \mathcal{M}\!\left(K^+,\Xi_b^-\,/\,\Xi_b^{\prime -};\eta_q\right) + \mathcal{M}\!\left(K^+,\Xi_b^-\,/\,\Xi_b^{\prime -};\eta_s\right) \notag \\
&\quad {}+{} \mathcal{M}\!\left(K^+,\Xi_b^-\,/\,\Xi_b^{\prime -};\pi^0\right) + \mathcal{M}\!\left(\pi^+,\Sigma_b^-;K^{*0}\right) + \mathcal{M}\!\left(K^+,\Xi_b^-\,/\,\Xi_b^{\prime -};\omega\right) + \mathcal{M}\!\left(K^+,\Xi_b^-\,/\,\Xi_b^{\prime -};\phi\right) \notag \\
&\quad {}+{} \mathcal{M}\!\left(K^+,\Xi_b^-\,/\,\Xi_b^{\prime -};\rho^0\right) + \mathcal{M}\!\left(\rho^+,\Sigma_b^-;K^0\right) + \mathcal{M}\!\left(K^{*+},\Xi_b^-\,/\,\Xi_b^{\prime -};\eta_q\right) + \mathcal{M}\!\left(K^{*+},\Xi_b^-\,/\,\Xi_b^{\prime -};\eta_s\right) \notag \\
&\quad {}+{} \mathcal{M}\!\left(K^{*+},\Xi_b^-\,/\,\Xi_b^{\prime -};\pi^0\right) + \mathcal{M}\!\left(\rho^+,\Sigma_b^-;K^{*0}\right) + \mathcal{M}\!\left(K^{*+},\Xi_b^-\,/\,\Xi_b^{\prime -};\omega\right) + \mathcal{M}\!\left(K^{*+},\Xi_b^-\,/\,\Xi_b^{\prime -};\phi\right) \notag \\
&\quad {}+{} \mathcal{M}\!\left(K^{*+},\Xi_b^-\,/\,\Xi_b^{\prime -};\rho^0\right),
\end{align}
\bigskip
\begin{itemize}
    \item DCS decays:
\end{itemize}
\begin{align}
\mathcal{A}\!\left(\Xi_{bc}^0\to \Lambda_b^0\,K^{*0}\right) &= \mathcal{C}_{\mathrm{SD}}\!\left(\Xi_{bc}^0\to \Lambda_b^0\,K^{*0}\right) + \mathcal{M}\!\left(K^+,\Sigma_b^-;\pi^-\right) + \mathcal{M}\!\left(K^+,\Sigma_b^-;\rho^-\right) + \mathcal{M}\!\left(K^+,\Sigma_b^-;\Xi_b^-\,/\,\Xi_b^{\prime -}\right) \notag \\
&\quad {}+{} \mathcal{M}\!\left(K^+,\Sigma_b^-;\Xi_b^{\prime *-}\right) + \mathcal{M}\!\left(K^{*+},\Sigma_b^-;\pi^-\right) + \mathcal{M}\!\left(K^{*+},\Sigma_b^-;\rho^-\right) + \mathcal{M}\!\left(K^{*+},\Sigma_b^-;\Xi_b^-\,/\,\Xi_b^{\prime -}\right) \notag \\
&\quad {}+{} \mathcal{M}\!\left(K^{*+},\Sigma_b^-;\Xi_b^{\prime *-}\right),
\end{align}
\bigskip
\begin{align}
\mathcal{A}\!\left(\Xi_{bc}^0\to \Sigma_b^0\,K^{*0}\right) &= \mathcal{C}_{\mathrm{SD}}\!\left(\Xi_{bc}^0\to \Sigma_b^0\,K^{*0}\right) + \mathcal{M}\!\left(K^+,\Sigma_b^-;\pi^-\right) + \mathcal{M}\!\left(K^+,\Sigma_b^-;\rho^-\right) + \mathcal{M}\!\left(K^+,\Sigma_b^-;\Xi_b^-\,/\,\Xi_b^{\prime -}\right) \notag \\
&\quad {}+{} \mathcal{M}\!\left(K^+,\Sigma_b^-;\Xi_b^{\prime *-}\right) + \mathcal{M}\!\left(K^{*+},\Sigma_b^-;\pi^-\right) + \mathcal{M}\!\left(K^{*+},\Sigma_b^-;\rho^-\right) + \mathcal{M}\!\left(K^{*+},\Sigma_b^-;\Xi_b^-\,/\,\Xi_b^{\prime -}\right) \notag \\
&\quad {}+{} \mathcal{M}\!\left(K^{*+},\Sigma_b^-;\Xi_b^{\prime *-}\right),
\end{align}
\bigskip
\begin{align}
\mathcal{A}\!\left(\Xi_{bc}^0\to \Sigma_b^-\,K^{*+}\right) &= \mathcal{T}_{\mathrm{SD}}\!\left(\Xi_{bc}^0\to \Sigma_b^-\,K^{*+}\right) + \mathcal{M}\!\left(K^+,\Sigma_b^-;\eta_q\right) + \mathcal{M}\!\left(K^+,\Sigma_b^-;\pi^0\right) + \mathcal{M}\!\left(K^+,\Sigma_b^-;\omega\right) \notag \\
&\quad {}+{} \mathcal{M}\!\left(K^+,\Sigma_b^-;\rho^0\right) + \mathcal{M}\!\left(K^{*+},\Sigma_b^-;\eta_q\right) + \mathcal{M}\!\left(K^{*+},\Sigma_b^-;\pi^0\right) + \mathcal{M}\!\left(K^{*+},\Sigma_b^-;\omega\right) \notag \\
&\quad {}+{} \mathcal{M}\!\left(K^{*+},\Sigma_b^-;\rho^0\right),
\end{align}
\bigskip
\subsection{\texorpdfstring{$\Omega_{bc}^0$}{OmegaBc0}}
\begin{itemize}
    \item CF decays:
\end{itemize}
\begin{align}
\mathcal{A}\!\left(\Omega_{bc}^0\to \Xi_b^0\,\bar K^{*0}\right) &= \mathcal{C}_{\mathrm{SD}}\!\left(\Omega_{bc}^0\to \Xi_b^0\,\bar K^{*0}\right) + \mathcal{M}\!\left(\pi^+,\Omega_b^-;K^-\right) + \mathcal{M}\!\left(\pi^+,\Omega_b^-;K^{*-}\right) + \mathcal{M}\!\left(\pi^+,\Omega_b^-;\Xi_b^-\,/\,\Xi_b^{\prime -}\right) \notag \\
&\quad {}+{} \mathcal{M}\!\left(\pi^+,\Omega_b^-;\Xi_b^{\prime *-}\right) + \mathcal{M}\!\left(\rho^+,\Omega_b^-;K^-\right) + \mathcal{M}\!\left(\rho^+,\Omega_b^-;K^{*-}\right) + \mathcal{M}\!\left(\rho^+,\Omega_b^-;\Xi_b^-\,/\,\Xi_b^{\prime -}\right) \notag \\
&\quad {}+{} \mathcal{M}\!\left(\rho^+,\Omega_b^-;\Xi_b^{\prime *-}\right),
\end{align}
\bigskip
\begin{align}
\mathcal{A}\!\left(\Omega_{bc}^0\to \Xi_b^{\prime 0}\,\bar K^{*0}\right) &= \mathcal{C}_{\mathrm{SD}}\!\left(\Omega_{bc}^0\to \Xi_b^{\prime 0}\,\bar K^{*0}\right) + \mathcal{M}\!\left(\pi^+,\Omega_b^-;K^-\right) + \mathcal{M}\!\left(\pi^+,\Omega_b^-;K^{*-}\right) + \mathcal{M}\!\left(\pi^+,\Omega_b^-;\Xi_b^-\,/\,\Xi_b^{\prime -}\right) \notag \\
&\quad {}+{} \mathcal{M}\!\left(\pi^+,\Omega_b^-;\Xi_b^{\prime *-}\right) + \mathcal{M}\!\left(\rho^+,\Omega_b^-;K^-\right) + \mathcal{M}\!\left(\rho^+,\Omega_b^-;K^{*-}\right) + \mathcal{M}\!\left(\rho^+,\Omega_b^-;\Xi_b^-\,/\,\Xi_b^{\prime -}\right) \notag \\
&\quad {}+{} \mathcal{M}\!\left(\rho^+,\Omega_b^-;\Xi_b^{\prime *-}\right),
\end{align}
\bigskip
\begin{align}
\mathcal{A}\!\left(\Omega_{bc}^0\to \Omega_b^-\,\rho^+\right) &= \mathcal{T}_{\mathrm{SD}}\!\left(\Omega_{bc}^0\to \Omega_b^-\,\rho^+\right),
\end{align}
\bigskip
\begin{itemize}
    \item SCS decays:
\end{itemize}
\begin{align}
\mathcal{A}\!\left(\Omega_{bc}^0\to \Lambda_b^0\,\bar K^{*0}\right) &= \mathcal{M}\!\left(\pi^+,\Xi_b^-\,/\,\Xi_b^{\prime -};K^-\right) + \mathcal{M}\!\left(\pi^+,\Xi_b^-\,/\,\Xi_b^{\prime -};K^{*-}\right) + \mathcal{M}\!\left(K^+,\Omega_b^-;\Xi_b^-\,/\,\Xi_b^{\prime -}\right) + \mathcal{M}\!\left(\pi^+,\Xi_b^-\,/\,\Xi_b^{\prime -};\Sigma_b^-\right) \notag \\
&\quad {}+{} \mathcal{M}\!\left(K^+,\Omega_b^-;\Xi_b^{\prime *-}\right) + \mathcal{M}\!\left(\pi^+,\Xi_b^-\,/\,\Xi_b^{\prime -};\Sigma_b^{*-}\right) + \mathcal{M}\!\left(\rho^+,\Xi_b^-\,/\,\Xi_b^{\prime -};K^-\right) + \mathcal{M}\!\left(\rho^+,\Xi_b^-\,/\,\Xi_b^{\prime -};K^{*-}\right) \notag \\
&\quad {}+{} \mathcal{M}\!\left(K^{*+},\Omega_b^-;\Xi_b^-\,/\,\Xi_b^{\prime -}\right) + \mathcal{M}\!\left(\rho^+,\Xi_b^-\,/\,\Xi_b^{\prime -};\Sigma_b^-\right) + \mathcal{M}\!\left(K^{*+},\Omega_b^-;\Xi_b^{\prime *-}\right) + \mathcal{M}\!\left(\rho^+,\Xi_b^-\,/\,\Xi_b^{\prime -};\Sigma_b^{*-}\right),
\end{align}
\bigskip
\begin{align}
\mathcal{A}\!\left(\Omega_{bc}^0\to \Xi_b^0\,\rho^0\right) &= \mathcal{C}_{\mathrm{SD}}\!\left(\Omega_{bc}^0\to \Xi_b^0\,\rho^0\right) + \mathcal{M}\!\left(K^+,\Omega_b^-;K^-\right) + \mathcal{M}\!\left(\pi^+,\Xi_b^-\,/\,\Xi_b^{\prime -};\pi^-\right) + \mathcal{M}\!\left(K^+,\Omega_b^-;K^{*-}\right) \notag \\
&\quad {}+{} \mathcal{M}\!\left(\pi^+,\Xi_b^-\,/\,\Xi_b^{\prime -};\Xi_b^-\,/\,\Xi_b^{\prime -}\right) + \mathcal{M}\!\left(\pi^+,\Xi_b^-\,/\,\Xi_b^{\prime -};\Xi_b^{\prime *-}\right) + \mathcal{M}\!\left(K^{*+},\Omega_b^-;K^-\right) + \mathcal{M}\!\left(K^{*+},\Omega_b^-;K^{*-}\right) \notag \\
&\quad {}+{} \mathcal{M}\!\left(\rho^+,\Xi_b^-\,/\,\Xi_b^{\prime -};\rho^-\right) + \mathcal{M}\!\left(\rho^+,\Xi_b^-\,/\,\Xi_b^{\prime -};\Xi_b^-\,/\,\Xi_b^{\prime -}\right) + \mathcal{M}\!\left(\rho^+,\Xi_b^-\,/\,\Xi_b^{\prime -};\Xi_b^{\prime *-}\right),
\end{align}
\bigskip
\begin{align}
\mathcal{A}\!\left(\Omega_{bc}^0\to \Xi_b^0\,\omega\right) &= \mathcal{C}_{\mathrm{SD}}\!\left(\Omega_{bc}^0\to \Xi_b^0\,\omega\right) + \mathcal{M}\!\left(K^+,\Omega_b^-;K^-\right) + \mathcal{M}\!\left(K^+,\Omega_b^-;K^{*-}\right) + \mathcal{M}\!\left(\pi^+,\Xi_b^-\,/\,\Xi_b^{\prime -};\rho^-\right) \notag \\
&\quad {}+{} \mathcal{M}\!\left(\pi^+,\Xi_b^-\,/\,\Xi_b^{\prime -};\Xi_b^-\,/\,\Xi_b^{\prime -}\right) + \mathcal{M}\!\left(\pi^+,\Xi_b^-\,/\,\Xi_b^{\prime -};\Xi_b^{\prime *-}\right) + \mathcal{M}\!\left(K^{*+},\Omega_b^-;K^-\right) + \mathcal{M}\!\left(\rho^+,\Xi_b^-\,/\,\Xi_b^{\prime -};\pi^-\right) \notag \\
&\quad {}+{} \mathcal{M}\!\left(K^{*+},\Omega_b^-;K^{*-}\right) + \mathcal{M}\!\left(\rho^+,\Xi_b^-\,/\,\Xi_b^{\prime -};\Xi_b^-\,/\,\Xi_b^{\prime -}\right) + \mathcal{M}\!\left(\rho^+,\Xi_b^-\,/\,\Xi_b^{\prime -};\Xi_b^{\prime *-}\right),
\end{align}
\bigskip
\begin{align}
\mathcal{A}\!\left(\Omega_{bc}^0\to \Xi_b^0\,\phi\right) &= \mathcal{C}_{\mathrm{SD}}\!\left(\Omega_{bc}^0\to \Xi_b^0\,\phi\right) + \mathcal{M}\!\left(K^+,\Omega_b^-;K^-\right) + \mathcal{M}\!\left(K^+,\Omega_b^-;K^{*-}\right) + \mathcal{M}\!\left(K^+,\Omega_b^-;\Omega_b^-\right) \notag \\
&\quad {}+{} \mathcal{M}\!\left(\pi^+,\Xi_b^-\,/\,\Xi_b^{\prime -};\Xi_b^-\,/\,\Xi_b^{\prime -}\right) + \mathcal{M}\!\left(K^+,\Omega_b^-;\Omega_b^{*-}\right) + \mathcal{M}\!\left(\pi^+,\Xi_b^-\,/\,\Xi_b^{\prime -};\Xi_b^{\prime *-}\right) + \mathcal{M}\!\left(K^{*+},\Omega_b^-;K^-\right) \notag \\
&\quad {}+{} \mathcal{M}\!\left(K^{*+},\Omega_b^-;K^{*-}\right) + \mathcal{M}\!\left(K^{*+},\Omega_b^-;\Omega_b^-\right) + \mathcal{M}\!\left(\rho^+,\Xi_b^-\,/\,\Xi_b^{\prime -};\Xi_b^-\,/\,\Xi_b^{\prime -}\right) + \mathcal{M}\!\left(K^{*+},\Omega_b^-;\Omega_b^{*-}\right) \notag \\
&\quad {}+{} \mathcal{M}\!\left(\rho^+,\Xi_b^-\,/\,\Xi_b^{\prime -};\Xi_b^{\prime *-}\right),
\end{align}
\bigskip
\begin{align}
\mathcal{A}\!\left(\Omega_{bc}^0\to \Xi_b^-\,\rho^+\right) &= \mathcal{T}_{\mathrm{SD}}\!\left(\Omega_{bc}^0\to \Xi_b^-\,\rho^+\right) + \mathcal{M}\!\left(K^+,\Omega_b^-;\bar K^0\right) + \mathcal{M}\!\left(\pi^+,\Xi_b^-\,/\,\Xi_b^{\prime -};\pi^0\right) + \mathcal{M}\!\left(K^+,\Omega_b^-;\bar K^{*0}\right) \notag \\
&\quad {}+{} \mathcal{M}\!\left(\pi^+,\Xi_b^-\,/\,\Xi_b^{\prime -};\omega\right) + \mathcal{M}\!\left(K^{*+},\Omega_b^-;\bar K^0\right) + \mathcal{M}\!\left(\rho^+,\Xi_b^-\,/\,\Xi_b^{\prime -};\eta_q\right) + \mathcal{M}\!\left(K^{*+},\Omega_b^-;\bar K^{*0}\right) \notag \\
&\quad {}+{} \mathcal{M}\!\left(\rho^+,\Xi_b^-\,/\,\Xi_b^{\prime -};\rho^0\right),
\end{align}
\bigskip
\begin{align}
\mathcal{A}\!\left(\Omega_{bc}^0\to \Sigma_b^+\,K^{*-}\right) &= \mathcal{M}\!\left(K^+,\Omega_b^-;\Xi_b^0\,/\,\Xi_b^{\prime 0}\right) + \mathcal{M}\!\left(\pi^+,\Xi_b^-\,/\,\Xi_b^{\prime -};\Lambda_b^0\,/\,\Sigma_b^0\right) + \mathcal{M}\!\left(K^+,\Omega_b^-;\Xi_b^{\prime *0}\right) + \mathcal{M}\!\left(\pi^+,\Xi_b^-\,/\,\Xi_b^{\prime -};\Sigma_b^{*0}\right) \notag \\
&\quad {}+{} \mathcal{M}\!\left(K^{*+},\Omega_b^-;\Xi_b^0\,/\,\Xi_b^{\prime 0}\right) + \mathcal{M}\!\left(\rho^+,\Xi_b^-\,/\,\Xi_b^{\prime -};\Lambda_b^0\,/\,\Sigma_b^0\right) + \mathcal{M}\!\left(K^{*+},\Omega_b^-;\Xi_b^{\prime *0}\right) + \mathcal{M}\!\left(\rho^+,\Xi_b^-\,/\,\Xi_b^{\prime -};\Sigma_b^{*0}\right),
\end{align}
\bigskip
\begin{align}
\mathcal{A}\!\left(\Omega_{bc}^0\to \Sigma_b^0\,\bar K^{*0}\right) &= \mathcal{M}\!\left(\pi^+,\Xi_b^-\,/\,\Xi_b^{\prime -};K^-\right) + \mathcal{M}\!\left(\pi^+,\Xi_b^-\,/\,\Xi_b^{\prime -};K^{*-}\right) + \mathcal{M}\!\left(K^+,\Omega_b^-;\Xi_b^-\,/\,\Xi_b^{\prime -}\right) + \mathcal{M}\!\left(\pi^+,\Xi_b^-\,/\,\Xi_b^{\prime -};\Sigma_b^-\right) \notag \\
&\quad {}+{} \mathcal{M}\!\left(K^+,\Omega_b^-;\Xi_b^{\prime *-}\right) + \mathcal{M}\!\left(\pi^+,\Xi_b^-\,/\,\Xi_b^{\prime -};\Sigma_b^{*-}\right) + \mathcal{M}\!\left(\rho^+,\Xi_b^-\,/\,\Xi_b^{\prime -};K^-\right) + \mathcal{M}\!\left(\rho^+,\Xi_b^-\,/\,\Xi_b^{\prime -};K^{*-}\right) \notag \\
&\quad {}+{} \mathcal{M}\!\left(K^{*+},\Omega_b^-;\Xi_b^-\,/\,\Xi_b^{\prime -}\right) + \mathcal{M}\!\left(\rho^+,\Xi_b^-\,/\,\Xi_b^{\prime -};\Sigma_b^-\right) + \mathcal{M}\!\left(K^{*+},\Omega_b^-;\Xi_b^{\prime *-}\right) + \mathcal{M}\!\left(\rho^+,\Xi_b^-\,/\,\Xi_b^{\prime -};\Sigma_b^{*-}\right),
\end{align}
\bigskip
\begin{align}
\mathcal{A}\!\left(\Omega_{bc}^0\to \Xi_b^{\prime 0}\,\rho^0\right) &= \mathcal{C}_{\mathrm{SD}}\!\left(\Omega_{bc}^0\to \Xi_b^{\prime 0}\,\rho^0\right) + \mathcal{M}\!\left(K^+,\Omega_b^-;K^-\right) + \mathcal{M}\!\left(\pi^+,\Xi_b^-\,/\,\Xi_b^{\prime -};\pi^-\right) + \mathcal{M}\!\left(K^+,\Omega_b^-;K^{*-}\right) \notag \\
&\quad {}+{} \mathcal{M}\!\left(\pi^+,\Xi_b^-\,/\,\Xi_b^{\prime -};\Xi_b^-\,/\,\Xi_b^{\prime -}\right) + \mathcal{M}\!\left(\pi^+,\Xi_b^-\,/\,\Xi_b^{\prime -};\Xi_b^{\prime *-}\right) + \mathcal{M}\!\left(K^{*+},\Omega_b^-;K^-\right) + \mathcal{M}\!\left(K^{*+},\Omega_b^-;K^{*-}\right) \notag \\
&\quad {}+{} \mathcal{M}\!\left(\rho^+,\Xi_b^-\,/\,\Xi_b^{\prime -};\rho^-\right) + \mathcal{M}\!\left(\rho^+,\Xi_b^-\,/\,\Xi_b^{\prime -};\Xi_b^-\,/\,\Xi_b^{\prime -}\right) + \mathcal{M}\!\left(\rho^+,\Xi_b^-\,/\,\Xi_b^{\prime -};\Xi_b^{\prime *-}\right),
\end{align}
\bigskip
\begin{align}
\mathcal{A}\!\left(\Omega_{bc}^0\to \Xi_b^{\prime 0}\,\omega\right) &= \mathcal{C}_{\mathrm{SD}}\!\left(\Omega_{bc}^0\to \Xi_b^{\prime 0}\,\omega\right) + \mathcal{M}\!\left(K^+,\Omega_b^-;K^-\right) + \mathcal{M}\!\left(K^+,\Omega_b^-;K^{*-}\right) + \mathcal{M}\!\left(\pi^+,\Xi_b^-\,/\,\Xi_b^{\prime -};\rho^-\right) \notag \\
&\quad {}+{} \mathcal{M}\!\left(\pi^+,\Xi_b^-\,/\,\Xi_b^{\prime -};\Xi_b^-\,/\,\Xi_b^{\prime -}\right) + \mathcal{M}\!\left(\pi^+,\Xi_b^-\,/\,\Xi_b^{\prime -};\Xi_b^{\prime *-}\right) + \mathcal{M}\!\left(K^{*+},\Omega_b^-;K^-\right) + \mathcal{M}\!\left(\rho^+,\Xi_b^-\,/\,\Xi_b^{\prime -};\pi^-\right) \notag \\
&\quad {}+{} \mathcal{M}\!\left(K^{*+},\Omega_b^-;K^{*-}\right) + \mathcal{M}\!\left(\rho^+,\Xi_b^-\,/\,\Xi_b^{\prime -};\Xi_b^-\,/\,\Xi_b^{\prime -}\right) + \mathcal{M}\!\left(\rho^+,\Xi_b^-\,/\,\Xi_b^{\prime -};\Xi_b^{\prime *-}\right),
\end{align}
\bigskip
\begin{align}
\mathcal{A}\!\left(\Omega_{bc}^0\to \Xi_b^{\prime 0}\,\phi\right) &= \mathcal{C}_{\mathrm{SD}}\!\left(\Omega_{bc}^0\to \Xi_b^{\prime 0}\,\phi\right) + \mathcal{M}\!\left(K^+,\Omega_b^-;K^-\right) + \mathcal{M}\!\left(K^+,\Omega_b^-;K^{*-}\right) + \mathcal{M}\!\left(K^+,\Omega_b^-;\Omega_b^-\right) \notag \\
&\quad {}+{} \mathcal{M}\!\left(\pi^+,\Xi_b^-\,/\,\Xi_b^{\prime -};\Xi_b^-\,/\,\Xi_b^{\prime -}\right) + \mathcal{M}\!\left(K^+,\Omega_b^-;\Omega_b^{*-}\right) + \mathcal{M}\!\left(\pi^+,\Xi_b^-\,/\,\Xi_b^{\prime -};\Xi_b^{\prime *-}\right) + \mathcal{M}\!\left(K^{*+},\Omega_b^-;K^-\right) \notag \\
&\quad {}+{} \mathcal{M}\!\left(K^{*+},\Omega_b^-;K^{*-}\right) + \mathcal{M}\!\left(K^{*+},\Omega_b^-;\Omega_b^-\right) + \mathcal{M}\!\left(\rho^+,\Xi_b^-\,/\,\Xi_b^{\prime -};\Xi_b^-\,/\,\Xi_b^{\prime -}\right) + \mathcal{M}\!\left(K^{*+},\Omega_b^-;\Omega_b^{*-}\right) \notag \\
&\quad {}+{} \mathcal{M}\!\left(\rho^+,\Xi_b^-\,/\,\Xi_b^{\prime -};\Xi_b^{\prime *-}\right),
\end{align}
\bigskip
\begin{align}
\mathcal{A}\!\left(\Omega_{bc}^0\to \Xi_b^{\prime -}\,\rho^+\right) &= \mathcal{T}_{\mathrm{SD}}\!\left(\Omega_{bc}^0\to \Xi_b^{\prime -}\,\rho^+\right) + \mathcal{M}\!\left(K^+,\Omega_b^-;\bar K^0\right) + \mathcal{M}\!\left(\pi^+,\Xi_b^-\,/\,\Xi_b^{\prime -};\pi^0\right) + \mathcal{M}\!\left(K^+,\Omega_b^-;\bar K^{*0}\right) \notag \\
&\quad {}+{} \mathcal{M}\!\left(\pi^+,\Xi_b^-\,/\,\Xi_b^{\prime -};\omega\right) + \mathcal{M}\!\left(K^{*+},\Omega_b^-;\bar K^0\right) + \mathcal{M}\!\left(\rho^+,\Xi_b^-\,/\,\Xi_b^{\prime -};\eta_q\right) + \mathcal{M}\!\left(K^{*+},\Omega_b^-;\bar K^{*0}\right) \notag \\
&\quad {}+{} \mathcal{M}\!\left(\rho^+,\Xi_b^-\,/\,\Xi_b^{\prime -};\rho^0\right),
\end{align}
\bigskip
\begin{align}
\mathcal{A}\!\left(\Omega_{bc}^0\to \Omega_b^-\,K^{*+}\right) &= \mathcal{T}_{\mathrm{SD}}\!\left(\Omega_{bc}^0\to \Omega_b^-\,K^{*+}\right) + \mathcal{M}\!\left(K^+,\Omega_b^-;\eta_s\right) + \mathcal{M}\!\left(\pi^+,\Xi_b^-\,/\,\Xi_b^{\prime -};K^0\right) + \mathcal{M}\!\left(K^+,\Omega_b^-;\phi\right) \notag \\
&\quad {}+{} \mathcal{M}\!\left(\pi^+,\Xi_b^-\,/\,\Xi_b^{\prime -};K^{*0}\right) + \mathcal{M}\!\left(K^{*+},\Omega_b^-;\eta_s\right) + \mathcal{M}\!\left(\rho^+,\Xi_b^-\,/\,\Xi_b^{\prime -};K^0\right) + \mathcal{M}\!\left(K^{*+},\Omega_b^-;\phi\right) \notag \\
&\quad {}+{} \mathcal{M}\!\left(\rho^+,\Xi_b^-\,/\,\Xi_b^{\prime -};K^{*0}\right),
\end{align}
\bigskip
\begin{itemize}
    \item DCS decays:
\end{itemize}
\begin{align}
\mathcal{A}\!\left(\Omega_{bc}^0\to \Lambda_b^0\,\rho^0\right) &= \mathcal{M}\!\left(K^+,\Xi_b^-\,/\,\Xi_b^{\prime -};K^-\right) + \mathcal{M}\!\left(K^+,\Xi_b^-\,/\,\Xi_b^{\prime -};K^{*-}\right) + \mathcal{M}\!\left(K^+,\Xi_b^-\,/\,\Xi_b^{\prime -};\Xi_b^-\,/\,\Xi_b^{\prime -}\right) \notag \\
&\quad {}+{} \mathcal{M}\!\left(K^+,\Xi_b^-\,/\,\Xi_b^{\prime -};\Xi_b^{\prime *-}\right) + \mathcal{M}\!\left(K^{*+},\Xi_b^-\,/\,\Xi_b^{\prime -};K^-\right) + \mathcal{M}\!\left(K^{*+},\Xi_b^-\,/\,\Xi_b^{\prime -};K^{*-}\right) \notag \\
&\quad {}+{} \mathcal{M}\!\left(K^{*+},\Xi_b^-\,/\,\Xi_b^{\prime -};\Xi_b^-\,/\,\Xi_b^{\prime -}\right) + \mathcal{M}\!\left(K^{*+},\Xi_b^-\,/\,\Xi_b^{\prime -};\Xi_b^{\prime *-}\right),
\end{align}
\bigskip
\begin{align}
\mathcal{A}\!\left(\Omega_{bc}^0\to \Lambda_b^0\,\omega\right) &= \mathcal{M}\!\left(K^+,\Xi_b^-\,/\,\Xi_b^{\prime -};K^-\right) + \mathcal{M}\!\left(K^+,\Xi_b^-\,/\,\Xi_b^{\prime -};K^{*-}\right) + \mathcal{M}\!\left(K^+,\Xi_b^-\,/\,\Xi_b^{\prime -};\Xi_b^-\,/\,\Xi_b^{\prime -}\right) \notag \\
&\quad {}+{} \mathcal{M}\!\left(K^+,\Xi_b^-\,/\,\Xi_b^{\prime -};\Xi_b^{\prime *-}\right) + \mathcal{M}\!\left(K^{*+},\Xi_b^-\,/\,\Xi_b^{\prime -};K^-\right) + \mathcal{M}\!\left(K^{*+},\Xi_b^-\,/\,\Xi_b^{\prime -};K^{*-}\right) \notag \\
&\quad {}+{} \mathcal{M}\!\left(K^{*+},\Xi_b^-\,/\,\Xi_b^{\prime -};\Xi_b^-\,/\,\Xi_b^{\prime -}\right) + \mathcal{M}\!\left(K^{*+},\Xi_b^-\,/\,\Xi_b^{\prime -};\Xi_b^{\prime *-}\right),
\end{align}
\bigskip
\begin{align}
\mathcal{A}\!\left(\Omega_{bc}^0\to \Lambda_b^0\,\phi\right) &= \mathcal{M}\!\left(K^+,\Xi_b^-\,/\,\Xi_b^{\prime -};K^-\right) + \mathcal{M}\!\left(K^+,\Xi_b^-\,/\,\Xi_b^{\prime -};K^{*-}\right) + \mathcal{M}\!\left(K^+,\Xi_b^-\,/\,\Xi_b^{\prime -};\Xi_b^-\,/\,\Xi_b^{\prime -}\right) + \mathcal{M}\!\left(K^+,\Xi_b^-\,/\,\Xi_b^{\prime -};\Xi_b^{\prime *-}\right) \notag \\
&\quad {}+{} \mathcal{M}\!\left(K^{*+},\Xi_b^-\,/\,\Xi_b^{\prime -};K^-\right) + \mathcal{M}\!\left(K^{*+},\Xi_b^-\,/\,\Xi_b^{\prime -};K^{*-}\right) + \mathcal{M}\!\left(K^{*+},\Xi_b^-\,/\,\Xi_b^{\prime -};\Xi_b^-\,/\,\Xi_b^{\prime -}\right) + \mathcal{M}\!\left(K^{*+},\Xi_b^-\,/\,\Xi_b^{\prime -};\Xi_b^{\prime *-}\right),
\end{align}
\bigskip
\begin{align}
\mathcal{A}\!\left(\Omega_{bc}^0\to \Xi_b^0\,K^{*0}\right) &= \mathcal{C}_{\mathrm{SD}}\!\left(\Omega_{bc}^0\to \Xi_b^0\,K^{*0}\right) + \mathcal{M}\!\left(K^+,\Xi_b^-\,/\,\Xi_b^{\prime -};\pi^-\right) + \mathcal{M}\!\left(K^+,\Xi_b^-\,/\,\Xi_b^{\prime -};\rho^-\right) + \mathcal{M}\!\left(K^+,\Xi_b^-\,/\,\Xi_b^{\prime -};\Omega_b^-\right) \notag \\
&\quad {}+{} \mathcal{M}\!\left(K^+,\Xi_b^-\,/\,\Xi_b^{\prime -};\Omega_b^{*-}\right) + \mathcal{M}\!\left(K^{*+},\Xi_b^-\,/\,\Xi_b^{\prime -};\pi^-\right) + \mathcal{M}\!\left(K^{*+},\Xi_b^-\,/\,\Xi_b^{\prime -};\rho^-\right) + \mathcal{M}\!\left(K^{*+},\Xi_b^-\,/\,\Xi_b^{\prime -};\Omega_b^-\right) \notag \\
&\quad {}+{} \mathcal{M}\!\left(K^{*+},\Xi_b^-\,/\,\Xi_b^{\prime -};\Omega_b^{*-}\right),
\end{align}
\bigskip
\begin{align}
\mathcal{A}\!\left(\Omega_{bc}^0\to \Xi_b^-\,K^{*+}\right) &= \mathcal{T}_{\mathrm{SD}}\!\left(\Omega_{bc}^0\to \Xi_b^-\,K^{*+}\right) + \mathcal{M}\!\left(K^+,\Xi_b^-\,/\,\Xi_b^{\prime -};\eta_q\right) + \mathcal{M}\!\left(K^+,\Xi_b^-\,/\,\Xi_b^{\prime -};\eta_s\right) + \mathcal{M}\!\left(K^+,\Xi_b^-\,/\,\Xi_b^{\prime -};\pi^0\right) \notag \\
&\quad {}+{} \mathcal{M}\!\left(K^+,\Xi_b^-\,/\,\Xi_b^{\prime -};\omega\right) + \mathcal{M}\!\left(K^+,\Xi_b^-\,/\,\Xi_b^{\prime -};\phi\right) + \mathcal{M}\!\left(K^+,\Xi_b^-\,/\,\Xi_b^{\prime -};\rho^0\right) + \mathcal{M}\!\left(K^{*+},\Xi_b^-\,/\,\Xi_b^{\prime -};\eta_q\right) \notag \\
&\quad {}+{} \mathcal{M}\!\left(K^{*+},\Xi_b^-\,/\,\Xi_b^{\prime -};\eta_s\right) + \mathcal{M}\!\left(K^{*+},\Xi_b^-\,/\,\Xi_b^{\prime -};\pi^0\right) + \mathcal{M}\!\left(K^{*+},\Xi_b^-\,/\,\Xi_b^{\prime -};\omega\right) + \mathcal{M}\!\left(K^{*+},\Xi_b^-\,/\,\Xi_b^{\prime -};\phi\right) \notag \\
&\quad {}+{} \mathcal{M}\!\left(K^{*+},\Xi_b^-\,/\,\Xi_b^{\prime -};\rho^0\right),
\end{align}
\bigskip
\begin{align}
\mathcal{A}\!\left(\Omega_{bc}^0\to \Sigma_b^+\,\rho^-\right) &= \mathcal{M}\!\left(K^+,\Xi_b^-\,/\,\Xi_b^{\prime -};\Xi_b^0\,/\,\Xi_b^{\prime 0}\right) + \mathcal{M}\!\left(K^+,\Xi_b^-\,/\,\Xi_b^{\prime -};\Xi_b^{\prime *0}\right) + \mathcal{M}\!\left(K^{*+},\Xi_b^-\,/\,\Xi_b^{\prime -};\Xi_b^0\,/\,\Xi_b^{\prime 0}\right) + \mathcal{M}\!\left(K^{*+},\Xi_b^-\,/\,\Xi_b^{\prime -};\Xi_b^{\prime *0}\right),
\end{align}
\bigskip
\begin{align}
\mathcal{A}\!\left(\Omega_{bc}^0\to \Sigma_b^0\,\rho^0\right) &= \mathcal{M}\!\left(K^+,\Xi_b^-\,/\,\Xi_b^{\prime -};K^-\right) + \mathcal{M}\!\left(K^+,\Xi_b^-\,/\,\Xi_b^{\prime -};K^{*-}\right) + \mathcal{M}\!\left(K^+,\Xi_b^-\,/\,\Xi_b^{\prime -};\Xi_b^-\,/\,\Xi_b^{\prime -}\right) \notag \\
&\quad {}+{} \mathcal{M}\!\left(K^+,\Xi_b^-\,/\,\Xi_b^{\prime -};\Xi_b^{\prime *-}\right) + \mathcal{M}\!\left(K^{*+},\Xi_b^-\,/\,\Xi_b^{\prime -};K^-\right) + \mathcal{M}\!\left(K^{*+},\Xi_b^-\,/\,\Xi_b^{\prime -};K^{*-}\right) \notag \\
&\quad {}+{} \mathcal{M}\!\left(K^{*+},\Xi_b^-\,/\,\Xi_b^{\prime -};\Xi_b^-\,/\,\Xi_b^{\prime -}\right) + \mathcal{M}\!\left(K^{*+},\Xi_b^-\,/\,\Xi_b^{\prime -};\Xi_b^{\prime *-}\right),
\end{align}
\bigskip
\begin{align}
\mathcal{A}\!\left(\Omega_{bc}^0\to \Sigma_b^0\,\omega\right) &= \mathcal{M}\!\left(K^+,\Xi_b^-\,/\,\Xi_b^{\prime -};K^-\right) + \mathcal{M}\!\left(K^+,\Xi_b^-\,/\,\Xi_b^{\prime -};K^{*-}\right) + \mathcal{M}\!\left(K^+,\Xi_b^-\,/\,\Xi_b^{\prime -};\Xi_b^-\,/\,\Xi_b^{\prime -}\right) \notag \\
&\quad {}+{} \mathcal{M}\!\left(K^+,\Xi_b^-\,/\,\Xi_b^{\prime -};\Xi_b^{\prime *-}\right) + \mathcal{M}\!\left(K^{*+},\Xi_b^-\,/\,\Xi_b^{\prime -};K^-\right) + \mathcal{M}\!\left(K^{*+},\Xi_b^-\,/\,\Xi_b^{\prime -};K^{*-}\right) \notag \\
&\quad {}+{} \mathcal{M}\!\left(K^{*+},\Xi_b^-\,/\,\Xi_b^{\prime -};\Xi_b^-\,/\,\Xi_b^{\prime -}\right) + \mathcal{M}\!\left(K^{*+},\Xi_b^-\,/\,\Xi_b^{\prime -};\Xi_b^{\prime *-}\right),
\end{align}
\bigskip
\begin{align}
\mathcal{A}\!\left(\Omega_{bc}^0\to \Sigma_b^0\,\phi\right) &= \mathcal{M}\!\left(K^+,\Xi_b^-\,/\,\Xi_b^{\prime -};K^-\right) + \mathcal{M}\!\left(K^+,\Xi_b^-\,/\,\Xi_b^{\prime -};K^{*-}\right) + \mathcal{M}\!\left(K^+,\Xi_b^-\,/\,\Xi_b^{\prime -};\Xi_b^-\,/\,\Xi_b^{\prime -}\right) \notag \\
&\quad {}+{} \mathcal{M}\!\left(K^+,\Xi_b^-\,/\,\Xi_b^{\prime -};\Xi_b^{\prime *-}\right) + \mathcal{M}\!\left(K^{*+},\Xi_b^-\,/\,\Xi_b^{\prime -};K^-\right) + \mathcal{M}\!\left(K^{*+},\Xi_b^-\,/\,\Xi_b^{\prime -};K^{*-}\right) \notag \\
&\quad {}+{} \mathcal{M}\!\left(K^{*+},\Xi_b^-\,/\,\Xi_b^{\prime -};\Xi_b^-\,/\,\Xi_b^{\prime -}\right) + \mathcal{M}\!\left(K^{*+},\Xi_b^-\,/\,\Xi_b^{\prime -};\Xi_b^{\prime *-}\right),
\end{align}
\bigskip
\begin{align}
\mathcal{A}\!\left(\Omega_{bc}^0\to \Sigma_b^-\,\rho^+\right) &= \mathcal{M}\!\left(K^+,\Xi_b^-\,/\,\Xi_b^{\prime -};\bar K^0\right) + \mathcal{M}\!\left(K^+,\Xi_b^-\,/\,\Xi_b^{\prime -};\bar K^{*0}\right) + \mathcal{M}\!\left(K^{*+},\Xi_b^-\,/\,\Xi_b^{\prime -};\bar K^0\right) + \mathcal{M}\!\left(K^{*+},\Xi_b^-\,/\,\Xi_b^{\prime -};\bar K^{*0}\right),
\end{align}
\bigskip
\begin{align}
\mathcal{A}\!\left(\Omega_{bc}^0\to \Xi_b^{\prime 0}\,K^{*0}\right) &= \mathcal{C}_{\mathrm{SD}}\!\left(\Omega_{bc}^0\to \Xi_b^{\prime 0}\,K^{*0}\right) + \mathcal{M}\!\left(K^+,\Xi_b^-\,/\,\Xi_b^{\prime -};\pi^-\right) + \mathcal{M}\!\left(K^+,\Xi_b^-\,/\,\Xi_b^{\prime -};\rho^-\right) + \mathcal{M}\!\left(K^+,\Xi_b^-\,/\,\Xi_b^{\prime -};\Omega_b^-\right) \notag \\
&\quad {}+{} \mathcal{M}\!\left(K^+,\Xi_b^-\,/\,\Xi_b^{\prime -};\Omega_b^{*-}\right) + \mathcal{M}\!\left(K^{*+},\Xi_b^-\,/\,\Xi_b^{\prime -};\pi^-\right) + \mathcal{M}\!\left(K^{*+},\Xi_b^-\,/\,\Xi_b^{\prime -};\rho^-\right) + \mathcal{M}\!\left(K^{*+},\Xi_b^-\,/\,\Xi_b^{\prime -};\Omega_b^-\right) \notag \\
&\quad {}+{} \mathcal{M}\!\left(K^{*+},\Xi_b^-\,/\,\Xi_b^{\prime -};\Omega_b^{*-}\right),
\end{align}
\begin{align}
\mathcal{A}\!\left(\Omega_{bc}^0\to \Xi_b^{\prime -}\,K^{*+}\right) &= \mathcal{T}_{\mathrm{SD}}\!\left(\Omega_{bc}^0\to \Xi_b^{\prime -}\,K^{*+}\right) + \mathcal{M}\!\left(K^+,\Xi_b^-\,/\,\Xi_b^{\prime -};\eta_q\right) + \mathcal{M}\!\left(K^+,\Xi_b^-\,/\,\Xi_b^{\prime -};\eta_s\right) + \mathcal{M}\!\left(K^+,\Xi_b^-\,/\,\Xi_b^{\prime -};\pi^0\right) \notag \\
&\quad {}+{} \mathcal{M}\!\left(K^+,\Xi_b^-\,/\,\Xi_b^{\prime -};\omega\right) + \mathcal{M}\!\left(K^+,\Xi_b^-\,/\,\Xi_b^{\prime -};\phi\right) + \mathcal{M}\!\left(K^+,\Xi_b^-\,/\,\Xi_b^{\prime -};\rho^0\right) + \mathcal{M}\!\left(K^{*+},\Xi_b^-\,/\,\Xi_b^{\prime -};\eta_q\right) \notag \\
&\quad {}+{} \mathcal{M}\!\left(K^{*+},\Xi_b^-\,/\,\Xi_b^{\prime -};\eta_s\right) + \mathcal{M}\!\left(K^{*+},\Xi_b^-\,/\,\Xi_b^{\prime -};\pi^0\right) + \mathcal{M}\!\left(K^{*+},\Xi_b^-\,/\,\Xi_b^{\prime -};\omega\right) + \mathcal{M}\!\left(K^{*+},\Xi_b^-\,/\,\Xi_b^{\prime -};\phi\right) \notag \\
&\quad {}+{} \mathcal{M}\!\left(K^{*+},\Xi_b^-\,/\,\Xi_b^{\prime -};\rho^0\right).
\end{align}
\bigskip

\endgroup

\bibliography{references}

\bibliographystyle{elsarticle-num-names}

\end{document}